\documentclass[twocolumn,superscriptaddress,amsmath,amssymb,floatfix,nofootinbib]{revtex4-2}
\usepackage{amsthm,mathtools}
\usepackage{booktabs}
\usepackage{graphicx}
\usepackage{algpseudocode}
\makeatletter
\newcounter{algorithm}
\renewcommand{\thealgorithm}{\arabic{algorithm}}
\def\fps@algorithm{tbp}
\def\ftype@algorithm{4}
\def\ext@algorithm{loa}
\def\fnum@algorithm{Algorithm~\thealgorithm}
\newenvironment{algorithm}[1][tbp]{\@float{algorithm}[#1]}{\end@float}
\makeatother
\usepackage{xcolor}
\usepackage[colorlinks=true,linkcolor=blue!50!black,citecolor=blue!50!black,urlcolor=blue!50!black]{hyperref}
\usepackage[capitalise,nameinlink]{cleveref}
\crefname{section}{Sec.}{Secs.}
\Crefname{section}{Section}{Sections}
\crefname{figure}{Fig.}{Figs.}
\Crefname{figure}{Figure}{Figures}
\crefname{equation}{Eq.}{Eqs.}
\Crefname{equation}{Equation}{Equations}
\crefname{appendix}{Appendix}{Appendixes}
\Crefname{appendix}{Appendix}{Appendixes}
\usepackage{microtype}
\usepackage{enumitem}

\newtheorem{theorem}{Theorem}
\newtheorem{proposition}[theorem]{Proposition}
\newtheorem{lemma}[theorem]{Lemma}
\newtheorem{corollary}[theorem]{Corollary}
\theoremstyle{definition}
\newtheorem{definition}[theorem]{Definition}
\theoremstyle{remark}
\newtheorem{remark}[theorem]{Remark}

\newcommand{\Tr}{\operatorname{Tr}}
\newcommand{\SEP}{\mathrm{SEP}}
\newcommand{\Herm}{\mathrm{Herm}}
\newcommand{\id}{\mathbb{1}}
\newcommand{\ket}[1]{|#1\rangle}
\newcommand{\bra}[1]{\langle#1|}
\newcommand{\proj}[1]{|#1\rangle\langle#1|}
\newcommand{\fro}[1]{\lVert#1\rVert_F}
\newcommand{\R}{\mathbb{R}}
\newcommand{\C}{\mathbb{C}}

\newcommand{\MolRef}{\cref{tab:mol}}
\newcommand{\CompCite}{}
\newcommand{\MechRef}{\cref{fig:mech}}

\newcommand{\TfimFourText}{For four sites we certify full separability at $T=1.54$, against the values $1.54$ (GTC) and $1.51$ (iterative algorithm of Ref.~\cite{Kam12}) reported in Ref.~\cite{Wen25} and the PPT bound $1.4977$. Our certificates confirm that the three-site block is fully separable at the temperatures $1.3639$ and $1.370$ reported in Ref.~\cite{Wen25}, and the four-site block at $1.54$; these certificates also pass with the published radii $c^2=4/5$ for three and $4/7$ for four qubits~\cite{GB05} (\texttt{radius\_scan.py}), so these statements of Ref.~\cite{Wen25} hold for the computed proxy state. Of the values of Ref.~\cite{Wen25} for these blocks, only the full-separability values of the GTC, $1.3639$ for three and $1.54$ for four sites, rest on the trace-fixed radii $c_n(3)=0.970$ and $c_n(4)=0.792$ in a free-scaling criterion; the values for the cut $1|23$ and for biseparability use the bipartite radius $1$, and those of the iterative algorithm of Ref.~\cite{Kam12} do not use a radius. The three-qubit X-state and noisy four-qubit results of Ref.~\cite{Wen25} use the same multiqubit radii; we have not re-examined them. At $T=1.51$ for four sites neither polishing nor column generation produced a certificate within $30$ minutes.}
\newcommand{\TfimGapMax}{$1.7\times10^{-5}$}
\newcommand{\TfimGapCutRel}{$1.5\times10^{-5}$}
\newcommand{\TfimGapFull}{$1.1\times10^{-6}$}
\newcommand{\TfimBisepGap}{$[0.7448,0.7452]$}
\newcommand{\IcoFullCertplain}{2.4113}

\newcommand{\IcoFullCert}{$2.4113$}

\newcommand{\IcoGapPct}{$0.0041\%$}
\newcommand{\IcoSingle}{$3.874$}
\newcommand{\IcoBallHild}{$15.79$}

\newcommand{\IcoBisepExact}{$1.662887$}
\newcommand{\IcoBisepNum}{$1.662987$}
\newcommand{\IcoBisepCert}{$1.6635$}
\newcommand{\IcoPairPPT}{$1.79139$}
\newcommand{\IcoCutCert}{$2.35993$}
\newcommand{\IcoDPSTwoExact}{$2.4109$}

\newcommand{\IcoLvlThree}{$2.411200655$}
\newcommand{\IcoLvlFour}{$2.411200692$}

\newcommand{\IcoDPSExact}{$2.411195$}

\newcommand{\IcoLowMargin}{152}
\newcommand{\IcoLow}{$2.4112$}
\newcommand{\IcoLowplain}{2.4112}

\newcommand{\StressTot}{32}
\newcommand{\StressOk}{32}

\newcommand{\NoisyMaxBelow}{$9.8\times10^{-5}$}
\newcommand{\NoisyExactGap}{$9.8\times10^{-5}$}
\newcommand{\NoisyRadiusNote}{ (the latter also with the published radii)}

\newcommand{\GridPoints}{189}
\newcommand{\GridExact}{189}
\newcommand{\GridMinMargin}{$2.6\times10^{-10}$}

\newcommand{\FieldTextShort}{Repeating the analysis for ten fields $0.5\le h\le6$ (Fig.~\ref{fig:field}), we find a window at every field, of relative width $1.9\%$ to $2.7\%$, decreasing with $h$, verified exactly at its center, and exact witnesses and certificates lie at most $0.22\%$ apart in temperature.}

\newcommand{\MolTextShort}{Windows are neither specific to one molecule nor caused by frustration. All 14 triangle cases we examined in tetrahedral, octahedral and icosahedral clusters, with antiferromagnetic or ferromagnetic coupling, have a window, verified exactly at its center, of relative width $0.6\%$ to $2.6\%$ (\MolRef), and so does a two-bond path of the octahedron ($1.4\%$). For contiguous three-site blocks of Ising chains and rings and for two non-triangular subsystems of the icosahedron, by contrast, full separability is certified within $0.1\%$ of the PPT threshold.}

\newcommand{\MechTextShort}{The cut-resolved PPT thresholds suggest when a window opens in Ising triangles. In every window of Ising triangles above, the two cuts that lose their entanglement last do so within $0.42\%$ of each other in temperature; without a window, one cut stays entangled at least $13.5\%$ longer than all others, or one spin is never entangled. A controlled test is consistent with this observation (\MechRef). Modulating one bond of a triangle, $J_{AB}=J(1+\epsilon)$, keeps the cuts $A|BC$ and $B|AC$ degenerate. For $\epsilon<0$ the cut $C|AB$ alone is the last to become PPT, and the window closes as the splitting grows; exact certificates show that it is narrower than $0.1\%$ at $\epsilon=-0.2$ and $\epsilon=-0.4$. For $\epsilon>0$ two cuts remain degenerate and the window stays open, verified exactly up to $\epsilon=0.7$. In these Ising triangles, multipartite bound entanglement thus appears when entanglement leaves several bipartitions at nearly the same temperature, which symmetry makes common for triangles of equivalent spins. This is an empirical observation, not a criterion: in the bond-modulated Heisenberg triangle (\cref{sec:heis}) one cut stays NPT up to $\HeisModSplit\%$ longer than the other two while the window stays open, and \cref{sec:four} shows that it does not carry over to four spins.}

\newcommand{\FourTetPct}{$0.5\%$}

\newcommand{\ErrDelta}{$1.3\times10^{-11}$}

\newcommand{\ErrExpm}{$8.0\times10^{-15}$}

\newcommand{\ErrMarginAll}{$1.6\times10^{-10}$}
\newcommand{\ErrMarginAllMax}{$3.5\times10^{-6}$}
\newcommand{\ErrMarginAllT}{2.35993}
\newcommand{\ErrMarginAllN}{7}
\newcommand{\ErrMarginRatio}{13}

\newcommand{\RigTFull}{2.4113}

\newcommand{\RigTCut}{2.3854}

\newcommand{\RigTWit}{2.411195}

\newcommand{\LatTextShort}{Windows also occur on lattices: an elementary triangle of the triangular and the kagome lattices on periodic clusters of up to 16 sites shows windows in 14 of 14 cases, of relative width $0.8\%$ to $3.5\%$, each verified exactly at its center\CompCite{}.}

\newcommand{\RobTextShort}{They persist when $\sigma^y\sigma^y$ or $\sigma^z\sigma^z$ couplings of relative strength up to $0.5$ are added to every bond and under random bond disorder of up to $10\%$, all verified exactly at their centers except the tetrahedral triangle with $\gamma_y=0.5$ ($0.4\%$ wide)\CompCite{}.}

\newcommand{\HeisText}{For isotropic exchange the window can be found in closed form. Consider three spins with $H=J\sum_{i<j}\mathbf S_i\cdot\mathbf S_j-h\sum_i\sigma^z_i$, $\mathbf S=\boldsymbol\sigma/2$, and first $h=0$; temperatures and fields are in units of $J$, as in \cref{sec:su2}, whereas Ref.~\cite{Toth07} writes the exchange with Pauli matrices, in which temperatures are four times larger. Since $\mathbf S_i\cdot\mathbf S_j=(2V_{ij}-\id)/4$ with $V_{ij}$ the swap, and the sum of the three swaps is $3$ on the symmetric subspace and $0$ on its complement, $H=\frac{3J}{2}P_{\rm s}-\frac{3J}{4}$, where $P_{\rm s}$ projects onto the four states of total spin $3/2$. For $J>0$ the two doublets of total spin $1/2$ lie a gap $\Delta_E=3J/2$ below the quartet, and the Gibbs state is $\rho_x=xP_{\rm s}/4+(1-x)(\id-P_{\rm s})/4$ with quartet population $x=1/[1+\exp(\Delta_E/T)]$. It commutes with $U^{\otimes3}$ for every unitary $U$ and with all permutations of the spins. \begin{proposition}\label{prop:heis} The Gibbs state of the antiferromagnetic Heisenberg triangle is separable across every bipartition if and only if $T\ge\Delta_E/\ln4$, and fully separable if and only if $T\ge\Delta_E/\ln3$. In a uniform field $h$ both statements hold unchanged. \end{proposition} The zero-field window was found by T\'oth et al.~\cite{Toth07}: for $U^{\otimes3}$-invariant states PPT across a cut is equivalent to separability across it~\cite{EW01}, and optimal spin-squeezing inequalities detect the entanglement up to $T=\Delta_E/\ln3$. We give the short argument, with an explicit decomposition at the cut threshold. \emph{Full separability.} For a product vector with Bloch vectors $\mathbf n_1,\mathbf n_2,\mathbf n_3$, $\langle P_{\rm s}\rangle=(3+s)/6$ with $s=\sum_{i<j}\mathbf n_i\cdot\mathbf n_j\ge-3/2$, because $|\mathbf n_1+\mathbf n_2+\mathbf n_3|^2\ge0$. Hence every fully separable state has $\Tr[\sigma P_{\rm s}]\ge1/4$, and $\rho_x$ is entangled for $x<1/4$. Conversely, averaging a product state over $U^{\otimes3}$ and over permutations yields a fully separable state that is invariant under both, i.e.\ $\rho_{x'}$ with $x'=(3+s)/6$; with $s$ ranging over $[-3/2,3]$ this covers every $x\ge1/4$. \emph{Cuts.} The partial transpose of $\rho_x$ on one spin has the eigenvalues $(1-x)/4$, $(2-x)/12$ and $(5x-1)/12$, with multiplicities two, four and two, so $\rho_x$ is PPT across every cut if and only if $x\ge1/5$. Separability follows explicitly~\cite{EW01}: averaging $\tfrac25\proj{\uparrow}\otimes\proj{\psi^-}+\tfrac35\proj{\uparrow\downarrow\downarrow}$, with $\ket{\psi^-}$ the singlet of spins 2 and 3, over $U^{\otimes3}$ and over the swap of spins 2 and 3 gives $\rho_{1/5}$, which is therefore separable across the cut $1|23$, and for $x\ge1/5$ the state $\rho_x$ is a mixture of $\rho_{1/5}$ and the fully separable $\rho_1$. With $x=1/[1+\exp(\Delta_E/T)]$, $x\ge1/5$ and $x\ge1/4$ are $T\ge\Delta_E/\ln4$ and $T\ge\Delta_E/\ln3$. \emph{Field.} Because $\sum_i\sigma^z_i$ commutes with the exchange, $e^{-(H_0-h\sum_i\sigma^z_i)/T}=L^{\otimes3}e^{-H_0/T}L^{\otimes3}$ with $L=e^{h\sigma^z/(2T)}$. An invertible product filter maps fully separable states to fully separable states and states separable across a cut to states separable across that cut, and so does its inverse; the separability properties at temperature $T$ are therefore those at $h=0$. \hfill$\square$\par The window $\Delta_E/\ln4\le T<\Delta_E/\ln3$ has relative width $\ln4/\ln3-1=26.2\%$. For ferromagnetic $J<0$, $x\ge1/2$ at every temperature, so the Gibbs state is fully separable at all temperatures, in agreement with our numerics. Our numerical thresholds for $h=0$ reproduce the exact ones (\cref{tab:heis}): $T_{\rm PPT}=1.082021281J$ against $3J/(2\ln4)=1.082021281J$, and the level-two DPS threshold lies in $[1.36534,1.36538]J$, which contains $3J/(2\ln3)=1.36536J$; at the center of the window every cut is certified separable and a DPS witness is verified in exact arithmetic. In a field the exact thresholds do not move, and our numerical PPT thresholds stay at $1.082021J$. The level-two DPS test applied directly to the Gibbs state, however, detects entanglement only up to $T=1.3468J$ at $h=0.75J$, $1.4\%$ below the exact edge. The DPS relaxation, unlike separability, is not invariant under local filters; applied to $(L^{-1})^{\otimes3}\rho(L^{-1})^{\otimes3}$ it recovers the zero-field value. Applying an invertible local filter before the DPS test is always allowed, so optimizing over such filters can only tighten DPS lower bounds. \emph{One modulated bond.} With $J_{AB}=J(1+\epsilon)$ the Gibbs state is still invariant under $U^{\otimes3}$ and under time reversal, but no longer under all permutations, so it leaves the family $\rho_x$. Its thresholds are nevertheless exact: PPT across a cut is still equivalent to separability across it~\cite{EW01}, and full separability is decided by the correlation matrix. For spins $1/2$, Theorem~5 of Eggeling and Werner~\cite{EW01} describes the fully separable $U^{\otimes3}$-invariant states as the convex hull of twirled product states, with an explicit boundary; time reversal restricts this family to the slice $r_3=0$ in their notation, on which the description takes the following simple form, for which we give a self-contained proof. \begin{proposition}\label{prop:ell} Let $\rho$ be a state of three spins $1/2$ that is invariant under $U^{\otimes3}$ for every $U\in SU(2)$ and under time reversal, and let $C$ be the real symmetric matrix with $C_{ii}=1$ and $C_{ij}=\langle\boldsymbol\sigma_i\cdot\boldsymbol\sigma_j\rangle_\rho$. Then $\rho$ is fully separable if and only if $C\succeq0$. \end{proposition} \emph{Proof.} By Schur--Weyl duality $\rho=\sum_\pi a_\pi V_\pi$. Time reversal fixes every $V_\pi$ and conjugates the coefficients, and Hermiticity exchanges $V_\pi$ and $V_{\pi^{-1}}$, so $\rho=\sum_\pi\mathrm{Re}(a_\pi+a_{\pi^{-1}})V_\pi/2$ has equal coefficients for the two three-cycles. For spins $1/2$ the antisymmetrizer vanishes, $V_{(123)}+V_{(132)}=V_{12}+V_{23}+V_{13}-\id$, so $\rho$ lies in the span of $\id$ and the three swaps. The traceless operators $V_{ij}-\id/2$ are mutually orthogonal in the Hilbert--Schmidt inner product, hence $\rho$ is determined by the three values $\langle V_{ij}\rangle=(1+C_{ij})/2$. For a product of pure states with Bloch vectors $\mathbf n_i$, $C_{ij}=\mathbf n_i\cdot\mathbf n_j$ is a Gram matrix; a fully separable state is a mixture of such products, so its $C$ is a convex combination of Gram matrices of unit vectors and $C\succeq0$. Conversely, if $C\succeq0$ and $C_{ii}=1$, then $C=G^TG$ with a real $3\times3$ matrix $G$ whose columns $\mathbf n_i$ are unit vectors. The product state with these Bloch vectors, averaged over $U^{\otimes3}$ and over time reversal, is fully separable, invariant and has the same $C$, so it equals $\rho$. \hfill$\square$\par For $C_{12}=C_{23}=C_{13}=c$, $\det C=(1-c)^2(1+2c)$, and the proposition reduces to $c\ge-1/2$, i.e.\ $x\ge1/4$. Time reversal cannot be dropped: the scalar chirality $\boldsymbol\sigma_1\cdot(\boldsymbol\sigma_2\times\boldsymbol\sigma_3)$, which is proportional to $i(V_{(123)}-V_{(132)})$, is invariant under $U^{\otimes3}$ but odd under time reversal, and adds a fourth parameter, the coordinate $r_3$ of Ref.~\cite{EW01}, whose Theorem~5 then describes the fully separable states. With \cref{prop:ell}, the window of the modulated triangle runs from the PPT threshold of the last cut to the zero of $\det C(T)$. For $|\epsilon|\le0.1$ its relative width lies between $22.2\%$ and $25.8\%$ (\cref{tab:heis}), and the numerical level-two DPS thresholds lie at most $3.7\times10^{-5}J$ below the exact upper edge, and their bisection brackets contain it in every case, so here level two is essentially exact. At the center of each window every cut is also certified separable and a DPS witness is verified in exact arithmetic. For $\epsilon<0$ the cut $C|AB$ becomes PPT last, up to $\HeisModSplit\%$ after the pair $A|BC$, $B|AC$, but full separability lags behind the pair by more than $\HeisModLag\%$, so the window stays open, as the criterion of \cref{sec:mech} requires. \emph{Detection.} For a fully separable state of three spins $1/2$, the total spin $\mathbf S=\sum_i\mathbf S_i$ obeys $\langle\mathbf S^2\rangle=9/4+2\sum_{i<j}\langle\mathbf S_i\cdot\mathbf S_j\rangle\ge3/2$, by the same bound on $s$ applied to each product component; equivalently, $\langle H\rangle\ge-3J/8$ in zero field~\cite{Toth05}. For the Gibbs state $\langle\mathbf S^2\rangle=3/4+3x$, so the window is $27/20\le\langle\mathbf S^2\rangle<3/2$ and the witness detects all of it. In zero field, $\langle S^z\rangle=0$ and $[H,S^z]=0$ give $\chi=(g\mu_B)^2\langle\mathbf S^2\rangle/(3k_BT)$ per triangle, so the magnetic susceptibility of an ensemble of weakly coupled triangles measures the witness directly~\cite{WVB05,BVZ06}: the window is $\frac{9}{20}\le k_BT\chi/(g\mu_B)^2<\frac12$. \emph{Material estimate.} The molecular magnet Cu$_3$(O$_2$C$_{16}$H$_{23}$)$_6\cdot1.2$C$_6$H$_{12}$ is an equilateral Heisenberg triangle of spins $1/2$; its doublet--quartet gap was estimated at about $28\,$meV from susceptibility and measured at about $36.5\,$meV by inelastic neutron scattering at $10\,$K, softening to about $32\,$meV at higher temperature~\cite{Stone07}. Within the Heisenberg model these gaps place the window between $234\,$K and $296\,$K (gap $28\,$meV), $268\,$K and $338\,$K ($32\,$meV), and $306\,$K and $386\,$K ($36.5\,$meV). Anisotropic exchange, intermolecular coupling and the temperature dependence of the gap are not included in this estimate.}

\newcommand{\HeisModSplit}{4.8}
\newcommand{\HeisModLag}{26}
\newcommand{\SuTwoText}{\emph{Thermodynamic limit.} We take the thermodynamic limit along periodic clusters with the full lattice symmetry. Each of them satisfies the hypotheses of \cref{cor:lat}, and so does every limit of their triangle states, because every symmetry is preserved; the statements below refer to this symmetric limit. Infinite-volume states that break SU(2), time reversal or a lattice symmetry are not covered, and the symmetric limit needs no statement about them; in two dimensions the Mermin--Wagner theorem~\cite{MW66} excludes spontaneous magnetic order at $T>0$, the usual way in which SU(2) would be broken, but not the breaking of time reversal or of a lattice symmetry. If $e(T)$ is continuous in the thermodynamic limit, as it is on every finite cluster and in the absence of a first-order transition, it increases from the ground-state energy per bond $e_0$ to $0$, so the window is nonempty whenever $e_0<-1/8$, and its lower edge $T_2$ is positive whenever $e_0<-3/20$. For the kagome lattice $e_0<-3/20$ holds rigorously: a product of singlets on a dimer covering of the sites has energy $-3/16$ per bond, so $e_0\le-3/16$. For the triangular lattice a product of four-site ground states on a covering by rhombi of two triangles gives $e_0\le-7/48<-1/8$: on a rhombus with sites $A,D$ at the acute corners and $B,C$ on the shared bond, the five bonds give $H=(\mathbf S_A+\mathbf S_D)\cdot(\mathbf S_B+\mathbf S_C)+\mathbf S_B\cdot\mathbf S_C$, whose ground state, total spin $0$ built from pair spins $1$ and $1$, has energy $-7J/4$, each rhombus contains $5$ of the $12$ bonds per four sites, and the other bonds have $\langle\mathbf S_i\cdot\mathbf S_j\rangle=0$. The window therefore exists rigorously on both lattices. Numerically $e_0=-0.2193$ for the kagome and $-0.1815$ for the triangular lattice, from the ground-state energies per site $-0.4386$~\cite{Depenbrock12} and $-0.5445$~\cite{Gonzalez22}, so on the triangular lattice only $T_2>0$ rests on this numerical value. To locate it we computed $e(T)$ with numerical linked-cluster expansions~\cite{Rigol06,Rigol07}. The primary expansions are built from triangles: corner-sharing triangles for the kagome lattice, with clusters of up to 7 triangles and 15 spins, and up-pointing triangles for the triangular lattice, with up to 7 triangles and 15 spins. As a check we use site-based expansions with up to 13 spins on the kagome and 11 spins on the triangular lattice. Every cluster is diagonalized exactly in sectors of fixed $S^z$, and every expansion reproduces the exact high-temperature series through second order in $J/T$, the first order that depends on the lattice through the number of triangles per bond. \Cref{tab:su2} gives the thresholds from the highest order of the primary expansion; the uncertainties cover the preceding order, Wynn and Euler resummations of the primary expansion and Wynn resummations of the site-based expansion. For the kagome lattice the window is $T_2=0.917(2)J\le T<T_3=1.239(1)J$, of relative width $35.1(3)\%$, and for the triangular lattice $T_2=0.55(5)J\le T<T_3=0.91(2)J$, of relative width $66(19)\%$; the larger uncertainty of the triangular lattice reflects the slower convergence of its expansion near $T_2$. For the triangular tori of 12, 13 and 16 sites and the $2\times2$ kagome torus we checked that the superlattice is invariant under rotation by $120^\circ$, so that translations, this rotation and inversion act transitively on the bonds and permute the spins of every elementary triangle cyclically, as \cref{cor:lat} requires; accordingly, the reduced state of a triangle is permutation symmetric to within $10^{-15}$. Periodic clusters of 12 and 13 spins, to which the corollary therefore applies exactly, give thresholds that deviate from these values by up to $30\%$, which shows why the linked-cluster expansion is needed. The energy witness~\cite{DDB04,Toth05,GT06} detects the triangle for $e<-1/8$. The energy-witness temperature $T_E=1.26J$ obtained for the kagome lattice from thermal pure quantum states of 24 spins, with the separable bound $-J/4$ per site, that is $-1/8$ per bond (Ref.~\cite{Sabharwal25}, results for the kagome antiferromagnet and Fig.~2(a)), is the value of $T_3$ on that finite cluster; it lies $1.7\%$ above our thermodynamic-limit value, and $T_3=1.265J$ on the 12-site torus lies $2.1\%$ above it, consistent with a finite-size effect. For herbertsmithite, whose high-temperature susceptibility is described by the kagome Heisenberg model with $J\approx170\,$K~\cite{RigolSingh07}, the window would lie between about $156\,$K and $211\,$K. Dzyaloshinskii--Moriya interactions, to which Ref.~\cite{RigolSingh07} attributes the departure of the susceptibility from the Heisenberg model below about $75\,$K, and impurity spins are not included in this estimate. On the 12-site kagome torus, where $T_2=0.9458J$ and $T_3=1.2648J$, the triangle becomes PPT across its last cut at $0.9458J$, as \cref{cor:lat} requires, but larger regions remain NPT inside the window: four spins, a triangle and a neighbor, up to $1.0650J$, and the five-spin bow-tie of two corner-sharing triangles up to $1.3313J$, above $T_3$. The window is therefore a property of the three-spin marginal, as for the icosahedral face. A linked-cluster expansion of the reduced state of the bow-tie itself, built from the same clusters of up to seven triangles, shows that this persists in the thermodynamic limit: the bow-tie is NPT across one of its cuts up to $T=1.330(1)J$, with orders three to seven within $6.1\times10^{-4}J$ of each other, and the triangle marginal of the same expansion becomes PPT at $0.9170J$, in agreement with $T_2$. Reference~\cite{Sabharwal25} detects entanglement of the bow-tie up to $1.26J$ on 24 spins with an entanglement-depth test, the energy-witness value; its partial transpose detects entanglement above $T_3$ both on the 12-site torus and in the thermodynamic limit. }

\newcommand{\KagBowtieTL}{1.330(1)}

\newcommand{\DMTextShort}{Anisotropy breaks the exact criterion but not the window: with a Dzyaloshinskii--Moriya interaction up to $0.2J$, about twice that of herbertsmithite~\cite{Zorko08}, certificates of the computed Gibbs states show a window on a 12-site kagome torus, with the lower edge shifted by $1.5\%$ and the upper edge by $0.6\%$ at the largest interaction\CompCite{}.}
\newcommand{\FiltText}{Local filters also tighten the outer side. If $\mathcal W$ satisfies the level-two DPS conditions and $L=L_1\otimes L_2\otimes L_3$ is any product operator, then $\Tr[L^\dagger\mathcal WL\sigma]=\Tr[\mathcal WL\sigma L^\dagger]\ge0$ for every fully separable $\sigma$, because $L\sigma L^\dagger$ is again fully separable or zero, so $L^\dagger\mathcal WL$ is an entanglement witness. It need not satisfy the level-two conditions itself, since the DPS relaxation, unlike separability, is not invariant under local filters. For the icosahedral face at $h=3$ we first optimized general complex filters by alternating between the dual level-two program for $L\rho L^\dagger/\Tr[L\rho L^\dagger]$ and, for each factor in turn, the generalized eigenvalue problem that minimizes $\Tr[\mathcal WL\rho L^\dagger]/\Tr[L\rho L^\dagger]$. The optimal factors came out real and diagonal, $L_i=\mathrm{diag}(1,b_i)\propto e^{\theta_i\sigma^z}$, a local Zeeman factor in imaginary time. Restricting to this family keeps the state real and parity symmetric, so the symmetry-reduced program and verifier of this appendix apply; we optimize $b_i$ for the extended spin and a common $b$ for the other two, with dyadic values, and verify $\Tr[\mathcal WL\rho L^\dagger]<0$ in exact arithmetic with the exact rational filter. The plain level-two threshold lies in $[2.41095,2.41103]$ and the level-three threshold is \IcoLvlThree. With the filter, exactly verified level-two witnesses detect entanglement at every temperature we tested up to $T=2.4112$; the extended spin has $b\approx0.87$ and the other two $b\approx1.6$. At $T=2.411205$ and above our optimization over this family finds no negative value, so within this family and as far as our search determines it the filtered level-two threshold lies in $[2.4112,2.411205]$, an interval that contains the level-three threshold: here an optimized local filter makes level two essentially as strong as level three. With the rigorous bound of \cref{app:fp} on $\lVert\rho-\tilde\rho\rVert_1$ at $T=2.4112$ and $\lVert L^\dagger\mathcal WL\rVert_{\rm op}\le\lVert L\rVert_{\rm op}^2\fro{\mathcal W}$, the exact value $\Tr[L^\dagger\mathcal WL\tilde\rho]$ exceeds the largest possible change $\lvert\Tr[L^\dagger\mathcal WL(\rho-\tilde\rho)]\rvert$ by a factor of more than \IcoLowMargin, so the exact Gibbs state is not fully separable at this temperature. For the Heisenberg triangle in a field the optimal filter is known exactly, $L=e^{-h\sigma^z/(2T)}$ per spin, and restores the zero-field threshold (\cref{sec:heis}).}

\newcommand{\KnNmax}{9}

\newcommand{\KnWidthMax}{68.5}
\newcommand{\KnWidthFour}{36.4}
\newcommand{\KnWidthSix}{53.6}
\newcommand{\KnBH}{1.864005}
\newcommand{\KnPPTsix}{1.854398}
\newcommand{\KnPPTsixPct}{0.52}
\newcommand{\KnSSIsix}{2.862265}
\newcommand{\KnFaceNmax}{34}
\newcommand{\KnFaceNmaxPlus}{35}

\newcommand{\KnFaceOldNmax}{9}
\newcommand{\KnChiNmax}{40}
\newcommand{\KnChiPPTNmax}{0.3805}
\newcommand{\KnChiCutNmax}{0.3806}
\newcommand{\KnChiPPTThousand}{0.3752}
\newcommand{\KnChiPPTTwoThousand}{0.3751}
\newcommand{\KnFullTwoNmax}{34}
\newcommand{\KnFullTwoSegs}{6158}
\newcommand{\KnFullTwoConfs}{17402}

\newcommand{\KnCutGapMax}{8.1\times10^{-5}}

\newcommand{\KnCutGapRest}{5.6\times10^{-6}}
\newcommand{\KnPPTentN}{5, 6, 7, 8, 9}
\newcommand{\KnPPTentPct}{$0.012\%$, $0.518\%$, $0.010\%$, $0.148\%$, $0.052\%$}

\newcommand{\KnPPTentEight}{0.15}

\newcommand{\KnEntFive}{1.587600}
\newcommand{\KnCutFive}{1.587606}

\newcommand{\KnEntSeven}{2.087208}
\newcommand{\KnCutSeven}{2.087220}

\newcommand{\KnEntEight}{2.352248}
\newcommand{\KnCutEight}{2.352257}

\newcommand{\KnEntNine}{2.587766}
\newcommand{\KnCutNine}{2.587977}

\newcommand{\KnFaceSegs}{114}
\newcommand{\KnFaceConfs}{275}
\newcommand{\KnDPSn}{5}
\newcommand{\KnLargeNmax}{2000}
\newcommand{\KnLargeWidth}{99.8}

\newcommand{\KnPPTexactNmax}{300}
\newcommand{\KnPPTexactBlocks}{22499}
\newcommand{\KnPPTedgeNmax}{4000}
\newcommand{\KnPPTsharpNmin}{14}
\newcommand{\KnPPTsharpNmax}{4000}
\newcommand{\KnSharpBmin}{0.11}
\newcommand{\KnWinExactN}{400}
\newcommand{\KnWinThree}{18.8}
\newcommand{\KnWinTen}{70.1}
\newcommand{\KnWinHundred}{96.8}

\newcommand{\KnPPTentBigNmin}{10}
\newcommand{\KnPPTentBigNmax}{40}
\newcommand{\KnPPTentBigN}{10\le N\le20}
\newcommand{\KnPPTentBigEvenMax}{30}
\newcommand{\KnPPTentBigMin}{0.023}
\newcommand{\KnPPTentBigMax}{0.132}
\newcommand{\KnPPTentBigMaxN}{10}
\newcommand{\KnTightOpenMax}{2.8\times10^{-4}}

\newcommand{\KnExactNmax}{14}
\newcommand{\KnBlocksExact}{49}
\newcommand{\KnOneTwoCert}{1.784604}
\newcommand{\KnMomNmax}{40}
\newcommand{\KnMomNmin}{10}
\newcommand{\KnMomBlocks}{360}
\newcommand{\KnMomSegs}{4749}
\newcommand{\KnPolyBlocks}{203}
\newcommand{\KnPolySegs}{5832}
\newcommand{\KnPolyStates}{40916}
\newcommand{\KnPolyGapMax}{1.6\times10^{-3}}

\newcommand{\KnPolyLPMin}{0.0098}
\newcommand{\KnPolyAbsMax}{4.4\times10^{-3}}
\newcommand{\KnPolyAbsMaxN}{12}
\newcommand{\KnPolyAbsTop}{1.6\times10^{-3}}
\newcommand{\KnPolyLPMax}{0.133}
\newcommand{\KnPolyLPNmax}{40}
\newcommand{\KnPolyWidthDiff}{0.06}
\newcommand{\KnPolyTenLo}{70.5}
\newcommand{\KnPolyTenHi}{70.7}
\newcommand{\KnPolyTopLo}{92.1}

\newcommand{\KnMomWidthFiveMin}{44.3}

\newcommand{\KnMomCohSix}{2.0708}
\newcommand{\KnMomCohEight}{2.6533}
\newcommand{\KnMomRatio}{1.2592}
\newcommand{\KnMomRatioJ}{30}
\newcommand{\KnMomLargeN}{120}
\newcommand{\KnMomWidthLarge}{58.4}
\newcommand{\KnMomJmin}{12}
\newcommand{\KnMomRatioFirst}{1.2626}
\newcommand{\TetText}{Isotropic exchange also gives exact four-spin thresholds. On a tetrahedron, with $\mathbf S_i=\boldsymbol\sigma_i/2$ as in \cref{sec:su2}, $H=J\sum_{i<j}\mathbf S_i\cdot\mathbf S_j=\frac J2(\mathbf S^2-3)$, and the Gibbs state is $\sum_Sx_SP_S/d_S$, where $P_S$ projects onto total spin $S=0,1,2$, $d_S=2,9,5$, and $x_S\propto d_Se^{-E_S/T}$ with $E_0=-3J/2$, $E_1=-J/2$, $E_2=3J/2$. \begin{proposition}\label{prop:tet} The Gibbs state of the antiferromagnetic Heisenberg tetrahedron is fully separable if and only if $T\ge3J/\ln5=1.864005J$. It is PPT across every $1|3$ cut if and only if $T\ge2J/\ln5=1.242670J$, and across every $2|2$ cut if and only if $T\ge T_{2|2}=J/\ln u_*=1.366675J$, where $u_*$ is the real root of $2u^3-3u^2-5=0$. \end{proposition} \emph{Proof.} For a product state with Bloch vectors $\mathbf n_i$, $\langle\mathbf S^2\rangle=2+|\sum_i\mathbf n_i|^2/4\ge2$, so every fully separable state has $\langle\mathbf S^2\rangle\ge2$, the bound of Ref.~\cite{Toth05} for $N=4$. Here $\langle\mathbf S^2\rangle=6x_2+2x_1=2+4x_2-2x_0$, so the state is entangled when $x_2<x_0/2$, that is, when $5e^{-3J/(2T)}<e^{3J/(2T)}$, or $T<3J/\ln5$. Conversely, averaging a product state over $U^{\otimes4}$ and over permutations gives a fully separable member of the family with the same $x_S$. The product states with tetrahedral Bloch vectors, $|{\uparrow\downarrow\uparrow\downarrow}\rangle$, $|{\uparrow\uparrow\uparrow\downarrow}\rangle$ and $|{\uparrow\uparrow\uparrow\uparrow}\rangle$ have $(x_0,x_2)=(2/9,1/9)$, $(1/3,1/6)$, $(0,1/4)$ and $(0,1)$, computed exactly. Their convex hull is bounded by $x_2\ge x_0/2$, $x_2\ge1/4-5x_0/8$, $x_2\le1-5x_0/2$ and $x_0\ge0$. With $u=e^{J/T}$ these conditions read $u\le5^{1/3}$, $u^3-3u^2+5\ge0$, $u\le3$ and true; the second holds for all $u>0$, so the Gibbs state lies in the hull, and is fully separable, for every $T\ge3J/\ln5$. For a $1|3$ cut the partial transpose has the eigenvalues $(x_0+10x_2-1)/36$, $(2-5x_0-2x_2)/12$, $(5-5x_0-2x_2)/60$ and $(2+7x_0-2x_2)/36$; for a $2|2$ cut, $(1-4x_0+2x_2)/18$, $(5x_0+8x_2-2)/18$, $(5+10x_0-2x_2)/90$, $(1-x_0-x_2)/9$ and $x_0/2$. On the Gibbs family $x_0+10x_2\ge1$ is $u\le\sqrt5$, $1-4x_0+2x_2\ge0$ is $2u^3-3u^2-5\le0$, $5x_0+8x_2\ge2$ is again $u^3-3u^2+5\ge0$, and with $Z=2u^3+9u^2+5$ the remaining eigenvalues are $6u^2(3-u)/(12Z)$, $(45u^2+15)/(60Z)$, $(18u^3+18u^2)/(36Z)$, $(30u^3+45u^2+15)/(90Z)$, $x_1/9$ and $x_0/2$, non-negative for $u\le3$ and hence wherever $u\le\sqrt5$, which gives the PPT conditions. \hfill$\square$\par The window between the PPT threshold of the $2|2$ cuts and full separability has relative width $36.4\%$. Separability across the cuts follows from an interval proof as in \cref{app:interval}: exactly verified certificates for one cut of each type at 10 temperatures from $T=1.367J$ to $T=1.8649J>3J/\ln5$, with rigorous margins, and the chord bound of \cref{lem:chord} evaluated in interval arithmetic with the exact spectrum show that every $1|3$ and every $2|2$ cut is separable for all $T\in[1.367J,3J/\ln5]$, the other cuts following by permutation symmetry. This interval proof does not use the block structure of \cref{sec:kn}, which makes separability across the cuts exact (\cref{cor:tet}); it confirms it independently for every $T\ge1.367J$, that is, everywhere except within $0.024\%$ of $T_{2|2}$ above the lower edge. The window is again visible in the susceptibility, since $\langle\mathbf S^2\rangle<2$ is exactly the full-separability boundary. It is missed by low DPS levels: the level-two and level-three tests detect entanglement only up to $1.60955J$ and $1.63002J$, well below $3J/\ln5$. The absence of a detected window for the Ising tetrahedron at levels two and three therefore does not exclude one.}

\newcommand{\IntervalSystems}{the icosahedral face, the XY ring and the cuts of the Heisenberg tetrahedron}

\newcommand{\IntN}{23}

\newcommand{\IntMarginMin}{$5.3\times10^{-7}$}
\newcommand{\IntMarginMax}{$1.2\times10^{-5}$}

\newcommand{\IntVarMin}{$25.84$}
\newcommand{\IntVarMax}{$27.01$}
\newcommand{\IntVar}{$28.95$}

\newcommand{\IntNeed}{$5.4\times10^{-6}$}

\newcommand{\IntWN}{seven}

\newcommand{\XyN}{6}

\newcommand{\XyWit}{one exactly verified level-two DPS witness}

\newcommand{\XyF}{$3.0887$}
\newcommand{\XyFN}{9}
\newcommand{\XyFTmax}{$40$}
\newcommand{\XyGapAbs}{20.8}

\newcommand{\XyText}{The certificates, which do not use the symmetry of the ring, confirm \cref{prop:xy} independently. Our numerical PPT threshold $2.5576$ and level-two and level-three DPS thresholds $3.08864$ agree with it; the DPS thresholds lie slightly below $T_{\rm SSI}$, so here the spin-squeezing inequality is the sharper entanglement test. The spectral projectors of $H$ are rational, and interval arithmetic bounds the distance between the binary64 and the exact Gibbs state by $3.5\times10^{-16}$ in trace norm. With these projectors, interval arithmetic confirms that the exact Gibbs state is NPT across every cut at $T=2.5575719$, $10^{-7}$ below $T_{\rm PPT}$. Certificates for the cut $0|12$ at six temperatures, with rigorous margins of at least $3.9\times10^{-5}$, one exactly verified level-two DPS witness, \cref{lem:chord} with $E_{\max}-E_{\min}=6$ and the permutation symmetry of the ring prove that for every $T\in[2.57,3.08]$ the Gibbs state is separable across every bipartition and not fully separable. Full-separability certificates at nine temperatures from $3.0887$ up to $40$, joined by \cref{lem:chord} to the maximally mixed state at $T=\infty$, which lies in the separable ball, prove, with the published three-qubit radius $c^2=4/5$~\cite{GB05}, that the ring is fully separable for every $T\ge3.0887$. The lowest certified temperature lies $0.0017\%$ above $T_{\rm SSI}$. An exactly verified level-two DPS witness at $T=3.0886$, carried over to the exact Gibbs state by the transfer bound, proves entanglement $0.0016\%$ below $T_{\rm SSI}$. The deposited script \texttt{xy\_exact.py} checks every step of the proof of \cref{prop:xy} in exact symbolic arithmetic. }
\newcommand{\FullAllHildN}{63}
\newcommand{\FullAllT}{$2.4113$}
\newcommand{\FullAllN}{62}
\newcommand{\FullAllMarginMin}{$4.9\times10^{-7}$}
\newcommand{\FullAllMarginMax}{$5.5\times10^{-2}$}
\newcommand{\FullAllTlast}{$31.9$}
\newcommand{\FullAllDelta}{$2.3\times10^{-11}$}

\newcommand{\TransferN}{51}
\newcommand{\TransferTot}{54}
\newcommand{\TransferRows}{280}
\newcommand{\TransferMaxDelta}{$2.1\times10^{-9}$}
\newcommand{\TransferMinRatio}{20}
\newcommand{\MarginCatCert}{$8.1\times10^{-9}$}

\newcommand{\MarginExtraCert}{$2.4\times10^{-9}$}
\newcommand{\MarginN}{340}
\newcommand{\DataAvail}{The exact certificates and witnesses for the icosahedral face, including the interval proofs, for the XY ring, for the transverse-field Ising blocks, for the centers of the three-spin windows of the molecular, lattice, field, anisotropy, bond-modulation and bond-disorder scans and of the kagome clusters with Dzyaloshinskii--Moriya and XXZ anisotropy, for the cuts of the Heisenberg tetrahedron, including the interval proof, for the four-spin windows, for the exact spin-squeezing violations and for the temperature grids above the reported thresholds, together with independent verification scripts, the data and the code that support the findings of this article, are openly available at \url{https://github.com/tsiendragon/pimatrix-thermal-multipartite-entanglement}. The certificates of the white-noise benchmarks with the published radii are deposited; those of the other benchmarks are not, but the code that regenerates them and its logs are.}

\newcommand{\SymNeed}{11}
\newcommand{\SymTot}{72}
\newcommand{\SymTotMinusNeed}{61}
\newcommand{\RadiusScanThree}{44 of 95}

\newcommand{\IcoFullPPTplain}{2.35989}

\newcommand{\IcoCutCertplain}{2.35993}

\newcommand{\IcoNPTplain}{2.3598918}

\newcommand{\IcoBallTwoplain}{8.36}
\newcommand{\IcoBallThreeplain}{21.72}

\newcommand{\NoisyExactGapplain}{9.8\times10^{-5}}

\newcommand{\IcoRhombusPPTplain}{2.84}

\newcommand{\ErrResplain}{4.9\times10^{-12}}
\newcommand{\ErrOrthplain}{1.8\times10^{-13}}

\newcommand{\ErrDeltaTminplain}{1.6629}

\newcommand{\ErrWopplain}{0.53}
\newcommand{\ErrWitplain}{2.2\times10^{-7}}
\newcommand{\RigOrthplain}{5.1\times10^{-13}}
\newcommand{\RigResplain}{5.2\times10^{-12}}
\newcommand{\RigAsmplain}{1.9\times10^{-12}}
\newcommand{\RigDeltaplain}{2.3\times10^{-11}}

\newcommand{\RigMarginFullplain}{4.9\times10^{-7}}
\newcommand{\RigMarginCutplain}{7.0\times10^{-7}}
\newcommand{\RigWitplain}{2.2\times10^{-7}}
\newcommand{\RigWFplain}{0.83}

\newcommand{\TetPPTtwoplain}{1.366675}
\newcommand{\TetIntLoplain}{1.367}
\newcommand{\IntTloplain}{2.3615}
\newcommand{\IntThiplain}{2.4101}
\newcommand{\IntClaimLoplain}{2.3615}
\newcommand{\IntClaimHiplain}{2.4101}

\newcommand{\IntDeltaplain}{2.3\times10^{-11}}

\newcommand{\IntRplain}{79.24}

\newcommand{\IntDHplain}{4.7\times10^{-11}}
\newcommand{\XyLoplain}{2.57}
\newcommand{\XyHiplain}{3.08}

\newcommand{\XyFplain}{3.0887}

\newcommand{\FullAllTplain}{2.4113}

\newcommand{\FullAllRadiusplain}{\sqrt{4/5}/8}

\newcommand{\MarginCatWitplain}{2.6\times10^{-4}}

\newcommand{\XyPPTexactplain}{2.5575719}
\newcommand{\XySSIexactplain}{3.0886480}

\input{sm_labels.tex}
\begin{document}

\title{Filtered separable balls: Exact separability certificates and thermal multipartite bound entanglement}

\author{Lilong Qian}
\email{qian.lilong@u.nus.edu}
\affiliation{Independent Research, Singapore}
\author{Teng Zhang}
\email{zhangteng@gxu.edu.cn}
\affiliation{Guangxi University, Nanning, China}

\begin{abstract}
Building on the separable-ellipsoid criterion of Wen et al.~\cite{Wen25}, we turn filtered separable balls into an exactly verifiable certification scheme: a closed-form block update optimizes the local filter, second-order cone programming with column generation combines filtered balls and product atoms, and every decomposition is rounded and checked in exact rational arithmetic. Verified error bounds and symmetric-extension witnesses then bracket thermal separability temperatures. Applied to all-to-all Heisenberg clusters, the scheme gives two exactly certified results. For the Kac-normalized model $H=(J/N)\sum_{i<j}\mathbf s_i\cdot\mathbf s_j$, every Gibbs state with $N\ge10^{12}$ and $t=T/J\in[49/100,99/200]$ is separable across every bipartition but not fully separable. For six spins with a single-bond defect of relative strength at most $10^{-5}$, two closed windows are certified: for $t\in[1.859199,1.859201]$ every cut is PPT while a $3|3$ cut is entangled, and for $t\in[2.299999,2.300001]$ every cut is separable while the state is not fully separable. We also give the partial-transpose spectrum of every cut in closed form and prove that full separability sets in exactly at the spin-squeezing temperature for up to \KnFaceNmax\ spins. These are model certificates, not experimental observations.
\end{abstract}

\maketitle

\section{Introduction}

Deciding whether a mixed state of a composite quantum system is separable is NP-hard in general~\cite{Gur03,Gha10}, although a randomized polynomial-time algorithm exists for any fixed constant gap to the separable set~\cite{Malavolta26}, and the separable set has no finite semidefinite representation beyond the smallest dimensions~\cite{Fawzi21}; see Refs.~\cite{GT09,Amico08} for reviews. Outer approximations of the separable set, such as the positive-partial-transpose (PPT) criterion~\cite{Peres96,Hor96} and its symmetric-extension hierarchy~\cite{DPS04,DPS05}, detect entanglement efficiently. Showing that a state is separable is a different task: it requires an explicit argument that the state lies inside the separable set, and the available inner approximations are much weaker.

The oldest inner approximation is the separable ball around the maximally mixed state, introduced in Refs.~\cite{Zyc98,Braun99,VT99} and sharpened in Refs.~\cite{GB02,GB03,GB05,Hil06,Hil07,QC21}. Separability of multipartite states with strong positive partial transpose and of completely symmetric states, which decompose into symmetric product states, has been studied in Refs.~\cite{Qian18,QC19,CCQS19,QCC20}. Recent work has enlarged it in two directions. Separable balls exist around every full-rank product state, and local filters turn these balls into separable ellipsoids~\cite{Ball23,Wen25}; local filtering and product approximations had earlier been used to compute the distance to the separable set~\cite{LMO06,Dahl07}. Adding finitely many product terms to an ellipsoid gives the generalized trace criterion (GTC), whose hierarchy is stated to cover the interior of the separable set~\cite{Wen25}. On the algorithmic side, Gilbert-type algorithms approximate the distance to the separable set~\cite{Pandya20,Shang18}, inner hierarchies and two-way algorithms converge to it from inside~\cite{HB05,NOP09}, and adaptive polytope approximations decide separability to about $10^{-4}$ accuracy for small and medium dimensions~\cite{Ohst24}. These algorithms return strong numerical evidence, but not a certificate that can be checked independently; for semidefinite certificates, rounding to rational numbers is the standard remedy~\cite{PP08}.

Thermal states are a natural testing ground for certificates, because their entanglement changes with a single parameter and is known to vanish above a constant temperature~\cite{Bakshi24,Putterman26}, with a sharp universal threshold for Pauli Hamiltonians of bounded degree~\cite{Kiani26}; in one dimension it is finite and short-ranged at every temperature~\cite{Bakshi26,Scalet26}. Fixing a conserved charge changes this: in canonical ensembles of models with an Abelian symmetry and in the singlet sector of SU(2)-symmetric Heisenberg models, entanglement persists up to arbitrarily high temperature~\cite{Negari25,Mo26}, whereas the Gibbs states considered here mix all sectors. What happens near the separability threshold is less clear. Multipartite entanglement can disappear abruptly on heating~\cite{Parez24}, and so can the negativity of bipartitions~\cite{Sherman16}. Neither observation decides whether the state is separable, and states that are separable across every bipartition but not fully separable, classified for three qubits in Refs.~\cite{DCT99,DC00,ABLS01}, have zero negativity for every cut; their entanglement is bound in the multipartite sense, since nothing can be distilled across any bipartition, and in volume the states that are PPT across every split far outnumber the biseparable ones~\cite{Lancien15}. Such states occur in thermal equilibrium: in the three-spin Heisenberg ring, invariance under $U^{\otimes3}$ makes PPT across each cut equivalent to separability, and a finite temperature window of this kind, an interval on which the state is separable across every cut but not fully separable, follows~\cite{Toth07}. Gibbs states of XY and Heisenberg rings of up to nine spins are PPT across every bipartition and yet violate optimal spin-squeezing inequalities, for clusters with all-to-all Heisenberg exchange the temperatures of both properties have been tabulated up to nine spins~\cite{Toth09}, pairwise thermal entanglement of fully connected spin models has been described in the random-phase approximation~\cite{Matera08}, bound entanglement of permutationally symmetric states has been constructed~\cite{TG09}, and for a four-spin Heisenberg model symmetric-extension tests of every bipartition reproduce the PPT thresholds, which suggests separability across every cut~\cite{Toth07}; further thermal bound entanglement has been inferred from PPT across cuts~\cite{Patane07,Ferraro08,Cavalcanti10}, and linear optimization over decompositions finds fully separable thermal states of a frustrated tetrahedron with anisotropic exchange~\cite{Pourkhodabakhshi26}. For three qubits a single exchange symmetry already makes PPT across a cut equivalent to separability (\cref{prop:swap}), so for symmetric triples such as the three-spin XY ring these results establish separability across the cuts; without such a symmetry or $U^{\otimes3}$ invariance they support, but do not prove, it. Rigorous bounds for separability come from separable balls and ellipsoids. For three spins of the frustrated icosahedral Ising molecule of Ref.~\cite{Parez24}, the ball around the maximally mixed state certifies full separability only from $T\approx22$; with the separable ellipsoids of Ref.~\cite{Wen25}, Ref.~\cite{Parez24} reports full separability from $T=2.5$ and the absence of genuine tripartite entanglement from $T=2.0$, but the first value rests on a three-qubit radius that applies only to trace-normalized operators (\cref{prop:radius}).

This paper develops the filtered-ball method into a complete certification scheme. Our contributions are as follows.
\begin{enumerate}[leftmargin=*,itemsep=2pt]
\item \emph{Optimal centers.} Optimizing the local filter in the filtered-ball criterion is the same problem as choosing the center of a separable ellipsoid, up to the free scale (\cref{prop:equiv}); the criterion itself is the ellipsoid criterion of Ref.~\cite{Wen25}. A closed-form block update has an exact descent formula, preserves positivity in the whole region relevant for certification, and its iterates converge to a stationary point (\cref{thm:block,thm:descent,thm:pd,thm:conv}). For two qubits the filter normal form can be a saddle, and the axial family is solved in closed form (\cref{thm:fnf,thm:axial}).
\item \emph{Radius bookkeeping.} With the conversion between free-scaling and trace-fixed radii of Gurvits and Barnum~\cite{GB03,GB05}, restated in \cref{prop:radius}, Hildebrand's radii~\cite{Hil06} imply that the free-scaling criterion for three qubits must use $c=\sqrt{16/19}\approx0.918$, not the trace-fixed value $0.970$ used in Ref.~\cite{Wen25}. Our statements about exact Gibbs states use only the published free-scaling radius $c^2=4/5$~\cite{GB05}.
\item \emph{Exact multi-center certificates.} Several filtered balls and product atoms are combined by second-order cone programming with column generation. Completeness on the interior of the separable set follows from the identity ball alone (\cref{thm:complete}), which also settles the covering property stated without proof for the generalized trace criterion in Ref.~\cite{Wen25}; the dual yields a witness when an exact oracle prices in no column (\cref{thm:witness}), and a Frank--Wolfe variant with an exact product-state oracle terminates after $O(1/(c^2\delta^2))$ oracle calls at separability depth $\delta$ (\cref{thm:finite}); our implementation prices heuristically, so a run that stops without a certificate returns only a candidate witness. An absorption lemma, the generalized trace criterion of Ref.~\cite{Wen25} read as an error bound (\cref{lem:absorb}), turns approximate decompositions into certificates verified in exact rational arithmetic. The scheme extends to biseparability (\cref{thm:bisep}).
\item \emph{Benchmarks.} All random separable test states are certified in floating point, with $c^2=16/19$ for three qubits, and a subsample of 70 in exact arithmetic; near-boundary states are compared with Gilbert-type and adaptive-polytope baselines, and exactly verified white-noise thresholds for multiqubit states lie at most \NoisyMaxBelow\ below the best numerical values and at most \NoisyExactGap\ below the known exact values, which are quoted to three or four digits.
\item \emph{Thermal multipartite bound entanglement.} Exactly verified symmetric-extension witnesses and certificates bracket separability temperatures from both sides, and verified error bounds and a convexity argument carry pointwise statements to the exact Gibbs state and to temperature intervals (\cref{app:fp,app:interval}). Where symmetry suffices we give exact results for whole states: for three qubits an exchange symmetry makes PPT across a cut equivalent to separability (\cref{prop:swap}), which solves the XY ring of Ref.~\cite{Toth07} exactly (\cref{prop:xy}); for clusters with all-to-all Heisenberg exchange, \cref{lem:blocks} reduces every cut to Heisenberg dimers, whose partial-transpose spectrum we give in closed form (\cref{prop:dimer}). With Breuer's characterization of two spins $3/2$~\cite{Bre05}, the window of six spins is exact and is preceded by a range in which every cut is PPT and the state is nevertheless entangled across a cut (\cref{prop:six}), and exactly verified symmetric-extension certificates show the same for five, seven, eight and nine spins and locate their lower edges to a relative $\KnCutGapMax$ or better (\cref{prop:pptent}); full separability sets in exactly at the spin-squeezing temperature for up to \KnFaceNmax\ spins (\cref{prop:full}); mixtures of pairs of spin coherent states, whose weights solve a truncated Hausdorff moment problem (\cref{lem:coh}), and product-state certificates for the largest blocks prove that the window exists for every $N\le\KnMomNmax$, with its lower edge within a relative $\KnPolyGapMax$ of the PPT temperature for $N\ge\KnMomNmin$ (\cref{prop:allN}); and the range in which the state is PPT across every cut and not fully separable never closes and, by the expansion of Eq.~\eqref{eq:largeN}, widens to a relative width of $100\%$ as $N\to\infty$. For Heisenberg lattices the classification of Ref.~\cite{EW01} ties the window of the reduced state of a triangle to the energy per bond (\cref{thm:su2,cor:lat}). Without such symmetry the certificates decide: the face of the icosahedral molecule is separable across every cut yet entangled for every $T\in[\IntClaimLoplain,\IntClaimHiplain]$ and fully separable for every $T\ge\FullAllTplain$; in \SymNeed\ of the \SymTot\ further three-spin windows verified at their centers some cut has no exchange symmetry (\cref{sec:other,app:cat}).
\end{enumerate}

Several ingredients are known, and we restate them for completeness: the criterion of Eq.~\eqref{eq:F} and \cref{prop:equiv} are the ellipsoid criterion of Ref.~\cite{Wen25} in other coordinates, \cref{lem:absorb} is its generalized trace criterion, \cref{prop:radius} is the radius conversion of Refs.~\cite{GB03,GB05}, \cref{thm:complete}(i) is elementary, \cref{thm:witness} is conic duality, \cref{thm:finite} combines the Frank--Wolfe bound of Ref.~\cite{Jaggi13} with ball absorption, \cref{thm:su2} combines Schur--Weyl duality with the classification of Ref.~\cite{EW01}, \cref{prop:swap} is an elementary consequence of the PPT criterion for $2\otimes3$ systems~\cite{Hor96}, \cref{lem:blocks} follows from Schur--Weyl duality, with the separability of two-spin SU(2)-invariant states taken from Refs.~\cite{Sch03,Bre05,Bre06}, Eq.~\eqref{eq:ptspec} is standard recoupling, the six-spin edge applies the characterization of Ref.~\cite{Bre05}, and the PPT and spin-squeezing temperatures of the all-to-all clusters for $N\le9$ are those of Ref.~\cite{Toth09}. New are the closed-form block update with its exact descent, automatic positivity and convergence; the two-qubit landscape; the exact pipeline with robust margins, verified transfer to the exact Gibbs state and the chord bound for intervals; the consequences of the radius conversion for criteria in the literature; the exact solution of the XY ring; the reduction of all-to-all clusters to dimers, the closed-form binding channel of their partial transposes, separability across the cuts and the exact or certified lower edges, the exactly verified symmetric-extension certificates of PPT entangled cuts, the exact full-separability edge for $N\le\KnFaceNmax$, the coherent-pair moment criterion and the windows for $N\le\KnMomNmax$ and the large-$N$ asymptotics; the lattice criterion, in which the partial-transpose boundary of the Eggeling--Werner family becomes the lower edge of separability across every cut of a triangle; and the location of the window by linked-cluster expansions. The rounding of numerical solutions to rational certificates with a slack that absorbs the rounding error follows Ref.~\cite{PP08}, in the spirit of verified semidefinite programming~\cite{VSDP08}.

A companion Letter~\cite{Letter} presents the results for whole clusters: exact and certified edges of the regime in which thermal states are separable across every bipartition and yet entangled, the exactness of the spin-squeezing inequality for full separability, cuts that are PPT and yet entangled for five to twenty spins, the windows for up to \KnMomNmax\ spins, the PPT edge and a PPT range that is not fully separable for every number of spins, and the large-$N$ asymptotics. The present paper contains the method, all proofs, the benchmarks and the complete thermal results. \Cref{sec:balls,sec:center,sec:landscape} develop the single-center criterion, \cref{sec:multi} the multi-center scheme and its exact verification, \cref{sec:bench} the benchmarks and \cref{sec:thermal} the applications to thermal states; \cref{sec:disc} discusses limitations and open questions, and the appendixes contain the remaining proofs and the verification protocols.

\section{Filtered separable balls}\label{sec:balls}

\subsection{Setting and radii}

Let $\mathcal H=\bigotimes_{i=1}^m\C^{d_i}$ with $D=\prod_id_i$. We write $\SEP$ for the closed convex cone of unnormalized fully separable operators on $\mathcal H$, and $\fro{\cdot}$ for the Frobenius norm. A product filter is an invertible operator $A=\bigotimes_iA_i$. Product filters map $\SEP$ onto itself, and we write $W=A^\dagger A=\bigotimes_iP_i$ with $P_i=A_i^\dagger A_i\succ0$.

\begin{definition}
A number $c>0$ is a \emph{free-scaling separable radius} for $(d_1,\dots,d_m)$ if every Hermitian $X$ with $\fro{X-\id}\le c$ is separable. A number $c_n>0$ is a \emph{trace-fixed separable radius} if every Hermitian $X$ with $\Tr X=D$ and $\fro{X-\id}\le c_n$ is separable.
\end{definition}

For two parties, $c=1$ is a free-scaling radius for all local dimensions~\cite{GB02}. For $m\ge3$ qubits, Theorem~4.1 of Ref.~\cite{Hil06} gives a ball of unnormalized states around $\id$, that is, a free-scaling radius:
\begin{equation}\label{eq:hild}
c_u(m)=\frac{2^{m/2}}{\sqrt{\tfrac{17}{2}\,3^{m-3}+1}},\qquad c_u(m)^2=\frac{2^{m+1}}{17\cdot3^{m-3}+2},
\end{equation}
so $c_u(3)^2=16/19$ and $c_u(4)^2=32/53$. The two notions of radius are related as follows.

\begin{proposition}[Radius conversion~\cite{GB03,GB05}]\label{prop:radius}
Let $\mathcal S\subset\Herm(D)$ be a closed convex cone and $0<c_u<\sqrt D$. The ball $\{X:\fro{X-\id}\le c_u\}$ lies in $\mathcal S$ if and only if the trace-fixed ball $\{X:\Tr X=D,\ \fro{X-\id}\le c_n\}$ lies in $\mathcal S$, where
\begin{equation}
\frac1{c_u^2}=\frac1{c_n^2}+\frac1D .
\end{equation}
\end{proposition}

This equivalence is Proposition~6 of the arXiv version of Ref.~\cite{GB03} (see also Proposition~2 of Ref.~\cite{GB05}), stated there for unit-trace states as $\fro{\rho-\id/D}\le c_u/\sqrt{D(D-c_u^2)}$; our proof (\cref{app:radius}) observes that both balls generate the same circular cone around $\id$. The trace-fixed radius corresponding to Eq.~\eqref{eq:hild} is $c_n=\sqrt{54/17}\,(2/3)^{m/2}$. This is the qubit branch of the constant in Ref.~\cite{Wen25}, which therefore has to be converted before it is used in a free-scaling criterion. For three qubits the conversion changes the radius from $0.970$ to $0.918$. The conversion is needed because Hildebrand's radii bound Euclidean balls of unnormalized operators around the identity, without a trace constraint (Theorems~3.17 and~4.1 of Ref.~\cite{Hil06}), so they are free-scaling radii, whereas the constant of Ref.~\cite{Wen25} is the corresponding radius for operators of fixed trace. Theorems~3.17 and~4.1 of Ref.~\cite{Hil06} are proven in a preprint, and Corollary~3.9 of Ref.~\cite{Hil07} quotes the resulting bound in its trace-fixed form $\sqrt{54/17}\,6^{-m/2}$ for unit-trace states. The largest three-qubit radius with a published proof is the free-scaling radius $c^2=4/5$ of Theorem~1 of Ref.~\cite{GB05}, $r^2=d^m/[(2d-1)^{m-2}(d^2-1)+1]$ for unnormalized operators around $\id$ without a trace constraint. We therefore verified every statement about full separability of an exact three-qubit Gibbs state with radii no larger than $c^2=4/5$: the icosahedral face for every $T\ge\FullAllTplain$ (\cref{app:interval}), and the XY ring for every $T\ge\XyFplain$ (\cref{sec:xy}); the TFIM$_3$ certificates of \cref{tab:tfim}, statements about binary64 states, also pass with $c^2=4/5$, and the four-site certificate at $T=1.54$ with the published four-qubit radius $c^2=4/7$ of the same theorem. The other full-separability values, namely the random benchmarks of \cref{tab:random}, the near-boundary and noisy-state benchmarks of \cref{tab:stress,tab:noisy}\NoisyRadiusNote, single-center and identity-ball thresholds, the lowest certificates at other fields, on grids and in the catalog (\cref{tab:mol,tab:lat,tab:field}, \cref{fig:summaryP}) and the Ising-chain blocks, use $c^2=16/19$ or $32/53$ from Ref.~\cite{Hil06} and are marked as such; \texttt{radius\_scan.py} lists which deposited certificates also pass with the published radii (\RadiusScanThree\ of the three-qubit certificates). Separability across a cut uses the published bipartite radius $1$~\cite{GB02} and entanglement is proven by witnesses, so the windows themselves do not depend on Ref.~\cite{Hil06}.

\subsection{The filtered-ball criterion}

For a state $\rho$ and a product filter $A$ with $W=A^\dagger A$ we define
\begin{equation}\label{eq:F}
F(P_1,\dots,P_m)=\frac{\Tr[\rho W\rho W]}{(\Tr[\rho W])^2}.
\end{equation}

\begin{remark}\label{rem:sopt}
Let $X_0=A\rho A^\dagger$. Then $\min_{s>0}\fro{sX_0-\id}^2=D-1/F$ whenever $\Tr[\rho W]>0$. Consequently, if $c$ is a free-scaling radius, $\Tr[\rho W]>0$ and $F\le\tau_c:=1/(D-c^2)$, then $\rho$ is separable. The condition $\Tr[\rho W]>0$ holds automatically for $\rho\succeq0$, $\rho\ne0$, but must be checked for the residuals of \cref{sec:multi}.
\end{remark}

\begin{proposition}[Equivalence with separable ellipsoids]\label{prop:equiv}
Let $\rho_i=P_i^{-1}/\Tr P_i^{-1}$ and $\rho_{\rm prod}=\bigotimes_i\rho_i$. Then $A\rho A^\dagger=\lambda\,U\rho_{\rm prod}^{-1/2}\rho\,\rho_{\rm prod}^{-1/2}U^\dagger$ for a local unitary $U$ and a constant $\lambda>0$. Optimizing the filter in \cref{rem:sopt}, whose scale is free, is therefore the same as optimizing, up to that scale, the center $\rho_{\rm prod}$ of the separable ellipsoid of Ref.~\cite{Wen25} over all full-rank product states.
\end{proposition}

With the inner product $\langle X,Y\rangle_\rho=\Tr[\rho X\rho Y]$ on Hermitian operators, $F(W)=1/(D\cos^2\theta_\rho(W,\rho^{-1}))$. Hence the optimal center is the best product approximation of $\rho^{-1}$ in the $\rho$-weighted geometry, which is a weighted rank-one tensor approximation problem.

\section{The optimal center}\label{sec:center}

Throughout this section $\rho\succ0$. Fix $i$ and let $Q=\bigotimes_{j\ne i}P_j$, $\sigma=(\id\otimes Q^{1/2})\rho(\id\otimes Q^{1/2})$ (with factor $i$ first), and let $\sigma_{jk}$ denote the $d_i\times d_i$ blocks of $\sigma$ in a basis of the other factors. Define
\begin{equation}
\mathcal M(P)=\sum_{j,k}\sigma_{jk}P\sigma_{jk}^\dagger,\qquad C=\sum_j\sigma_{jj}.
\end{equation}

\begin{theorem}[Block structure]\label{thm:block}
$\mathcal M$ is completely positive and self-adjoint, and $\langle P,\mathcal M(P)\rangle\ge\lambda_{\min}(\sigma)^2(D/d_i)\fro P^2$. As a function of $P_i$,
$F=\langle P_i,\mathcal M(P_i)\rangle/(\Tr[CP_i])^2$. Over Hermitian $P_i$ with $\Tr[CP_i]\ne0$ the minimum is $F_i^*=1/\Tr[C\mathcal M^{-1}(C)]$, attained at $P_i^*=\mathcal M^{-1}(C)$.
\end{theorem}

\begin{theorem}[Exact descent]\label{thm:descent}
Let $\hat P=P_i/\Tr[CP_i]$ and $\hat P^*=P_i^*/\Tr[CP_i^*]$. For every $t\in\R$,
\begin{equation}
F\big((1-t)\hat P+t\hat P^*\big)=F_i^*+(1-t)^2\big(F(\hat P)-F_i^*\big).
\end{equation}
\end{theorem}

Since $P_i\succ0$ and $C\succ0$, $\Tr[CP_i]>0$ and $\hat P\succ0$, and for $t\ge0$ the block stays positive definite for every step $t<t_{\max}=1/(1-\lambda_{\min}(\hat P^{-1/2}\hat P^*\hat P^{-1/2}))$, a supremum that is not attained (and $t_{\max}=\infty$ if $\lambda_{\min}\ge1$); the decrease achieved by any admissible step is known in closed form. No line search is needed.

\begin{theorem}[Automatic positivity]\label{thm:pd}
Let $\omega_i=1/(D-D/d_i)$. If $P_i\succ0$ and $F<\omega_i$, then $P_i^*\succ0$.
\end{theorem}

\begin{corollary}\label{cor:pd}
Let $\omega=\min_i\omega_i=1/(D-D/d_{\max})$ and $m\ge2$. Every free-scaling radius satisfies $c\le1$, so $\tau_c<\omega$. Every certifiable filter therefore lies in the region where the closed-form update is a full step. Moreover, if Hermitian factors $P_i$ satisfy $F\le\tau_c$, then all $P_i$ can be chosen positive definite after changing the signs of an even number of factors, which leaves $W$ unchanged; this uses $\Tr[XW]>0$, which the criterion requires, since a negative definite $W$ would need an odd number of sign changes.
\end{corollary}

\begin{theorem}[Convergence]\label{thm:conv}
Run the cyclic closed-form update with normalization $\Tr P_i=1$ from an initial point with $F^0<\omega$. Then every update is a full step, $F$ decreases strictly until a stationary point is reached, the iterates remain in a compact subset of $\{(P_1,\dots,P_m):P_i\succ0,\ \Tr P_i=1\}$, and the whole sequence converges to a single stationary point with finite length $\sum_k\fro{P^{k+1}-P^k}<\infty$.
\end{theorem}

The proof uses the Kurdyka--{\L}ojasiewicz framework of Ref.~\cite{ABS13}; see \cref{app:proofs}. We do not prove a convergence rate. \Cref{thm:conv} guarantees convergence to a stationary point, not to a minimum. Initializing at the inverse marginals, $P_i=\rho_i^{-1}$, satisfies $F^0<\omega$ for 1629 of the 1640 benchmark states of \cref{sec:bench}, and a safeguarded step $t=\min\{1,\theta t_{\max}\}$ handles the remaining cases, which lie outside the hypotheses of \cref{thm:conv}. When the marginals are maximally mixed, as for all Bell-diagonal states, this initial point is the filter normal form, which is stationary (\cref{thm:fnf}) and can be a saddle; \cref{alg:center} therefore restarts from random positive factors when it ends above $\tau_c$.

\begin{algorithm}[t]
\caption{Optimal filtered center}\label{alg:center}
\begin{algorithmic}[1]
\Require state $\rho\succ0$, factors $P_i^{(0)}=\rho_i^{-1}$, $\theta\in(0,1)$, tolerance $\epsilon$, number $R$ of restarts
\Repeat
\For{$i=1,\dots,m$}
\State form $\sigma$, $\mathcal M$, $C$; solve $\mathcal M(P^*)=C$
\State $t\gets1$ if $\hat P^{-1/2}\hat P^*\hat P^{-1/2}\succ0$, else $t\gets\min\{1,\theta t_{\max}\}$
\State $P_i\gets(1-t)\hat P+t\hat P^*$, normalized to unit trace
\EndFor
\Until{relative decrease of $F$ below $\epsilon$}
\State if $F>\tau_c$ and fewer than $R$ restarts were made, restart from random positive factors
\State \Return the best $P_1,\dots,P_m$ and $F$; certify if $F\le\tau_c$
\end{algorithmic}
\end{algorithm}

\section{The optimization landscape}\label{sec:landscape}

\begin{theorem}[Stationarity]\label{thm:stat}
Let $X=A\rho A^\dagger$. The filter is stationary if and only if, for every $i$,
\begin{equation}
\frac{\Tr_{\bar i}X^2}{\Tr X^2}=\frac{\Tr_{\bar i}X}{\Tr X}.
\end{equation}
\end{theorem}

Writing $X=\id+E$ with $\Tr E=0$, this reads $(D-\fro E^2)\Tr_{\bar i}E=\fro E^2(D/d_i)\id-D\Tr_{\bar i}E^2$. The local marginals at the optimum therefore differ from the maximally mixed ones only at second order. This explains why the filter normal form (FNF)~\cite{VDD01,VDD03} is already a good center.

By the Lorentz singular value decomposition of the correlation matrix (Theorem~3 of Ref.~\cite{VDD01}), every full-rank two-qubit state is mapped by invertible local filters, exactly and not only in a limit, to a multiple of $X_t=\id+\sum_{l=1}^3t_l\sigma_l\otimes\sigma_l$; the non-diagonal normal forms of that theorem occur only for rank-deficient states. Since $F$ is invariant under local filters up to the choice of center, $\min F$ depends only on $t$.

\begin{theorem}[Two-qubit classification]\label{thm:fnf}
For two qubits the FNF point is always stationary. Let $s_2=\sum_lt_l^2$. If $1+2t_l^2-s_2>|t_l|(3-s_2)$ for every $l$, it is a strict local minimum modulo local unitaries and scaling. If the reverse strict inequality holds for some $l$, it is a saddle point.
\end{theorem}

\begin{theorem}[Axial family]\label{thm:axial}
For $X_t=\id+t\,\sigma_z\otimes\sigma_z$ with $|t|<1$,
\begin{equation}
\min F=\begin{cases}(1+t^2)/4,&|t|\le\sqrt2-1,\\ 2|t|/(1+4|t|+t^2),&\sqrt2-1\le|t|<1,\end{cases}
\end{equation}
and for $|t|>\sqrt2-1$ the minimizer is not unique: the two minimizers are exchanged by the swap of the qubits, so the optimal filter breaks the swap symmetry of $X_t$. In particular $\min F<1/3$ on the whole separable segment $|t|<1$, whereas the unfiltered ball certifies only $|t|\le1/\sqrt3$.
\end{theorem}

Initializing at the exact FNF point can therefore stop at a saddle, and an exact block update cannot leave it. On the Bell-diagonal octahedron $\sum_l|t_l|\le1$, the FNF ball is the inscribed sphere and certifies exactly $\pi/(3\sqrt3)\approx60.5\%$ of the volume; \cref{alg:center} with six random initializations certifies $(87.6\pm0.9)\%$ (1500 uniform samples, binomial standard error). \Cref{thm:localopt} in \cref{app:proofs} gives a local optimality condition for general systems.

\section{Multi-center certificates}\label{sec:multi}

\subsection{Filtered-ball cones and duality}

For a product $W\succ0$ with $V=W^{-1}$ and a free-scaling radius $c$, define the cone
\begin{equation}
\mathcal L_W=\big\{X:\ \fro{W^{1/2}XW^{1/2}}\le\Tr[WX]/\sqrt{D-c^2}\big\}.
\end{equation}
By \cref{rem:sopt}, $\mathcal L_W\subset\SEP$.

\begin{remark}\label{prop:dual}
$\mathcal L_W$ is a second-order cone with dual cone $\mathcal L_W^*=\{Z:\Tr[ZV]\ge c\,\fro{V^{1/2}ZV^{1/2}}\}$.
\end{remark}

The basic tool for exact certification is the following observation. In substance it is the generalized trace criterion of Ref.~\cite{Wen25}, Theorem~2, with $W$ the inverse of their ellipsoid matrix; we use it to absorb numerical errors.

\begin{lemma}[Error absorption]\label{lem:absorb}
Let $W\succ0$ be a product, $\sigma\in\SEP$, $\mu>0$ and $E$ Hermitian with $\fro{W^{1/2}EW^{1/2}}\le c\mu$. Then $\sigma+\mu W^{-1}+E\in\SEP$.
\end{lemma}

\begin{proof}
$W^{1/2}(\mu W^{-1}+E)W^{1/2}=\mu\id+W^{1/2}EW^{1/2}$ lies in the free-scaling ball of radius $c\mu$ around $\mu\id$, hence is separable. Conjugating with the product filter $W^{-1/2}$ preserves separability.
\end{proof}

\Cref{lem:absorb} turns an approximate product decomposition into an exact one. Given product vectors $v_j$ and a center $W$, the residual $R=\rho-\sum_jv_jv_j^\dagger$ is certified if and only if $\Tr[RW]>0$ and $F(R;W)\le\tau_c$, since $F$ is invariant under $R\to-R$. The slack is largest when $R\propto W^{-1}$, where $F=1/D$.

\subsection{Completeness, witnesses and termination}

Given centers $W_1,\dots,W_K$ and product atoms $A_j=\proj{\pi_j}$, the master problem is the second-order cone program
\begin{equation}\label{eq:master}
\begin{aligned}
\min\ r\quad\text{s.t.}\quad&\sum_k\rho_k+\sum_j\alpha_jA_j=\rho+\frac rD\id,\\
&\rho_k\in\mathcal L_{W_k},\quad\alpha_j\ge0,
\end{aligned}
\end{equation}
with dual
\begin{equation}
\begin{aligned}
\max\ -\Tr[Z\rho]\quad\text{s.t.}\quad&\Tr Z=D,\quad Z\in\mathcal L_{W_k}^*,\\
&\Tr[ZA_j]\ge0.
\end{aligned}
\end{equation}
A value $r\le0$ attained by an exact decomposition certifies separability; in floating point we require $r<0$, so that \cref{lem:absorb} can absorb the numerical error. The dual variable $Z$ prices new columns: a new atom is useful if $\bra\pi Z\ket\pi<0$ for a product vector $\pi$, and a new center is useful if $g(V)=\Tr[ZV]/\fro{V^{1/2}ZV^{1/2}}<c$ for a product $V\succ0$; the denominator is positive because $\Tr Z=D$ excludes $Z=0$.

\begin{proposition}[Completeness]\label{thm:complete}
(i) For every $\rho$ in the interior of $\SEP$, problem~\eqref{eq:master} with the single center $W=\id$ and at most $D^2$ product atoms has a feasible point with $r\le0$. (ii) Every operator in the interior of $\SEP$ is a sum of at most $D^2$ elements of $\bigcup_W\mathcal L_W$.
\end{proposition}
Part (i) is elementary: $\rho-\delta\id\in\SEP$ for some $\delta>0$, so $\rho-\delta\id$ is a sum of at most $D^2$ pure product states by Carath\'eodory's theorem, and $\delta\id\in\mathcal L_\id$. It already settles the statement of Ref.~\cite{Wen25} that subtracting more product terms in the generalized trace criterion covers the interior of $\SEP$. Part (ii) shows that filtered balls alone suffice.

\begin{theorem}[Certificate or witness]\label{thm:witness}
If $g(V)\ge c$ for every product $V\succ0$, then $Z$ is block positive. In that case $\Tr[Z\rho]<0$ makes $Z$ an entanglement witness for $\rho$. Conversely, every block-positive $Z\ne0$, rescaled to $\Tr Z=D$, satisfies all dual constraints.
\end{theorem}
The hypothesis requires exact pricing over all product $V$. \Cref{alg:multi} prices heuristically, so a dual variable at which it stops is only a candidate witness, whose block positivity must be established separately; our entanglement statements use the symmetric-extension witnesses of \cref{app:dps} instead.

The \emph{separability depth} of a state is $\delta(\rho)=\max\{\mu\ge0:\rho-\mu\id\in\SEP\}$. It is positive exactly on the interior of $\SEP$.

\begin{theorem}[Finite termination]\label{thm:finite}
Let $\Tr\rho=1$ and $\delta=\delta(\rho)>0$. For $\mu_j=2^{-j}/D$, run $k_j=\lceil8/(c^2\mu_j^2)\rceil$ Frank--Wolfe steps with step sizes $\gamma_k=2/(k+2)$ over $\{\sigma\in\SEP:\Tr\sigma=1-D\mu_j\}$ towards $\rho-\mu_j\id$, using an exact linear minimization oracle over product states. For $j=0,1,\dots$, stop at the first $j$ whose residual $E_j=\rho-\mu_j\id-\sigma^{(j)}$, with $\sigma^{(j)}$ the last iterate, satisfies $\fro{E_j}\le c\mu_j$. This test needs no knowledge of $\delta$, it is met at the latest at the first $j$ with $\mu_j\le\delta$, and when it is met the atoms of $\sigma^{(j)}$ make problem~\eqref{eq:master} with the single center $W=\id$ feasible with $r\le0$, together with an explicit certificate. The total number of calls to the exact linear minimization oracle over product states, itself an NP-hard problem in general, is at most $128/(3c^2\delta^2)+\log_2(2/(D\delta))+1$.
\end{theorem}

\begin{proof}
For $\mu\le\delta$ the target $\rho-\mu\id$ lies in the compact set $\mathcal S_\mu=\{\sigma\in\SEP:\Tr\sigma=1-D\mu\}$, whose extreme points are multiples of pure product states and whose Frobenius diameter is at most $\sqrt2$. The objective $f(\sigma)=\fro{\rho-\mu\id-\sigma}^2$ has curvature constant at most $4$, so the Frank--Wolfe iterates satisfy $f(\sigma_k)\le8/(k+2)$~\cite{FW56,Jaggi13}. After $k_j$ steps, $E=\rho-\mu\id-\sigma_k$ has $\fro E\le c\mu$, so the stopping test is met at the latest at the first $j^*$ with $\mu_{j^*}\le\delta$. Whenever it is met, for any $j$, \cref{lem:absorb} with $W=\id$ certifies $\rho=\sigma^{(j)}+\mu_j\id+E_j$. Summing the geometric series up to $\mu_{j^*}>\delta/2$ gives the bound. For $j=0$, $\mathcal S_{\mu_0}=\{0\}$ and the test reduces to the ball criterion $\fro{\rho-\id/D}\le c/D$.
\end{proof}

Because product filters map certificates to certificates, running the method on a locally filtered and renormalized copy $A\rho A^\dagger/\Tr[A\rho A^\dagger]$ gives the same bound with $\delta$ replaced by the depth of that copy, so with a good filter the oracle complexity is governed by the SLOCC-optimal depth. The theorem analyzes a Frank--Wolfe variant of the scheme with the single center $\id$ and an exact product-state oracle, which is itself NP-hard in general. \Cref{alg:multi} differs in two ways: it prices columns with the dual variable of the master problem, and it uses approximate oracles, alternating eigenvector iterations (``seesaw''). We prove no rate for it; adding columns can only lower the value of the master problem, and in practice it needs far fewer columns than the bound. Near the boundary of $\SEP$, where the thermal states of \cref{sec:thermal} lie, $\delta$ is so small that the bound of \cref{thm:finite} is far too large to be of practical use; its value is theoretical.

\begin{remark}[Local-filter covariance]\label{prop:slocc}
For a product filter $A$, $X\in\mathcal L_W$ if and only if $AXA^\dagger\in\mathcal L_{A^{-\dagger}WA^{-1}}$, and product atoms map to product atoms. Certificates for $\rho$ and for $A\rho A^\dagger$ are in bijection, and dual witnesses transform as $Z\mapsto A^{-\dagger}ZA^{-1}$.
\end{remark}

\begin{theorem}[Biseparability]\label{thm:bisep}
Replace product filters by cut-product filters $W=P_S\otimes P_{\bar S}$ with radius $c=1$ for every bipartition $S|\bar S$, and product atoms by vectors that are product across some cut. Then the master problem certifies biseparability. \Cref{thm:complete,thm:witness,thm:finite} hold with $\SEP$ replaced by the biseparable cone. In particular, a dual variable $Z$ with $\Tr[Z\rho]<0$ witnesses genuine multipartite entanglement once it is shown to be block positive with respect to every cut, for instance by a decomposition of each cut-restricted form; passing the heuristic pricing tests is not enough.
\end{theorem}

\subsection{Algorithm and exact verification}

\Cref{alg:multi} combines column generation with a continuous polishing stage. Near the boundary of $\SEP$, column generation converges slowly, as the sublinear rate of \cref{thm:finite} suggests. Polishing optimizes the atoms and the center jointly by minimizing $F(R;W)$ with $R=\rho-\sum_jv_jv_j^\dagger$, starting from the heaviest atoms of the master solution. Keeping every generated atom in the master problem, instead of discarding atoms with zero weight, makes column generation alone succeed for most near-boundary states (\cref{tab:stress}); it also lowered the certified full-separability temperature of the icosahedral face in \cref{sec:thermal} from $2.4298$, obtained with discarding and polishing, to \IcoFullCert. In the three-site full-separability certificates of \cref{sec:thermal} the polished residual reached $R\propto W^{-1}$ to solver accuracy, the point of maximal slack in \cref{lem:absorb}, where $F=1/D$.

\begin{algorithm}[t]
\caption{Multi-center certification}\label{alg:multi}
\begin{algorithmic}[1]
\Require state $\rho$, partitions with radii (full or bi-separability)
\State run \cref{alg:center} for each partition; \Return if $F\le\tau_c$
\State initialize centers $\{\id,W^*\}$, atoms $\emptyset$
\Repeat
\State solve problem~\eqref{eq:master}; \Return certificate if $r<0$ and every piece passes its test
\State add product atoms with $\bra\pi Z\ket\pi<0$ (seesaw), re-center pieces with \cref{alg:center}
\State if no atom is found, add centers with $g(V)<c$ (gradient descent on $g$)
\Until{iteration or time limit}
\State polish: minimize $F(\rho-\sum_jv_jv_j^\dagger;W)$ over the $u$ heaviest atoms and $W$
\State \Return certificate if $F\le\tau_c$
\end{algorithmic}
\end{algorithm}

Every certificate is checked in exact rational arithmetic. The floating-point data are converted to fractions with their exact binary values. Each atom is rebuilt as an exact Kronecker product of its factor vectors, the residual is recomputed exactly, positive definiteness of every filter factor is checked by exact $LDL^\dagger$ elimination, and the inequality $\Tr[XWXW](D-c^2)\le(\Tr[XW])^2$ is evaluated with $c^2$ rational. The certified margin of a certificate is the largest Frobenius radius $\epsilon$ such that every Hermitian perturbation of norm at most $\epsilon$ can be absorbed into one of its pieces; by \cref{lem:absorb} it is at least $\max_k\fro{Y_k}\sin(\theta_k-\phi_k)/\lVert W_k^{1/2}\rVert_{\rm op}^2$, where $Y_k=W_k^{1/2}X_kW_k^{1/2}$, $\phi_k$ is the angle between $Y_k$ and $\id$, and $\sin\theta_k=c_k/\sqrt D$. This expression is the distance from $Y_k$ to the boundary of the circular cone of the piece, divided by $\lVert W_k^{1/2}\rVert_{\rm op}^2$, and is therefore itself a valid lower bound; \cref{tab:grid} reports it evaluated in floating point. A positive margin shows that the conclusion does not depend on the last digits of $\rho$. The rigorous margins of \cref{app:fp} equal $\fro{Y_k}\sin(\theta_k-\phi_k)/[(\cos\theta_k+\sin\theta_k)\lVert W_k\rVert_{\rm op}]$, smaller by the factor $\cos\theta_k+\sin\theta_k\ge1$, and are evaluated in exact arithmetic with an upper bound on $\lVert W_k\rVert_{\rm op}=\lVert W_k^{1/2}\rVert_{\rm op}^2$.

\section{Benchmarks}\label{sec:bench}

All computations use \texttt{numpy}, \texttt{scipy}, the conic solver Clarabel~\cite{Clarabel} (called directly for the master problem and through CVXPY~\cite{CVXPY} for SDP baselines), and two shared CPU cores. Every certificate in \cref{tab:stress,tab:noisy,tab:pptent} and \cref{sec:thermal} passed the exact check of \cref{app:exact}. For the large random ensembles of \cref{tab:random} we checked a subsample of 70 certificates in exact arithmetic ($2\otimes3$, $3\otimes3$ and three qubits, single and multi-center), and all of them passed.

\subsection{Random separable states}

\Cref{tab:random} uses two random ensembles: $K$ Haar-random product vectors with Dirichlet weights, and the same states after a random local filter. Three observations stand out. First, optimizing the center never lowers the number of certified states, and it raises it in eight of the ten ensembles. The gain is largest for filtered (``skew'') states: there the inverse-marginal center loses up to two thirds of its certificates, while the optimal center certifies comparable numbers in both ensembles, in line with \cref{prop:slocc}. Second, single centers fail quickly with dimension: no $4\otimes4$ state and only five $3\otimes4$ states are certified. Third, the multi-center scheme certifies all 1640 states in floating point, using $c^2=16/19$ for three qubits, with on average at most six balls and eighteen atoms per certificate; the exact checks cover the subsample above. As negative controls, none of 150 random NPT states (50 each in $2\otimes2$, $2\otimes3$, $3\otimes3$) and none of six slightly noisy PPT-entangled states passed.

\begin{table*}[t]
\centering
\small
\caption{Random separable states $\rho=\sum_{k=1}^K p_k\,\pi_k$ with Haar-random product vectors and Dirichlet weights (iid), and the same after a random local filter (skew). Columns 5--9 count certified states for the identity ball, the inverse-marginal center, the filter normal form, the optimal center (\cref{alg:center}, started at the inverse marginals, without restarts) and the multi-center scheme (\cref{alg:multi}). ``Iter.'' is the mean number of cycles of \cref{alg:center}; the last column gives the mean number of balls and atoms in multi-center certificates. Radii: $c=1$ for two parties, $c=\sqrt{16/19}$ for three qubits.}
\label{tab:random}
\begin{tabular}{lrlrrrrrrrr}
\toprule
system & $K$ & type & $N$ & ball & marg. & FNF & opt. & multi & iter. & balls/atoms \\
\midrule
$2\otimes2$ & 12 & iid & 200 & 44 & 181 & 190 & 200 & 200 & 56.1 & -- \\
$2\otimes2$ & 12 & skew & 200 & 1 & 161 & 190 & 200 & 200 & 68.7 & -- \\
$2\otimes3$ & 18 & iid & 200 & 1 & 71 & 85 & 108 & 200 & 21.6 & 3.3 / 4.1 \\
$2\otimes3$ & 18 & skew & 200 & 0 & 35 & 91 & 112 & 200 & 24.4 & 4.9 / 5.8 \\
$3\otimes3$ & 72 & iid & 200 & 0 & 155 & 160 & 165 & 200 & 8.7 & 3.1 / 3.3 \\
$3\otimes3$ & 72 & skew & 200 & 0 & 101 & 172 & 176 & 200 & 9.5 & 6.0 / 4.5 \\
$2\otimes2\otimes2$ & 64 & iid & 120 & 0 & 55 & 57 & 60 & 120 & 8.7 & 3.4 / 2.8 \\
$2\otimes2\otimes2$ & 64 & skew & 120 & 0 & 17 & 52 & 54 & 120 & 9.7 & 5.6 / 4.3 \\
$3\otimes4$ & 96 & iid & 120 & 0 & 5 & 5 & 5 & 120 & 8.0 & 3.9 / 5.6 \\
$4\otimes4$ & 128 & iid & 80 & 0 & 0 & 0 & 0 & 80 & 7.3 & 5.2 / 17.9 \\
\bottomrule
\end{tabular}
\end{table*}

\subsection{Further benchmarks}

\Cref{sm:bench} of the Supplemental Material~\cite{SM} reports three further benchmarks. All \StressOk\ of \StressTot\ near-boundary states, whose smallest eigenvalues are of order $10^{-4}$--$10^{-3}$, are certified by \cref{alg:multi} and pass the exact check (\cref{tab:stress}). For pure states mixed with white noise, the benchmark of Ref.~\cite{Ohst24}, our exactly verified full-separability thresholds, with the preprint radii, lie at most $\NoisyExactGapplain$ below the known exact values, which are quoted to three or four digits, so the comparison holds to that precision (\cref{tab:noisy}). For PPT-entangled families, our certified inner bounds and the level-two DPS bound bracket the white-noise visibility (\cref{tab:pptent}).

\section{Separability temperatures}\label{sec:thermal}

We now apply the method to Gibbs states $\rho(T)\propto e^{-H/T}$. For each subsystem and each notion of separability (full separability, separability across one cut, or biseparability) we report a temperature at which an entanglement test proves the reduced state entangled and a temperature at which a certificate proves it separable, and for the main results we certify separability on a grid of temperatures above (\cref{app:grid}). Separability of reduced Gibbs states need not be monotone in $T$~\cite{Arnesen01}, so between these temperatures, and between grid points, our statements rest on the computed thresholds; we call the transition temperature they indicate the \emph{separability temperature}. For \IntervalSystems, \cref{app:interval} removes this restriction: there the statements hold for every temperature in the stated intervals. Unless stated otherwise, ``verified exactly'' refers to the reduced state computed in binary64 arithmetic; \cref{app:fp} transfers the main statements for the icosahedral face to the exact Gibbs state. Lower bounds come from entanglement tests: PPT for cuts, the PPT-mixer~\cite{JMG11} for biseparability, and, for full separability, the symmetric-extension (DPS) hierarchy~\cite{DPS04,DPS05} with one party extended to two symmetric copies, or to three or four where stated, and positive partial transposes on all subsets. Each bisection is followed by an exact check: every lower bound we quote as exact is a temperature at which entanglement is proven in exact arithmetic, whereas $T_{\rm PPT}$ and $T_{\rm DPS}$ in the tables are numerical thresholds (\cref{app:lower,app:dps}). Upper bounds are our certificates. Each bound is located by bisection. Every certificate quoted below passed the exact check of \cref{app:exact}, and \cref{app:grid} reports exactly verified certificates on a temperature grid above each threshold. Ising and XY Hamiltonians are written with Pauli matrices, as in Refs.~\cite{Parez24,Toth07}, and Heisenberg Hamiltonians with $\mathbf S=\boldsymbol\sigma/2$. A \emph{window} is a temperature interval $[T_-,T_+)$ on which the reduced state of a subsystem is separable across every bipartition and not fully separable; its relative width is $(T_+-T_-)/T_-$.

\subsection{Exchange symmetry and separability across a cut}\label{sec:swap}

Across a cut of type $2\otimes4$ a positive partial transpose does not imply separability in general~\cite{Hor97}. For three qubits a single exchange symmetry restores the equivalence.

\begin{proposition}\label{prop:swap}
Let $\rho$ be a state of three qubits $A$, $B$, $C$ that commutes with the swap $V_{BC}$ of $B$ and $C$. Then $\rho$ is separable across the cut $A|BC$ if and only if its partial transpose $\rho^{\Gamma_A}$ on $A$ is positive semidefinite.
\end{proposition}

\begin{proof}
Necessity is the PPT criterion~\cite{Peres96}. Let $P_\pm=(\id\pm V_{BC})/2$ project onto the triplet subspace of $BC$, of dimension three, and onto the singlet $\ket s=(\ket{01}-\ket{10})/\sqrt2$. Since $\rho$ commutes with $\id\otimes V_{BC}$, $\rho=\rho_++\rho_-$ with $\rho_\pm=(\id\otimes P_\pm)\rho(\id\otimes P_\pm)$, and $\rho_-=\sigma\otimes\proj s$ with $\sigma\succeq0$, a product across the cut. Partial transposition of $A$ commutes with multiplication by operators on $BC$, so $\rho^{\Gamma_A}=\rho_+^{\Gamma_A}+\sigma^T\otimes\proj s$, and the two terms are supported on the orthogonal subspaces $\C^2\otimes\mathrm{ran}\,P_+$ and $\C^2\otimes\mathrm{ran}\,P_-$. If $\rho^{\Gamma_A}\succeq0$, then $\rho_+^{\Gamma_A}\succeq0$, so $\rho_+$, an operator on $\C^2\otimes\mathrm{ran}\,P_+\cong\C^2\otimes\C^3$, is PPT and hence a mixture of products $\proj a\otimes\proj b$ with $\ket b\in\mathrm{ran}\,P_+$~\cite{Hor96}. These are product states across $A|BC$, so $\rho$ is separable across this cut.
\end{proof}

The proposition is a special case of the structure of $2\otimes N$ systems~\cite{Hor96,KCKL00}, and it needs a pure exchange: a symmetry that combines the exchange with on-site unitaries does not split $\rho$ into the two blocks. The reduced state of three spins satisfies the hypothesis whenever a symmetry of the Gibbs state, for instance a reflection, exchanges two of them and fixes the third, as a pure permutation of the spins. If such symmetries exchange every pair, every cut is separable exactly where it is PPT. This holds for the XY ring (\cref{sec:xy}), for the faces of the tetrahedral, octahedral and icosahedral molecules, whose stabilizers in the point group act on the face as the full permutation group, and for the triangles of the symmetric lattice clusters; for $U^{\otimes3}$-invariant states the same equivalence follows without any permutation symmetry from Ref.~\cite{EW01}. Of the \SymTot\ three-spin windows that we verify at their centers (\cref{sec:heis,app:cat,sm:dm}), \SymTotMinusNeed\ have, for every cut, an exchange symmetry or $U^{\otimes3}$ invariance, which the deposited script \texttt{symmetry\_scan.py} finds numerically on the stored states, to within $10^{-10}$; this count is numerical, whereas for the exact Gibbs states of the icosahedral face, the XY ring and the all-to-all clusters the exchange symmetry follows from a permutation symmetry of the Hamiltonian, and separability across every cut of every catalog window rests on its exactly verified certificates; there our cut certificates confirm independently what \cref{prop:swap} and the partial transpose establish, and for the exact Gibbs state on a whole interval, as for the icosahedral face, they supply the interval proof of separability that the PPT test would otherwise need. In the remaining \SymNeed, five with bond disorder, two with a Dzyaloshinskii--Moriya interaction, three with a modulated Ising bond and one subsystem of three spins joined by two bonds, at least one cut has neither symmetry, and separability across it rests on the certificates alone.

\subsection{The XY ring: both edges in closed form}\label{sec:xy}

T\'oth et al.~\cite{Toth07} found that the Gibbs state of the three-spin XY ring, $H=J\sum_{i<j}(\sigma^x_i\sigma^x_j+\sigma^y_i\sigma^y_j)$ with $J=1$, is PPT across every bipartition for $T\ge2.56$ and violates an optimal spin-squeezing inequality up to $T=3.08$. The ring is not invariant under $U^{\otimes3}$, but it is invariant under every permutation of the spins, under rotations about the $z$ axis and under the spin flip $\sigma^x\otimes\sigma^x\otimes\sigma^x$, and these symmetries determine both edges of its window. With $\mathbf S=\sum_i\boldsymbol\sigma_i/2$, $H=2(\mathbf S^2-S_z^2)-3$, with spectrum $\{-2,0,4\}$; we write $u=e^{2/T}>1$.

\begin{proposition}\label{prop:xy}
Let $u_*$ be the unique root above $1$ of $p(u)=2u^6-3u^5-4u^3-6u^2+2$, and $u_s$ the unique positive root of $2u^3-3u^2-3$. The Gibbs state $\rho_T$ of the XY ring is
(i) separable across every bipartition if $T\ge T_{\rm PPT}=2/\ln u_*=\XyPPTexactplain$, and NPT across every bipartition otherwise;
(ii) fully separable if and only if $T\ge T_{\rm SSI}=2/\ln u_s=\XySSIexactplain$.
For $T_{\rm PPT}\le T<T_{\rm SSI}$, a window of relative width $\XyGapAbs\%$, the ring is therefore separable across every bipartition and not fully separable.
\end{proposition}

\begin{proof}
(i) The partial transpose of $e^{-H/T}$ on one spin has the twofold eigenvalues $u$ and $(2u^3+1)/(3u^2)$ and the twofold roots of $9u^4\lambda^2-(3u^5+9u^4+6u^2)\lambda-p(u)=0$. These two roots have a positive sum, and their product has the sign of $-p(u)$. By Descartes' rule $p$ has at most two positive roots, and $p(0)>0>p(1)$, so $p<0$ on $(1,u_*)$ and $p>0$ above $u_*$. Hence $\rho_T$ is PPT across a cut if and only if $u\le u_*$, and by \cref{prop:swap} and the permutation symmetry it is then separable across every cut.

(ii) Let $G$ be the group generated by $e^{i\theta S_z}$, the permutations of the spins and the spin flip. Its commutant is spanned by the orthogonal projections $P_a=(S_z^2-1/4)/2$ onto $S=3/2$, $|m|=3/2$, $P_b$ onto $S=3/2$, $|m|=1/2$, and $P_c=(15/4-\mathbf S^2)/3$ onto $S=1/2$, of ranks $2$, $2$ and $4$. A $G$-invariant state is therefore determined by $\langle\mathbf S^2\rangle$ and $\langle S_z^2\rangle$, or by $A=2\langle\mathbf S^2\rangle-9/2$ and $B=2\langle S_z^2\rangle-3/2$. Averaging over $G$ maps fully separable states to fully separable states and preserves $A$ and $B$. For a product of pure states with Bloch vectors $\mathbf n_i$, $A=\sum_{i<j}\mathbf n_i\cdot\mathbf n_j$ and $B=\sum_{i<j}n_i^zn_j^z$, which gives $(A,B)=(-3/2,0)$ for three vectors at $120^\circ$ in the $xy$ plane, $(-3/2,-3/4)$ for three vectors at $120^\circ$ in the $xz$ plane, and $(0,0)$ for $\mathbf n_i=\mathbf e_x,\mathbf e_y,\mathbf e_z$. Every $G$-invariant state with $A\ge-3/2$, $B\le0$ and $B\ge A/2$, the triangle spanned by these points, is thus a mixture of averaged product states and fully separable. For $\rho_T$,
\begin{align*}
A+\tfrac32&=\frac{-3(2u^3-3u^2-3)}{2(u+1)(2u^2-u+1)},\\
B&=\frac{-(u-1)^2(2u+1)}{(u+1)(2u^2-u+1)},\\
B-\tfrac A2&=\frac{(u-1)(2u^2+5u+5)}{2(u+1)(2u^2-u+1)}.
\end{align*}
The quadratics $2u^2-u+1$ and $2u^2+5u+5$ have no real roots, so for $u>1$, $B<0$ and $B>A/2$, and $A\ge-3/2$ if and only if $u\le u_s$, that is, $T\ge T_{\rm SSI}$. Hence $\rho_T$ is fully separable for $T\ge T_{\rm SSI}$. For $T<T_{\rm SSI}$, $\langle\mathbf S^2\rangle<3/2$, which excludes full separability~\cite{Toth05}.
\end{proof}

For this ring the optimal spin-squeezing inequality $\langle\mathbf S^2\rangle\ge3/2$ is therefore necessary and sufficient for full separability, and \cref{prop:xy} turns the numerical edges of Ref.~\cite{Toth07} into exact ones. \XyText

\subsection{Heisenberg triangle: an exactly solvable window}\label{sec:heis}

\HeisText

\begin{table}[t]
\centering
\small
\caption{Heisenberg triangle $H=J\sum_{i<j}\mathbf S_i\cdot\mathbf S_j-h\sum_i\sigma^z_i$, $\mathbf S=\boldsymbol\sigma/2$, with one bond modulated, $J_{AB}=J(1+\epsilon)$; temperatures and fields in units of $J$. First row: exact thresholds $3/(2\ln4)$ and $3/(2\ln3)$ of Proposition~\ref{prop:heis}. Rows marked exact: PPT threshold of the last cut, which equals its separability threshold, and the zero of $\det C$ of Proposition~\ref{prop:ell}, both computed to $10^{-12}$. Other rows: numerical PPT threshold of the last cut and level-two DPS threshold applied directly to the Gibbs state; for $h\ne0$ the resulting width lies below the exact width $26.2\%$, which holds for every $h$, because the unfiltered level-two test misses part of the window. Last column: every cut certified separable and a DPS witness verified exactly at the center of the window.}
\label{tab:heis}
\begin{tabular}{lcccc}
\toprule
case & $T_{\rm cut}$ & $T_{\rm full}$ & width & verified \\
\midrule
exact, every $h$ & 1.0820 & 1.3654 & $26.2\%$ & -- \\
$\epsilon=0$, $h=0$ & 1.0820 & 1.3653 & $26.2\%$ & yes \\
$\epsilon=-0.1$, $h=0$, exact & 1.0820 & 1.3224 & $22.2\%$ & yes \\
$\epsilon=-0.05$, $h=0$, exact & 1.0820 & 1.3432 & $24.1\%$ & yes \\
$\epsilon=-0.02$, $h=0$, exact & 1.0820 & 1.3564 & $25.4\%$ & yes \\
$\epsilon=0.02$, $h=0$, exact & 1.0930 & 1.3746 & $25.8\%$ & yes \\
$\epsilon=0.05$, $h=0$, exact & 1.1101 & 1.3887 & $25.1\%$ & yes \\
$\epsilon=0.1$, $h=0$, exact & 1.1403 & 1.4133 & $23.9\%$ & yes \\
$\epsilon=0$, $h=0.125$ & 1.0820 & 1.3648 & $26.1\%$ & yes \\
$\epsilon=0$, $h=0.25$ & 1.0820 & 1.3632 & $26.0\%$ & yes \\
$\epsilon=0$, $h=0.5$ & 1.0820 & 1.3570 & $25.4\%$ & yes \\
$\epsilon=0$, $h=0.75$ & 1.0820 & 1.3468 & $24.5\%$ & yes \\
\bottomrule
\end{tabular}
\end{table}

\subsection{Heisenberg tetrahedron}\label{sec:tet}

\TetText

Four-spin windows of Ising clusters and the detection of the three-spin windows by spin-squeezing inequalities and few measurement settings are reported in \cref{app:four,app:squeeze}.

\subsection{Whole clusters with all-to-all exchange}\label{sec:kn}

The XY ring, the Heisenberg triangle and the tetrahedron are whole clusters, whereas most other windows of this section concern subsystems. Clusters in which every spin couples equally to every other show that the whole Gibbs state can be separable across every bipartition and entangled, in windows that widen with the number of spins. We take
\begin{equation}\label{eq:kn}
H_N=J\sum_{i<j}\mathbf S_i\cdot\mathbf S_j=\frac J2\Bigl(\mathbf S^2-\frac{3N}4\Bigr),\qquad J=1,
\end{equation}
which is the Heisenberg triangle for $N=3$ and the tetrahedron for $N=4$; for $N\ge5$ it describes collective, infinite-range exchange and is the isotropic case of the Lipkin--Meshkov--Glick model~\cite{LMG65}. T\'oth et al.\ tabulated, for $N=3,\dots,9$, the temperatures below which these Gibbs states violate the optimal spin-squeezing inequality and above which they are PPT across every bipartition, and noted that the spin-squeezing inequalities detect entanglement of states that are PPT across every cut~\cite{Toth07,Toth09}; with $H=\mathbf S^2$ there, their temperatures are twice ours. Whether these states are separable across the cuts, and whether they become fully separable where the spin-squeezing inequality stops detecting entanglement, was not established. We answer both questions. The symmetry of $H_N$ first reduces every cut to two spins.

\begin{lemma}\label{lem:blocks}
Let $\rho$ be a state of $N$ spins $1/2$ that commutes with $U^{\otimes N}$ for every $U\in\mathrm{SU}(2)$, and let $A|B$ be a cut, $|A|=k$, such that $\rho$ commutes with every permutation of the spins in $A$ and with every permutation of those in $B$. Write $(\C^2)^{\otimes k}=\bigoplus_{j_A}\mathcal V_{j_A}\otimes\mathcal M_{j_A}$ and $(\C^2)^{\otimes(N-k)}=\bigoplus_{j_B}\mathcal V_{j_B}\otimes\mathcal M_{j_B}$, where $\mathcal V_j$ carries spin $j$ and $\mathcal M_j$ the corresponding irreducible representation of the permutation group, of dimension $m_j$. Then
\begin{equation*}
\rho=\bigoplus_{j_A,j_B}p_{j_Aj_B}\,\sigma_{j_Aj_B}\otimes\frac{\id_{\mathcal M_{j_A}}}{m_{j_A}}\otimes\frac{\id_{\mathcal M_{j_B}}}{m_{j_B}}
\end{equation*}
with SU(2)-invariant states $\sigma_{j_Aj_B}$ of a spin $j_A$ and a spin $j_B$ and weights $p_{j_Aj_B}$ that include the multiplicities $m_{j_A}m_{j_B}$, and $\rho$ is separable, or PPT, across $A|B$ if and only if every $\sigma_{j_Aj_B}$ with $p_{j_Aj_B}>0$ is. For $\rho\propto e^{-H_N/T}$, $\sigma_{j_Aj_B}\propto e^{-J\mathbf S_A\cdot\mathbf S_B/T}$ is the Gibbs state of a Heisenberg dimer of spins $j_A$ and $j_B$ at the same temperature, and $p_{j_Aj_B}>0$ for every block that occurs.
\end{lemma}

\begin{proof}
The representations $\mathcal M_{j_A}\otimes\mathcal M_{j_B}$ of the product of the two permutation groups are irreducible and pairwise inequivalent, so by Schur's lemma an operator that commutes with this product has the form $\bigoplus X_{j_Aj_B}\otimes\id\otimes\id$, without coherences between different $(j_A,j_B)$; invariance under $U^{\otimes N}=\bigoplus D^{j_A}(U)\otimes D^{j_B}(U)\otimes\id\otimes\id$ makes each $X_{j_Aj_B}$ SU(2)-invariant. The subspaces $\mathcal V_{j_A}\otimes\mathcal M_{j_A}$ of $A$ are mutually orthogonal, and so are those of $B$. If every $\sigma_{j_Aj_B}$ is separable, each term is a product of a separable state with local maximally mixed states, and their sum is separable. Conversely, projecting onto $\mathcal V_{j_A}\otimes\mathcal M_{j_A}$ and $\mathcal V_{j_B}\otimes\mathcal M_{j_B}$ and tracing out $\mathcal M_{j_A}$ and $\mathcal M_{j_B}$ are local operations that map $\rho$ to $p_{j_Aj_B}\sigma_{j_Aj_B}$. The Clebsch--Gordan and Young--Yamanouchi bases adapted to the decomposition are real, so partial transposition in this basis acts blockwise. Finally $\mathbf S^2=\mathbf S_A^2+\mathbf S_B^2+2\mathbf S_A\cdot\mathbf S_B$, and $\mathbf S_A^2$, $\mathbf S_B^2$ are constant on each block.
\end{proof}

For an SU(2)-invariant state $\sigma=\sum_Jw_JP_J/(2J+1)$ of two spins $j_A\le j_B$, with $P_J$ the projector onto total spin $J\in\{j_B-j_A,\dots,s\}$, $s=j_A+j_B$, the partial transpose commutes with $U\otimes\bar U$, and recoupling gives its spectrum: the eigenvalue
\begin{equation}\label{eq:ptspec}
\lambda_K=(-1)^{2s}\sum_Jw_J\begin{Bmatrix}j_A&j_B&J\\j_A&j_B&K\end{Bmatrix}
\end{equation}
with multiplicity $2K+1$ for each $K$ in the same range, a standard consequence of the Racah recoupling of $j_A\otimes\bar{j}_B$~\cite{Sch03,Bre05}. For $K=s$ and $K=s-1$ Racah's sum has one and two terms, and
\begin{equation}\label{eq:ptbind}
\lambda_{s-1}=\frac{s}{2j_Aj_B}\sum_Jq_J\frac{w_J}{2J+1}\Bigl[J(J+1)-c\Bigr],
\end{equation}
with $c=s/2+(j_B-j_A)^2(2s+1)/(2s)$, where $q_J=(2J+1)(2j_A)!(2j_B)!/[(s-J)!(s+J+1)!]=|\langle J,j_A-j_B|j_A,j_A;j_B,-j_B\rangle|^2$ is the distribution of total spin in the product of the two antiparallel stretched states.

\begin{proposition}\label{prop:dimer}
For the Gibbs state of the Heisenberg dimer of spins $j_A$, $j_B\ge1/2$ with coupling $J>0$, the eigenvalue $\lambda_{s-1}$ has the sign of $\mathbb E_T[J(J+1)]-c$, where $\mathbb E_T$ averages over the distribution $\propto q_Je^{-J(J+1)/(2T)}$. It is negative exactly for $T<T_*(j_A,j_B)$, the unique solution of $\mathbb E_T[J(J+1)]=c$, so the dimer is NPT for every $T<T_*$. For the $\KnBlocksExact$ blocks that occur in the cuts of $H_N$ with $N\le\KnExactNmax$, every other eigenvalue of Eq.~\eqref{eq:ptspec} is positive for $T\ge T_*$, so these dimers are PPT if and only if $T\ge T_*$.
\end{proposition}

\begin{proof}
With $w_J\propto(2J+1)e^{-J(J+1)/(2T)}$, Eq.~\eqref{eq:ptbind} is a positive multiple of $\mathbb E_T[J(J+1)]-c$. Its derivative with respect to $T$ is the variance of $J(J+1)$ divided by $2T^2$, which is positive, so the sign changes at most once. As $T\to0$ the average tends to $d(d+1)$ with $d=j_B-j_A$, and $d(d+1)<c$ because $(s-d)^2>0$; as $T\to\infty$ it tends to $\langle(\mathbf S_A+\mathbf S_B)^2\rangle=d^2+s>c$ in the antiparallel product state, since $d^2+s-c=2j_Aj_B/s$. For the second statement the deposited script \texttt{kn\_exact.py} evaluates the $6j$ symbols of Eq.~\eqref{eq:ptspec} in exact rational arithmetic, writes each $\lambda_K$ of the Gibbs state, multiplied by the partition function, as a polynomial in $u=e^{-1/(2T)}$, and counts its roots in $(0,1)$ by Sturm sequences: each polynomial is positive at $u=1$ and has no root in $(0,1)$ or a single one, and the largest root is that of $\lambda_{s-1}$. It also checks Eq.~\eqref{eq:ptspec} against numerically computed spectra.
\end{proof}

For $j_A=1/2$ the condition $\lambda_{s-1}\ge0$ is the PPT condition $\langle\mathbf S_A\cdot\mathbf S_B\rangle\ge-j_B/2$ of Ref.~\cite{Sch03}, and $T_*=(j_B+\frac12)/\ln(2j_B+2)$. The deposited script also checks Eq.~\eqref{eq:ptbind} in exact arithmetic for every block of \cref{prop:dimer}. For SU(2)-invariant states of a spin $1/2$ and any spin, and of two spins $1$, PPT is equivalent to separability~\cite{Sch03,Bre05}, which gives \cref{cor:tet}. For two spins $3/2$ it is not, but Breuer determined the separable set exactly.

\begin{corollary}\label{cor:tet}
The Gibbs state of the Heisenberg tetrahedron is separable across every bipartition if and only if $T\ge T_{2|2}=\TetPPTtwoplain J$, and therefore separable across every bipartition and not fully separable exactly for $T_{2|2}\le T<3J/\ln5$, a window of relative width $\KnWidthFour\%$.
\end{corollary}

\begin{proof}
A $1|3$ cut has the blocks $(j_A,j_B)=(1/2,3/2)$ and $(1/2,1/2)$, and a $2|2$ cut the blocks $(1,1)$, $(1,0)$, $(0,1)$ and $(0,0)$; blocks with a spin $0$ are products. With \cref{lem:blocks} each cut is therefore separable exactly where it is PPT, and \cref{prop:tet} gives the thresholds.
\end{proof}

\begin{proposition}\label{prop:six}
The Gibbs state of two spins $3/2$ coupled by $J\mathbf S_A\cdot\mathbf S_B$ is separable if and only if $T\ge3J/\ln5=\KnBH J$, and PPT if and only if $T\ge T_*=\KnPPTsix J$ (rounded up). The whole Gibbs state of $H_6$ is separable across every bipartition and not fully separable exactly for $3J/\ln5\le T<T_{\rm SSI}(6)=\KnSSIsix J$, a window of relative width $\KnWidthSix\%$; its $3|3$ cuts are PPT and yet entangled for $T_*\le T<3J/\ln5$.
\end{proposition}

\begin{proof}
SO(3)-invariant states of two spins $3/2$ are separable if and only if they are PPT and $w_2\ge w_0$~\cite{Bre05}; the necessity of $w_2\ge w_0$ follows from the positive map $\Phi(X)=(\Tr X)\id-X-VX^TV^\dagger$, with $V$ the antisymmetric unitary of time reversal for spin $3/2$~\cite{Bre06,Hal06}, because $(\id\otimes\Phi)(\sigma)$ has the eigenvalue $(w_2-w_0)/2$, which the deposited script \texttt{kn\_bh.py} verifies in exact arithmetic. For the Gibbs state $w_2/w_0=5e^{-3J/T}$, and \cref{prop:dimer} gives the PPT range. A cut $3|3$ of $H_6$ has the blocks $(3/2,3/2)$, $(3/2,1/2)$, $(1/2,3/2)$ and $(1/2,1/2)$, a cut $2|4$ the blocks $(1,2)$, $(1,1)$ and blocks with a spin $0$, and a cut $1|5$ blocks with a spin $1/2$. The blocks with a spin $1/2$ and $(1,1)$ are separable from their PPT thresholds, all below $3J/\ln5$, and the block $(1,2)$ is separable for every $T\ge\KnOneTwoCert J$ by the computer-assisted proof described below. Full separability is \cref{prop:full}.
\end{proof}

At $N=6$ the PPT temperature of Ref.~\cite{Toth09}, $3.71/2=1.855$ in our units, is therefore not the edge of separability across the cuts, and \cref{prop:pptent} below shows the same for $N=5$, $7$, $8$ and $9$: between $T_*$ and $3J/\ln5$, a range of $\KnPPTsixPct\%$ of $T$, every cut is PPT and the state is nevertheless entangled across the $3|3$ cuts. In this range no entanglement can be distilled across any cut, but separability excludes more than distillation does: a state separable across a cut has no secret key across it, whereas PPT entangled states can carry distillable key~\cite{HHHO05}.

The upper edge is the same for all these clusters. For a product of pure states with Bloch vectors $\mathbf n_i$, $\langle\mathbf S^2\rangle=N/2+\lvert\sum_i\mathbf n_i\rvert^2/4$, so fully separable states obey $\langle\mathbf S^2\rangle\ge N/2$~\cite{Toth05}, and the Gibbs state is not fully separable for $T<T_{\rm SSI}(N)$, where $\langle\mathbf S^2\rangle=N/2$.

\begin{proposition}\label{prop:full}
For $3\le N\le\KnFaceNmax$ the Gibbs state of $H_N$ is fully separable if and only if $T\ge T_{\rm SSI}(N)$.
\end{proposition}

\begin{proof}
For $N=3$ and $4$ this is \cref{prop:heis,prop:tet}. Averaging over $U^{\otimes N}$ and over permutations maps fully separable states to fully separable states and every state to $\sum_Sx_SP_S/\Tr P_S$, determined by the weights $x_S$ of total spin $S$, so it suffices to write the Gibbs weights $x(T)$ as a mixture of the weights of product states. Product states with $\sum_i\mathbf n_i=0$ have $\langle\mathbf S^2\rangle=N/2$, so their weights lie on the face $F$ of the simplex on which $\sum_Sx_SS(S+1)=N/2$. We build such configurations from regular tetrahedra, equilateral triangles and antiparallel pairs of Bloch vectors, each rotated by a rotation matrix with rational entries generated by an integer quaternion, so that $\sum_i\mathbf n_i=0$ holds exactly. Let $v$ be the weights of the maximally mixed state, for which $\langle\mathbf S^2\rangle=3N/4$, and write $x(T)=(1-\mu)f(T)+\mu v$ with $\mu=(\langle\mathbf S^2\rangle_T-N/2)/(N/4)$; then $f(T)\in F$ exactly, and $\mu\ge0$ for $T\ge T_{\rm SSI}$ because $\langle\mathbf S^2\rangle$ increases with $T$. Interval arithmetic shows that on each of a finite set of temperature intervals covering $[T_{\rm SSI},T_{\rm cert}]$ the barycentric coordinates of $f(T)$ in a simplex of such configuration weights, computed in the affine coordinates of $F$, are positive; above $T_{\rm cert}$ the computer-assisted proof described below applies. The deposited script \texttt{verify\_kn.py} checks $\sum_i\mathbf n_i=0$ and $|\mathbf n_i|=1$ in exact arithmetic and repeats the interval computation (\KnFaceConfs\ configurations, \KnFaceSegs\ intervals for $4\le N\le\KnFaceOldNmax$).

A second construction, which scales with $N$, proves the statement for every $4\le N\le\KnFullTwoNmax$, independently for $N\le\KnFaceOldNmax$. The weights of an averaged product state follow from its spin statistics: for a state $\sum_Sx_SP_S/\Tr P_S$ the probability of $\mathbf S\cdot\mathbf m=M$ is $\sum_{S\ge|M|}x_S/(2S+1)$ for every unit vector $\mathbf m$, so $x_S=(2S+1)[p(S)-p(S+1)]$, and averaging over $U^{\otimes N}$ turns $p(M)$ into the average over $\mathbf m$ of the probability of $\mathbf S\cdot\mathbf m=M$ in the product state itself. There it is the probability of $N/2+M$ successes in independent trials with probabilities $(1+\mathbf n_i\cdot\mathbf m)/2$, a polynomial of degree $N$ in $\mathbf m$, whose average over the sphere the trapezoidal rule with $N+2$ azimuths and the Newton--Cotes rule with $N+1$ nodes in $\cos\theta$ give exactly; we evaluate them in ball arithmetic~\cite{Arb17}. Zero-sum configurations consist of rational unit vectors $\mathbf u_1,\dots,\mathbf u_{k-2}$ with sum $\mathbf s$, $\lvert\mathbf s\rvert<2$, closed by $-\mathbf s/2\pm\sqrt D\,\mathbf w$, where $\mathbf w$ is a rational vector orthogonal to $\mathbf s$ and $D=(1-\lvert\mathbf s\rvert^2/4)/\lvert\mathbf w\rvert^2$, so that both the closure and the unit norms hold exactly. Close to $T_{\rm SSI}$ we write $f(T)$ in simplices of such configurations, and at higher temperatures the Gibbs weights themselves in simplices of general product states found by column generation; on each interval of $\beta$ a second-order Taylor bound, with derivatives evaluated in ball arithmetic, shows that the barycentric coordinates are positive. The deposited scripts \texttt{kn\_full2.py} and, for $N\ge24$, \texttt{kn\_full2ck.py} cover $0\le\beta\le1/T_{\rm SSI}$ with \KnFullTwoSegs\ intervals and \KnFullTwoConfs\ configurations for all these $N$, and \texttt{verify\_kn.py} and \texttt{verify\_all\_new.py} repeat the check.
\end{proof}

The optimal spin-squeezing inequality $\langle\mathbf S^2\rangle\ge N/2$ is therefore necessary and sufficient for full separability of these Gibbs states, as for the XY ring (\cref{prop:xy}). We conjecture that the statement holds for every $N$. For the lower edge, separability of the blocks other than those covered by Refs.~\cite{Sch03,Bre05} is decided by computer-assisted proofs: SU(2) averages of explicit product states span a polytope in the simplex of weights $(w_J)$, and interval arithmetic shows that the barycentric coordinates of the Gibbs weights with respect to simplices of this polytope are positive for every $T$ in each of a finite set of intervals that cover $[T_{\rm cert},\infty]$ (\texttt{kn\_cert.py}); full separability above $T_{\rm cert}$ uses SU(2) and permutation averages of $N$-qubit product states (\texttt{kn\_full.py}). Entanglement above the PPT temperature is decided by symmetric-extension certificates, and the six-spin cluster is not the only one with a PPT entangled cut.

\begin{proposition}\label{prop:pptent}
For $N=5$, $7$, $8$ and $9$ the Gibbs state of $H_N$ is PPT across every cut and entangled across its balanced cuts for $T_{\rm PPT}\le T<T_{\rm ent}$, and separable across every cut for $T\ge T_{\rm cut}$, with the values of \cref{tab:kn}: $T_{\rm ent}=\KnEntFive$, $\KnEntSeven$, $\KnEntEight$, $\KnEntNine$ (rounded down) and $T_{\rm cut}=\KnCutFive$, $\KnCutSeven$, $\KnCutEight$, $\KnCutNine$ (rounded up). The lower edge of the window is thus located to a relative precision of $\KnCutGapRest$ for $N=5$, $7$, $8$ and of $\KnCutGapMax$ for $N=9$, and the PPT entangled ranges have relative widths \KnPPTentPct{} for $N=\KnPPTentN$.
\end{proposition}

\begin{proof}
The balanced cuts contain the blocks $(1,3/2)$, $(3/2,2)$, $(2,2)$ and $(2,5/2)$, respectively, which have the largest PPT thresholds; by \cref{lem:blocks} the cut is entangled whenever this block is. For each of these dimers we take a symmetric extension of the Doherty--Parrilo--Spedalieri type~\cite{DPS04} on $k=2$ or $3$ copies of one spin, supported on the symmetric subspace and PPT across every split of the copies. A separable dimer state has such an extension, which can be averaged over $U^{\otimes(k+1)}$; the averaged extension is fixed by a few real parameters, and the positivity conditions split into small blocks labeled by total spin. A dual certificate, a weight vector $\omega$ and positive semidefinite matrices $Z$ with $\sum_J\omega_Jw_J<0$ and an identity between linear functionals of the parameters, then proves that no such extension exists for the weights $w_J$. We compute it numerically and verify it in exact rational arithmetic, in the basis $e_m$ of each spin with $S_+e_m=e_{m+1}$, in which all ladder operators, highest-weight vectors, partial transposes and projectors $P_J$ are rational; the certificate determines a linear function $\sum_J\omega_Jw_J(T)$ of the Gibbs weights, and interval arithmetic shows that it is negative on a set of intervals that covers $[T_{\rm PPT}-\delta,T_{\rm ent}]$. Below $T_{\rm PPT}$ the cut is NPT (\cref{prop:dimer}). The separability edges are those of the block certificates, recomputed close to the separability thresholds found by column generation. The deposited script \texttt{kn\_dps.py} builds the \KnDPSn\ certificates, including one for two spins $3/2$ that reproduces the exact edge $3J/\ln5$ to $2\times10^{-7}$, and \texttt{verify\_kn.py} rechecks them.
\end{proof}

The certificates use the second level of the hierarchy for $(2,2)$ and $(3/2,3/2)$ and the third for $(1,3/2)$, $(3/2,2)$ and $(2,5/2)$; for $N=9$ a higher level would narrow the remaining gap. At $N=8$ the PPT entangled range, $\KnPPTentEight\%$ of $T$, is the largest after $N=6$. The windows widen from $\KnWidthFour\%$ for $N=4$ to at least $\KnWidthMax\%$ for $N=\KnNmax$.

\emph{Every $N$.} The $6j$ symbols of Eq.~\eqref{eq:ptspec} obey a three-term recurrence in $K$ in which $J$ enters only through $J(J+1)$, so multiplication of the weights by $J(J+1)$ acts on the spectrum as a tridiagonal matrix. Let $d=j_B-j_A$, $E(K)=(K^2-d^2)[(s+1)^2-K^2]$, and let $M$ be the tridiagonal matrix on $K=d,\dots,s$ with
\begin{equation}\label{eq:Mjac}
\begin{aligned}
M_{K,K+1}&=\frac{E(K+1)}{2(K+1)(2K+1)},\\ M_{K,K-1}&=\frac{E(K)}{2K(2K+1)},\\
M_{KK}&=\frac{s^2+d^2+2s-K(K+1)}2+\frac{d^2(s+1)^2}{2K(K+1)},
\end{aligned}
\end{equation}
where the last term is absent for $d=0$. Its off-diagonal entries are positive, $M_{ss}=c$ is the constant of Eq.~\eqref{eq:ptbind}, and its eigenvalues are the $J(J+1)$. Let $\Lambda(X)=\ln\Gamma(s+\frac32-\sqrt{X+\frac14})+\ln\Gamma(s+\frac32+\sqrt{X+\frac14})$, which is $\ln[(s-J)!(s+J+1)!]$ at $X=J(J+1)$.

\begin{proposition}\label{prop:ptexp}
For the Gibbs state of the Heisenberg dimer of spins $j_A\le j_B$ at inverse temperature $\beta=1/T$ the eigenvalues of Eq.~\eqref{eq:ptspec} are
\begin{equation}\label{eq:ptexp}
\lambda(\beta)=\frac{e^{-\beta M/2}\mathbf 1}{Z(\beta)},\qquad Z(\beta)=\sum_J(2J+1)e^{-\beta J(J+1)/2},
\end{equation}
with $\mathbf 1$ the vector of ones. Consequently: (i) if the dimer is PPT at $T_0$, its partial transpose is positive definite for every $T>T_0$; (ii) $\lambda_K>0$ for every real $\beta$ whenever $s-K$ is even; (iii) the dimer is PPT for every
\begin{equation}\label{eq:tsec}
T\ge T_{\rm sec}(j_A,j_B)=\frac{M_{s-1,s-1}-M_{ss}}{2[\Lambda(M_{s-1,s-1})-\Lambda(M_{ss})]}.
\end{equation}
\end{proposition}

The proof is given in \cref{app:allN}. For bounded bipartite interactions, perturbative bounds show that Gibbs states are PPT above some temperature~\cite{Merkli25}; for Heisenberg dimers (i) makes the PPT temperature exact. By (i), the temperatures at which a cut of $H_N$ is PPT form an interval $[T_{\rm PPT},\infty)$, and so do those at which every cut is PPT; we write $T_{\rm PPT}(N)$ for the lower end of the latter. By (ii), only the channels with $s-K$ odd can be negative, and \cref{prop:dimer} identifies $\lambda_{s-1}$ as the one that changes sign last for the blocks we checked. Let $T_*(N)$ be the temperature $T_*$ of the largest block of a balanced cut, $(j_A,j_B)=(\lfloor N/2\rfloor/2,\lceil N/2\rceil/2)$.

\begin{proposition}\label{prop:pptN}
For every $N\ge3$ the Gibbs state of $H_N$ is PPT across every cut if and only if $T\ge T_*(N)$, and $T_*(N)\le U(N/2)$, where
\begin{equation}\label{eq:U}
\begin{aligned}
U(s)&=\frac{210x^7}{P(x)},\qquad x=s+1,\\
P(x)&=420x^6+140x^5-49x^4-210x^3\\
&\quad+54x^2+130x-65 .
\end{aligned}
\end{equation}
Thus $T_{\rm PPT}(N)=T_*(N)$, and $U(N/2)=N/4+1/3+41/(180N)+O(N^{-2})$ is a closed-form upper bound on it.
\end{proposition}

The closed form is close to the edge: $U(N/2)-T_*(N)$ is $1.1\times10^{-3}$ at $N=100$, and the largest block alone gives $T_{\rm sec}-T_*\approx1/(9N)$. The upper edge of the range in which every cut is PPT lies far above it.

\begin{proposition}\label{prop:winN}
For every $N\ge3$, $T_{\rm SSI}(N)>U(N/2)$. For $T_*(N)\le T<T_{\rm SSI}(N)$ the Gibbs state of $H_N$ is therefore PPT across every bipartition, so that no entanglement can be distilled across any cut, and not fully separable. The relative width $[T_{\rm SSI}(N)-T_*(N)]/T_*(N)$ of this range is at least $\KnWinThree\%$ for $N=3$, $\KnWinTen\%$ for $N=10$ and $\KnWinHundred\%$ for $N=100$.
\end{proposition}

\Cref{app:allN} gives both proofs; they use exact sums in ball arithmetic for $N\le\KnPPTedgeNmax$ in \cref{prop:pptN} and for $N\le\KnWinExactN$ in \cref{prop:winN}, and explicit bounds beyond, which for \cref{prop:pptN} are Taylor models in $1/N$ with exact rational coefficients. Up to $N=\KnMomNmax$ we prove more below: the range is separable across every cut except for a fraction of a percent at its lower edge. An expansion of the binding equation $\mathbb E_T[J(J+1)]=c$ of \cref{prop:dimer} and of $\langle\mathbf S^2\rangle=N/2$ in $1/N$ gives the edges (\cref{app:largeN})
\begin{equation}\label{eq:largeN}
\begin{aligned}
T_{\rm SSI}(N)&=\frac N2-\frac5{36}+O\Bigl(\frac1N\Bigr),\\
T_*(N)&=\frac N4+\frac13+\frac{a_N}{N}+O\Bigl(\frac1{N^2}\Bigr),
\end{aligned}
\end{equation}
with $a_N=7/60$ for even and $1/30$ for odd $N$. The expansion is formal; the exact sums confirm it, and for $10\le N\le300$ the two terms shown for $T_*(N)$ agree with its exact value to within $7\times10^{-5}$. By this expansion, the range in which every cut is PPT and the state is entangled has a relative width that tends to $100\%$, $\KnLargeWidth\%$ at $N=\KnLargeNmax$; with the Kac normalization $J\to J/N$ its edges tend to $J/4$ and $J/2$. Up to $N=\KnMomNmax$ the lower edges of the windows lie at most $\KnPPTsixPct\%$ above the PPT edges (\cref{prop:pptent,prop:allN}).

\begin{figure}[t]
\centering
\includegraphics[width=\columnwidth]{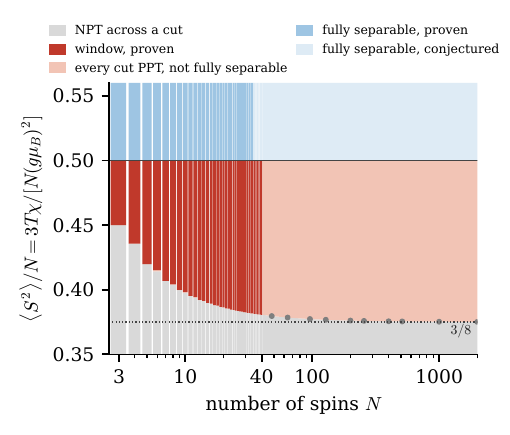}
\caption{\label{fig:chi}The regimes of the Gibbs states of $H_N$ on the scale of $\langle\mathbf S^2\rangle/N=3T\chi/[N(g\mu_B)^2]$, which increases with $T$. Gray: NPT across a cut, below $\sigma_N$; dark red: separable across every cut and not fully separable, proven (\cref{prop:allN}); light red: every cut PPT and not fully separable (\cref{prop:winN}); between $\sigma_N$ and the value at $T_{\rm cut}$, for $N\le\KnChiNmax$, it is too narrow to be seen; blue: fully separable, proven for $N\le\KnFaceNmax$ (\cref{prop:full}); light blue: fully separable, conjectured. Bars: exact sums at $T_*(N)$ and $T_{\rm cut}(N)$; dots: exact sums at the exact $T_*(N)$ for even $N$ up to $2000$, interpolated linearly between them; dotted: $3/8$.}
\end{figure}

In zero field $\langle\mathbf S^2\rangle=3T\chi/(g\mu_B)^2$ ($k_B=1$), and since $H_N=J(\mathbf S^2-3N/4)/2$, $d\langle\mathbf S^2\rangle/dT=J\,\mathrm{Var}(\mathbf S^2)/(2T^2)>0$, so within the model each edge is a value of the susceptibility. Every cut is PPT and the state is not fully separable for $\sigma_N\le\langle\mathbf S^2\rangle/N<1/2$ (\cref{fig:chi}), where $\sigma_N$, the value of $\langle\mathbf S^2\rangle/N$ at $T_*(N)$, decreases from $9/20$ at $N=3$ to $\KnChiPPTNmax$ at $N=\KnChiNmax$; with the exact $T_*(N)$ it is $\KnChiPPTThousand$ at $N=1000$ and $\KnChiPPTTwoThousand$ at $N=2000$, approaching $3/8$. At $N=\KnChiNmax$ the lower edge $T_{\rm cut}$ of \cref{prop:allN} corresponds to $\langle\mathbf S^2\rangle/N=\KnChiCutNmax$. The window thus spans about a quarter of the value of $\langle\mathbf S^2\rangle$ at its upper edge, so it can be resolved with modest precision in $\chi$; the upper edge is witnessed without the model, and the lower edge rests on it.

\emph{Beyond nine spins.} A cut of $H_N$ splits into of order $N^2$ blocks. For most of them a one-parameter family of product states suffices, and its separability condition is a classical moment problem. Let $|j,\mathbf n\rangle$ be the spin coherent state with $(\mathbf S\cdot\mathbf n)|j,\mathbf n\rangle=j|j,\mathbf n\rangle$~\cite{Arecchi72}, and let $\sigma(y)$ be the SU(2) average of $|j_A,\mathbf n\rangle\langle j_A,\mathbf n|\otimes|j_B,\mathbf n'\rangle\langle j_B,\mathbf n'|$ with $\mathbf n\cdot\mathbf n'=1-2y$, $0\le y\le1$.

\begin{lemma}\label{lem:coh}
Let $j_A\le j_B$ and $D=2j_A$. The weights of $\sigma(y)$ are
\begin{equation}\label{eq:cohw}
\begin{aligned}
w_J(y)=\sum_m&\langle j_A\,j_A;j_B\,m|J\,j_A{+}m\rangle^2\\
&\times\binom{2j_B}{j_B-m}(1-y)^{j_B+m}y^{j_B-m},
\end{aligned}
\end{equation}
polynomials of degree at most $D$ in $y$, so that $w(y)=C\,(1,y,\dots,y^D)^T$ with a square matrix $C$. Let $C$ be invertible, and let $\nu=C^{-1}w$ for the weights $w$ of an SU(2)-invariant state. If $D=2r$ and the matrices $[\nu_{i+k}]_{i,k=0}^{r}$ and $[\nu_{i+k+1}-\nu_{i+k+2}]_{i,k=0}^{r-1}$ are positive semidefinite, or $D=2r+1$ and $[\nu_{i+k+1}]_{i,k=0}^{r}$ and $[\nu_{i+k}-\nu_{i+k+1}]_{i,k=0}^{r}$ are, then the state is a mixture of at most $D+1$ states $\sigma(y_i)$ and therefore separable.
\end{lemma}

\begin{proof}
In the eigenbasis of $\mathbf S_B\cdot\mathbf n$ the amplitudes of $|j_B,\mathbf n'\rangle$ are the rotation matrix elements $d^{\,j_B}_{mj_B}(\theta)$, $\cos\theta=1-2y$, whose squares are the binomial factors in Eq.~\eqref{eq:cohw}; components with different magnetic quantum numbers $j_A+m$ do not interfere in $\Tr[P_J\,\cdot\,]$, and averaging does not change the weights, which gives Eq.~\eqref{eq:cohw}. The projector $P_J$ is a polynomial of degree $2j_A$ in $\mathbf S_A\cdot\mathbf S_B$, and in a product of coherent states the expectation of $(\mathbf S_A\cdot\mathbf S_B)^k$ is a rotation-invariant polynomial of degree at most $k$ in each of $\mathbf n$ and $\mathbf n'$, hence of degree at most $k$ in $\mathbf n\cdot\mathbf n'$; the deposited script also checks the degree, and the invertibility of $C$, in exact arithmetic. The vectors $(1,y,\dots,y^D)$ with $0\le y\le1$ form a compact set that does not contain $0$, so the convex cone $M$ that they generate is closed. Its dual cone consists of the polynomials of degree at most $D$ that are non-negative on $[0,1]$, and by the Markov--Luk\'acs theorem~\cite{KN77,Schm17} these are $\sigma_0+y(1-y)\sigma_1$ for $D=2r$ and $y\sigma_0+(1-y)\sigma_1$ for $D=2r+1$, with sums of squares $\sigma_0$ and $\sigma_1$ of degrees at most $2r$ and $2r-2$, or both at most $2r$. The functional $y^k\mapsto\nu_k$ is non-negative on all these polynomials exactly when the two matrices are positive semidefinite, so $\nu$ lies in the dual of the dual cone of $M$, which is $M$. By Carath\'eodory's theorem, $\nu=\sum_ic_i(1,y_i,\dots,y_i^D)$ with $c_i\ge0$ and at most $D+1$ points $y_i$, and $w=C\nu=\sum_ic_iw(y_i)$.
\end{proof}

For a dimer Gibbs state the vector $\nu(T)=C^{-1}w(T)$ is linear in the Gibbs weights, so each matrix of \cref{lem:coh}, written in the basis of shifted Legendre polynomials on $[0,1]$ to keep it well conditioned, is a positive multiple of $G(\beta)=\sum_J(2J+1)e^{-\beta[J(J+1)-J_0(J_0+1)]/2}A_J$, with $\beta=1/T$, $J_0=j_B-j_A$ and fixed rational matrices $A_J$. On an interval $[\beta_0,\beta_1]$ with midpoint $\beta_c$, Taylor's theorem gives $G(\beta)=G(\beta_c)+tG'(\beta_c)+R(t)$, $t=\beta-\beta_c$, where $R$ collects the derivatives of orders two to seven at $\beta_c$ and a remainder of order eight that is bounded entrywise by absolute values. The first two terms are affine in $t$, so $G\succ0$ on the interval if $G(\beta_c)+tG'(\beta_c)-\rho I\succ0$ at $t=\beta_0-\beta_c$ and $t=\beta_1-\beta_c$, with $\rho$ a bound on $\lVert R\rVert$. We check this by Cholesky factorizations in interval arithmetic, after a congruence with an approximate inverse Cholesky factor of $G(\beta_c)$; all derivatives are evaluated in interval arithmetic.

The largest blocks need more product states. For the largest block of a balanced cut, and for every other block of the same size $j_A+j_B$ whose coherent-pair edge lies above the separability temperature of that largest block, we compute block certificates as for \cref{prop:pptent}: column generation over arbitrary product states $|\psi\rangle|\phi\rangle$ finds a simplex of their SU(2) averages that contains the Gibbs weights, with weights $w_J=\sum_M\lvert\langle J\,M|\psi\phi\rangle\rvert^2$ evaluated from Clebsch--Gordan coefficients in interval arithmetic. The barycentric coordinates $\mu=W^{-1}e(\beta)$ of the unnormalized Gibbs weights $e_J(\beta)=(2J+1)e^{-\beta[J(J+1)-J_0(J_0+1)]/2}$ with respect to the matrix $W$ of simplex weights are sums of exponentials in $\beta$, and the same Taylor bound shows that they are positive on each interval.

\begin{proposition}\label{prop:allN}
For every $N$ with $4\le N\le\KnMomNmax$ the Gibbs state of $H_N$ is separable across every bipartition for $T\ge T_{\rm cut}(N)$ and not fully separable for $T<T_{\rm SSI}(N)$, and $T_{\rm cut}(N)<T_{\rm SSI}(N)$, with the values of \cref{tab:kn} and, for $N\ge\KnMomNmin$, of \cref{tab:knall} in \cref{app:largeN}. For $N\ge\KnMomNmin$, $T_{\rm cut}(N)$ exceeds the temperature $T_*$ below which a balanced cut is NPT by a relative $\KnPolyGapMax$ at most. The window thus exists for every such $N$, and its lower edge is located to that precision; its relative width lies between $\KnPolyTenLo\%$ and $\KnPolyTenHi\%$ for $N=\KnMomNmin$ and is at least $\KnPolyTopLo\%$ for $N=\KnMomNmax$.
\end{proposition}

\begin{proof}
Blocks with a spin $1/2$, two spins $1$ and two spins $3/2$ are separable from their exact thresholds (\cref{prop:dimer,prop:six} and Ref.~\cite{Sch03}), and the other blocks of $N\le\KnNmax$ from the block certificates. For each of the \KnMomBlocks\ blocks with $j_A\ge1$, other than $(1,1)$, that occur for $N\le\KnMomNmax$, the deposited script \texttt{kn\_coh.py} computes $C$ and the matrices $A_J$ in exact rational arithmetic and covers $0\le\beta\le1/T_{\rm m}(j_A,j_B)$ by intervals on which both matrices of \cref{lem:coh} are positive definite, \KnMomSegs\ intervals in total; $T_{\rm m}$ lies a relative $10^{-4}$ above the numerically located edge of the criterion. For the \KnPolyBlocks\ blocks with $N\ge\KnMomNmin$ whose coherent-pair edge is too high, the script \texttt{kn\_poly.py} covers $0\le\beta\le1/T_{\rm cut}$ by \KnPolySegs\ intervals with simplices of \KnPolyStates\ product states. For the largest block of a balanced cut, $T_{\rm cut}$ lies a relative $2\times10^{-4}$ above the numerically located edge of the polytope, and every other block of the same size is certified at that temperature. Where the Gibbs weights lie close to a face of the simplex, as for the largest spins, we use instead a strictly positive approximate solution $x_c$ of $Wx=e(\beta_c)$ over a larger set of product states and the exact solutions $x(\beta)=x_c+W^{\sf T}(WW^{\sf T})^{-1}[e(\beta)-Wx_c]$ of $Wx=e(\beta)$, whose positivity the same Taylor bound proves. By \cref{lem:blocks} each cut is separable for $T\ge T_{\rm cut}(N)$, the largest of the thresholds of its blocks. $T_{\rm SSI}(N)$ is enclosed in interval arithmetic with the exact multiplicities of total spin, and $\langle\mathbf S^2\rangle$ increases with $T$. The script \texttt{verify\_kn.py} repeats every interval check.
\end{proof}

For the largest blocks of the balanced cuts, column generation places the separability threshold between $\KnPolyLPMin\%$ and $\KnPolyLPMax\%$ above $T_*$ for $\KnMomNmin\le N\le\KnPolyLPNmax$, at an absolute distance that decreases, separately for even and odd $N$, from $\KnPolyAbsMax J$ at $N=\KnPolyAbsMaxN$ to $\KnPolyAbsTop J$ at $N=\KnMomNmax$. A narrow PPT entangled range does exist there, as for $N=5$ to $9$.

\begin{proposition}\label{prop:pptentbig}
For $\KnPPTentBigN$ and for every even $N\le\KnPPTentBigEvenMax$ the Gibbs state of $H_N$ is PPT across every cut and entangled across its balanced cuts for $T_*(N)\le T<T_{\rm ent}(N)$, where $T_{\rm ent}(N)$ lies a relative $\KnPPTentBigMin\%$ to $\KnPPTentBigMax\%$ above $T_*(N)$, the largest value at $N=\KnPPTentBigMaxN$. For $\KnPPTentBigNmin\le N\le\KnPPTentBigNmax$ every cut is separable from a temperature that lies at most a relative $\KnTightOpenMax$ above $T_{\rm ent}(N)$, or above $T_*(N)$ where no $T_{\rm ent}(N)$ is given in \cref{tab:knall}.
\end{proposition}

\begin{proof}
By \cref{prop:pptN}, every cut is PPT for $T\ge T_*(N)$. The largest block of the balanced cut has no symmetric extension of the second level, for even $N$, or of the third, for odd $N$, that is PPT across every split, for every $T$ in an interval from below $T_*(N)$ to $T_{\rm ent}(N)$; we prove this with dual certificates as for \cref{prop:pptent}, verified in exact rational arithmetic and evaluated on a cover of the interval in interval arithmetic. The separability temperatures come from product-state certificates as for \cref{prop:allN}, recomputed close to the edges; \cref{tab:knall} lists both temperatures. The deposited script \texttt{verify\_all\_new.py} rechecks both kinds of certificates.
\end{proof}

\begin{figure}[t]
\centering
\includegraphics[width=\columnwidth]{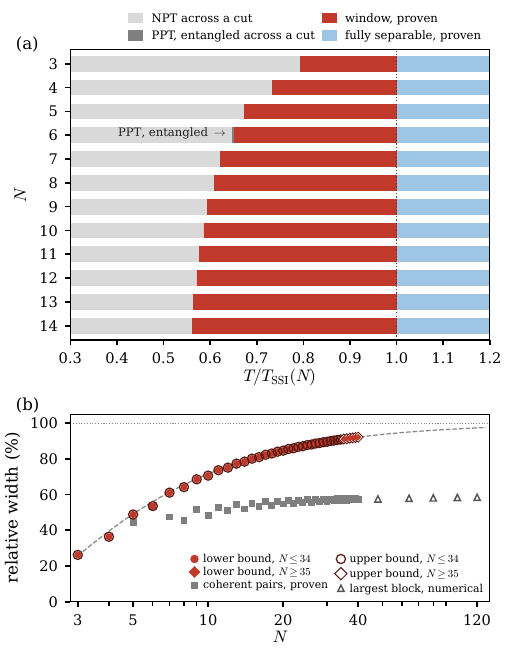}
\caption{\label{fig:kn}Whole Gibbs states of the all-to-all Heisenberg clusters $H_N$ (also Fig.~1 of Ref.~\cite{Letter}). (a)~Temperature on the scale of $T_{\rm SSI}(N)$, where $\langle\mathbf S^2\rangle=N/2$. Light gray: NPT across a cut; dark gray: PPT across every cut and entangled across a balanced cut, $\KnPPTsixPct\%$ of $T$ for $N=6$ (\cref{prop:six}); red: separable across every cut and not fully separable, proven (\cref{prop:allN}); blue: fully separable, proven (\cref{prop:full}). For $N=5$, $7$, $8$ and $9$ the PPT entangled ranges of \cref{prop:pptent}, and the gaps between $T_{\rm ent}$ and $T_{\rm cut}$, of at most $\KnCutGapMax$ for $N\le\KnNmax$ and $\KnTightOpenMax$ for $N\ge\KnMomNmin$ (from $T_*$ where no $T_{\rm ent}$ is computed), are too narrow to be seen at this scale. (b)~Relative width of the window $[T_-,T_{\rm SSI})$, where $T_-$ is the separability temperature of the cuts. Filled symbols: proven lower bounds from $T_{\rm cut}$ (\cref{prop:allN}); open symbols: upper bounds from $T_{\rm ent}$ or, where none is computed, from $T_*$ of the balanced cut. Circles: $N\le\KnFaceNmax$, where full separability from $T_{\rm SSI}$ is proven (\cref{prop:full}); diamonds: $\KnFaceNmaxPlus\le N\le\KnMomNmax$, where it is not, so that the two diamonds bracket the width truncated at $T_{\rm SSI}$. The two bounds coincide for $N=3$, $4$ and $6$ and differ by at most $\KnPolyWidthDiff\%$ for $N\ge\KnMomNmin$. Squares: proven lower bounds from coherent-pair mixtures alone (\cref{lem:coh}); triangles: the same for the largest block of a balanced cut alone, numerical. Dashed: asymptotic estimate from Eq.~\eqref{eq:largeN}, which tends to $100\%$.}
\end{figure}

Up to that precision the windows cover the whole range in which every cut is PPT and the state is entangled; for $N\le\KnFaceNmax$ their upper edge is exactly $T_{\rm SSI}$ (\cref{prop:full}), and their relative widths grow to at least $\KnPolyTopLo\%$ at $N=\KnMomNmax$ [\cref{fig:kn}(b)]. The PPT range from $T_*(N)$ to $T_{\rm SSI}(N)$, in which every cut is PPT and the state is entangled, follows Eq.~\eqref{eq:largeN} towards a relative width of $100\%$. Coherent-pair mixtures alone, with the exact thresholds above, already prove the windows with relative widths of at least $\KnMomWidthFiveMin\%$ for $5\le N\le\KnMomNmax$ ($T_{\rm m}$ in \cref{tab:knall}); they are not optimal: for two spins $3/2$ the edge of \cref{lem:coh} is $\KnMomCohSix$ instead of $3/\ln5=\KnBH$, and for two spins $2$ it is $\KnMomCohEight$ instead of $\KnCutEight$. For two spins $j$, numerical evaluation of the criterion places its edge at $\KnMomRatioFirst\,j$ for $j=\KnMomJmin$ and at $\KnMomRatio\,j$ for $j=\KnMomRatioJ$; with $T_{\rm SSI}(4j)$, this block alone would still allow a window of relative width $\KnMomWidthLarge\%$ at $N=\KnMomLargeN$.

\begin{table}[t]
\caption{\label{tab:kn}Whole Gibbs states of all-to-all Heisenberg clusters, $H_N=J\sum_{i<j}\mathbf S_i\cdot\mathbf S_j$, $J=1$. $T_{\rm PPT}$: PPT across every cut if and only if $T\ge T_{\rm PPT}$ (\cref{prop:dimer}). $T_{\rm ent}$: entangled across a balanced cut for every $T<T_{\rm ent}$, by the partial transpose below $T_{\rm PPT}$ and above it, $^b$, by Breuer's criterion or, $^d$, by exactly verified symmetric-extension certificates (\cref{prop:pptent}). $T_{\rm cut}$: separable across every cut for every $T\ge T_{\rm cut}$, exact where no mark is given and computer-assisted with the block certificates, $^c$ (\cref{prop:pptent,prop:allN}). $T_{\rm SSI}$, defined by $\langle\mathbf S^2\rangle=N/2$: fully separable if and only if $T\ge T_{\rm SSI}$ (\cref{prop:full}). Relative width, in $\%$, of the window $[T_-,T_{\rm SSI})$, where $T_-$ is the separability temperature of the cuts: exact, or bracketed by $T_{\rm cut}$ and $T_{\rm ent}$. $T_{\rm PPT}$, $T_{\rm ent}$ and $T_{\rm SSI}$ are rounded down, $T_{\rm cut}$ up.}
\begin{ruledtabular}
\begin{tabular}{rccccc}
$N$ & $T_{\rm PPT}$ & $T_{\rm ent}$ & $T_{\rm cut}$ & $T_{\rm SSI}$ & width \\
\hline
3 & 1.082021 & 1.082021 & $=T_{\rm ent}$ & 1.365358 & $26.2$ \\
4 & 1.366675 & 1.366675 & $=T_{\rm ent}$ & 1.864004 & $36.4$ \\
5 & 1.587406 & 1.587600$^d$ & 1.587606$^c$ & 2.362825 & $48.82$--$48.83$ \\
6 & 1.854397 & 1.864004$^b$ & $=T_{\rm ent}$ & 2.862265 & $53.6$ \\
7 & 2.086993 & 2.087208$^d$ & 2.087220$^c$ & 3.361948 & $61.07$--$61.08$ \\
8 & 2.348782 & 2.352248$^d$ & 2.352257$^c$ & 3.861750 & $64.17$--$64.18$ \\
9 & 2.586423 & 2.587766$^d$ & 2.587977$^c$ & 4.361619 & $68.53$--$68.55$ \\
10 & 2.845539 & 2.849301$^d$ & 2.849884$^c$ & 4.861526 & $70.58$--$70.63$ \\
11 & 3.085972 & 3.087447$^d$ & 3.087637$^c$ & 5.361458 & $73.64$--$73.66$ \\
12 & 3.343424 & 3.347807$^d$ & 3.347887$^c$ & 5.861407 & $75.07$--$75.09$ \\
13 & 3.585625 & 3.587143$^d$ & 3.587332$^c$ & 6.361367 & $77.32$--$77.34$ \\
14 & 3.841934 & 3.844866$^d$ & 3.845526$^c$ & 6.861336 & $78.42$--$78.46$ \\
\end{tabular}
\end{ruledtabular}
\end{table}

\subsection{Heisenberg magnets: an exact criterion and the thermodynamic limit}\label{sec:su2}

The isolated triangle of \cref{prop:heis} is a special case of a general statement, which uses only the symmetries of the Heisenberg interaction and of the lattice. Reducing the entanglement of SU(2)-invariant states of few spins to a small number of correlations is standard; see Ref.~\cite{WZ02} for two spins in Heisenberg chains and Refs.~\cite{Sch03,Sch05} for SU(2)-invariant states in general. The theorem is a corollary of Schur--Weyl duality, of the classification of Ref.~\cite{EW01} and of \cref{prop:ell}, which restates its time-reversal-invariant slice; its use is that it turns the energy per bond, a thermodynamic quantity, into an exact criterion for lattice triangles, and \cref{cor:lat} evaluates it in the thermodynamic limit. Time reversal is needed because the scalar chirality would otherwise enter the reduced state (\cref{sec:heis}). Without the cyclic symmetry, \cref{prop:ell} still decides full separability of any three spins of such a state from their three pairwise correlations, and PPT decides separability across each cut~\cite{EW01}.

\begin{theorem}\label{thm:su2}
Let $\rho$ be a state of $N$ spins $1/2$ that is invariant under $U^{\otimes N}$ for every $U\in SU(2)$ and under time reversal $\Theta=(i\sigma^y)^{\otimes N}K$, and let $i,j,k$ be three spins such that $\rho$ is invariant under a permutation of the spins that maps $i\to j\to k\to i$, a pure permutation of all $N$ spins without accompanying on-site unitaries. Then $c=\langle\boldsymbol\sigma_i\cdot\boldsymbol\sigma_j\rangle_\rho$ is the same for the three pairs, and the reduced state $\rho_{ijk}$ equals $\rho_x$ of \cref{sec:heis} with $x=(1+c)/2$. Consequently $\rho_{ijk}$ has a negative partial transpose across every bipartition if $c<-3/5$, is separable across every bipartition but not fully separable if $-3/5\le c<-1/2$, and is fully separable if $c\ge-1/2$.
\end{theorem}

\begin{proof}
The reduced state commutes with $U^{\otimes3}$, so by Schur--Weyl duality it is a linear combination $\sum_{\pi\in S_3}a_\pi V_\pi$ of the operators $V_\pi$ that permute the three spins. The permutation that maps $i\to j\to k\to i$ acts on $\rho_{ijk}$ by conjugation with a three-cycle $V_\gamma$, and $V_\gamma V_\pi V_\gamma^\dagger=V_{\gamma\pi\gamma^{-1}}$; averaging the expansion over this symmetry gives an expansion of the same operator in which the three transpositions have equal coefficients. Time reversal acts on $\rho_{ijk}$ as $(i\sigma^y)^{\otimes3}K$; every $V_\pi$ is real and commutes with $(i\sigma^y)^{\otimes3}$, so averaging over time reversal makes all coefficients real. Since $V_{(ijk)}^\dagger=V_{(ikj)}$, averaging with the adjoint makes the coefficients of the two three-cycles equal. The resulting operator is a linear combination of the class sums of $S_3$, which act as multiples of the identity on each isotypic component of $(\mathbb C^2)^{\otimes3}$. For qubits only the symmetric subspace and the component of total spin $1/2$ occur, hence $\rho_{ijk}=xP_{\rm s}/4+(1-x)(\id-P_{\rm s})/4$ with $x=\Tr[\rho_{ijk}P_{\rm s}]$. The three correlations are equal by the cyclic symmetry, and $\sum_{\rm pairs}\boldsymbol\sigma\cdot\boldsymbol\sigma=6P_{\rm s}-3$ gives $3c=6x-3$. The three statements are those proven for $\rho_x$ in \cref{sec:heis}, with $x\ge1/5\Leftrightarrow c\ge-3/5$ and $x\ge1/4\Leftrightarrow c\ge-1/2$; the cuts are related by the cyclic symmetry.
\end{proof}

\begin{corollary}\label{cor:lat}
Let $H=J\sum_{\langle ij\rangle}\mathbf S_i\cdot\mathbf S_j$, $J>0$, $\mathbf S=\boldsymbol\sigma/2$, act on a lattice or a periodic cluster whose symmetries act transitively on the bonds and include a rotation that permutes the three spins of an elementary triangle cyclically, and let $e(T)=\langle\mathbf S_i\cdot\mathbf S_j\rangle=E(T)/(JN_b)$ be the energy per bond in units of $J$. In the Gibbs state, every elementary triangle has a negative partial transpose across every bipartition if $e(T)<-3/20$, is separable across every bipartition but not fully separable if $-3/20\le e(T)<-1/8$, and is fully separable if $e(T)\ge-1/8$. Since $dE/dT=(\langle H^2\rangle-\langle H\rangle^2)/T^2\ge0$, the three conditions hold on consecutive temperature intervals $T<T_2$, $T_2\le T<T_3$ and $T\ge T_3$.
\end{corollary}

In \cref{cor:lat}, as in \cref{sec:heis} and in the Letter, $J$ multiplies $\mathbf S_i\cdot\mathbf S_j$; the isolated-triangle thresholds of \cref{prop:heis} are $1.082J$ and $1.365J$, which Ref.~\cite{Toth07}, with Pauli matrices, quotes as $4.33$ and $5.46$.

Four remarks place this result. First, the condition $e\ge-1/8$ is the bound that product states obey on every triangle, the separable-state bound of the energy witness of Ref.~\cite{DDB04}; \cref{thm:su2} shows that for the reduced state of a triangle this witness is exact, and that below its threshold the entanglement remains invisible to every bipartition down to $T_2$. The upper edge is thus known; what the theorem adds is the lower edge $e=-3/20$ and, through \cref{cor:lat}, the location of both edges in the thermodynamic limit. Second, the window is determined by the internal energy alone: since $\Tr H=0$, $E(T)=-\int_T^\infty C(T')\,dT'$, so the specific heat determines $T_2$ and $T_3$, and the nearest-neighbor correlation $\langle\mathbf S_i\cdot\mathbf S_j\rangle$ is also accessible through the first-moment sum rule of inelastic neutron scattering~\cite{HB74}. Third, the theorem applies equally to any three spins related by a threefold symmetry, for instance the next-nearest neighbors around a hexagon of the kagome lattice, with $c$ the corresponding correlation. Fourth, the negativity of every cut of a triangle vanishes at $T_2$, while the triangle stays entangled up to $T_3$, so a negativity computed for the triangle alone places the end of its entanglement at $T_2$. The negativity of bipartitions of the whole lattice, computed in Ref.~\cite{Sherman16}, is not limited in this way: if the reduced state of a region is NPT across a cut, the whole state is NPT across the corresponding bipartition, because partial traces preserve positivity and commute with partial transposition, and regions larger than a triangle remain NPT inside the window (see below).

\SuTwoText

\Cref{fig:nlce} shows how the expansions converge. For the kagome lattice the partial sums of orders three to seven, the resummed site-based expansion and the periodic 12-spin cluster nearly coincide in the window, and the thresholds obtained from orders three to seven differ by less than $10^{-3}J$. For the triangular lattice successive orders still oscillate near $T_2$, by up to $0.14J$ between orders three and seven, and the periodic 12-spin cluster lies visibly below the thermodynamic limit; this is the origin of the larger uncertainties of the triangular thresholds.

\begin{table*}[t]
\centering
\small
\caption{Windows of an elementary triangle in the spin-$1/2$ Heisenberg antiferromagnet $H=J\sum_{\langle ij\rangle}\mathbf S_i\cdot\mathbf S_j$, from \cref{cor:lat}: $e(T_2)=-3/20$ and $e(T_3)=-1/8$. $e_0$: ground-state energy per bond, from Refs.~\cite{Depenbrock12,Gonzalez22} in the thermodynamic limit. Thermodynamic-limit thresholds from numerical linked-cluster expansions, with the uncertainty in the last digit in parentheses, defined as the spread of the last orders and of resummations (N); tori: exact diagonalization.}
\label{tab:su2}
\begin{tabular}{lcccc}
\toprule
system & $e_0$ & $T_2/J$ & $T_3/J$ & width \\
\midrule
kagome, thermodynamic limit & $-0.2193$ & $0.917(2)$ & $1.239(1)$ & $35.1(3)\%$ \\
kagome, 12-site torus & $-0.2269$ & $0.946$ & $1.265$ & $33.7\%$ \\
triangular, thermodynamic limit & $-0.1815$ & $0.55(5)$ & $0.91(2)$ & $66(19)\%$ \\
triangular, 12-site torus & $-0.2034$ & $0.711$ & $1.059$ & $49.0\%$ \\
triangular, 13-site torus & $-0.1778$ & $0.587$ & $0.960$ & $63.5\%$ \\
\bottomrule
\end{tabular}
\end{table*}

\DMTextShort\ \Cref{sm:dm} gives the details.

\begin{figure*}[t]
\centering
\includegraphics[width=0.9\textwidth]{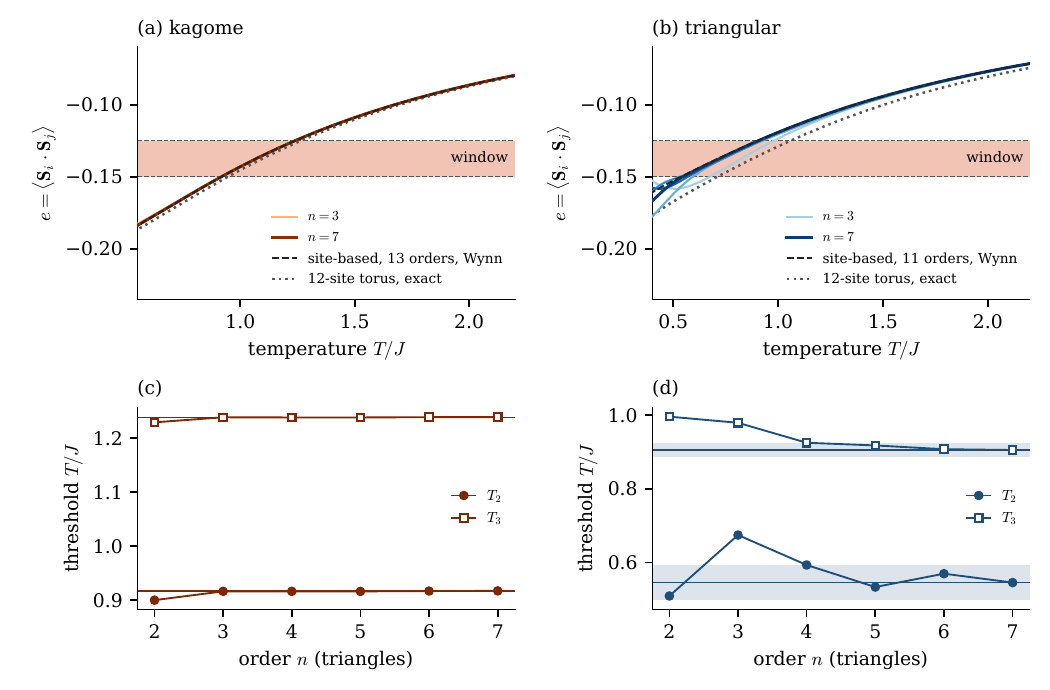}
\caption{Convergence of the linked-cluster expansions behind \cref{tab:su2}. (a), (b) Energy per bond $e=\langle\mathbf S_i\cdot\mathbf S_j\rangle$ of the spin-$1/2$ Heisenberg antiferromagnet on the kagome and triangular lattices. Solid lines: partial sums of the triangle-based expansions of orders $n=3,\dots,7$, from light to dark. Dashed: Wynn resummation of the site-based expansion. Dotted: exact result for a periodic cluster of 12 spins. By \cref{cor:lat}, an elementary triangle is separable across every cut but not fully separable while $e$ lies in the shaded band. (c), (d) Thresholds $T_2$ and $T_3$ obtained from the partial sums of order $n=2,\dots,7$; horizontal lines and bands: central values and uncertainties of \cref{tab:su2}.}
\label{fig:nlce}
\end{figure*}

\subsection{Anatomy of a rigorous thermal claim}\label{sec:anatomy}

\begin{table*}[t]
\caption{\label{tab:status}Status of the main claims. I: proven for the exact Gibbs state on a temperature interval; P: proven for the exact Gibbs state at the stated temperatures; B: exact for the computed binary64 state; T: theorem; A: asymptotic expansion, checked numerically; N: numerical.}
\footnotesize
\begin{ruledtabular}
\begin{tabular}{@{}p{0.52\textwidth}p{0.17\textwidth}p{0.25\textwidth}@{}}
claim & status & where \\
\hline
icosahedral face, $h=3$: separable across every cut, not fully separable, $T\in[\IntClaimLoplain,\IntClaimHiplain]$ & I & \cref{app:interval} \\
icosahedral face: fully separable for $T\ge\FullAllTplain$ ($c^2=4/5$); entangled at $T=\IcoLowplain$ & I; P & \cref{app:interval,app:fp} \\
three qubits with an exchange symmetry: separable across the cut if and only if PPT & T & \cref{prop:swap} \\
XY ring: separable across every cut if and only if $T\ge T_{\rm PPT}$, fully separable if and only if $T\ge T_{\rm SSI}$ & T & \cref{prop:xy} \\
XY ring, independent certificates: window on $[\XyLoplain,\XyHiplain]$; fully separable for $T\ge\XyFplain$ ($c^2=4/5$) & I & \cref{sec:xy,app:interval} \\
Heisenberg tetrahedron, whole state: window exactly on $[T_{2|2},3J/\ln5)$; certificates on $[\TetIntLoplain J,3J/\ln5)$ & T; I & \cref{cor:tet,sec:tet} \\
all-to-all dimers: closed-form partial-transpose spectrum; NPT below $T_*$; PPT exactly from $T_*$ for $N\le\KnExactNmax$ & T; T, exact computation & \cref{prop:dimer} \\
all-to-all dimers: $\lambda(\beta)=e^{-\beta M/2}\mathbf 1/Z$; PPT monotone in $T$; channels with $s-K$ even positive; PPT for $T\ge T_{\rm sec}$ & T & \cref{prop:ptexp} \\
all-to-all, every $N\ge3$: $T_{\rm PPT}(N)=T_*(N)\le U(N/2)$ & T, computer-assisted & \cref{prop:pptN} \\
all-to-all, every $N\ge3$: PPT across every cut and not fully separable for $T_*(N)\le T<T_{\rm SSI}(N)$ & T, computer-assisted for $N\le\KnWinExactN$ & \cref{prop:winN} \\
six spins: window exactly on $[3J/\ln5,T_{\rm SSI})$; $3|3$ cut PPT and entangled for $\KnPPTsix J\le T<3J/\ln5$ & T, one block computer-assisted (I) & \cref{prop:six} \\
all-to-all, $N\le\KnFaceNmax$: fully separable if and only if $T\ge T_{\rm SSI}(N)$ & T, computer-assisted (I) & \cref{prop:full} \\
all-to-all, $N=5,7,8,9$: balanced cut PPT and entangled for $T_{\rm PPT}\le T<T_{\rm ent}$; separable across every cut from $T_{\rm cut}$ & I & \cref{prop:pptent} \\
all-to-all, $\KnPPTentBigN$ and even $N\le\KnPPTentBigEvenMax$: balanced cut PPT and entangled above $T_{\rm PPT}$ & I & \cref{prop:pptentbig} \\
all-to-all, $4\le N\le\KnMomNmax$: separable across every cut for $T\ge T_{\rm cut}(N)$, within a relative $\KnPolyGapMax$ of $T_*$ for $N\ge\KnMomNmin$; not fully separable for $T<T_{\rm SSI}(N)$ & I & \cref{prop:allN} \\
all-to-all, large $N$: $T_{\rm SSI}=N/2-5/36+O(1/N)$, $T_*(N)=N/4+1/3+a_N/N+O(N^{-2})$ & A & \cref{app:largeN} \\
separability edges of the largest blocks for $N\ge\KnMomNmin$; coherent-pair edge of two spins $j\le\KnMomRatioJ$ & N & \cref{sec:kn} \\
Heisenberg triangle, modulated triangle, $U^{\otimes3}$- and time-reversal-invariant three-spin states & T & \cref{prop:heis,prop:ell} \\
lattice triangles: window if and only if $-3/20\le e<-1/8$ & T & \cref{thm:su2,cor:lat} \\
window location on the kagome and triangular lattices & N, assumes continuous $e(T)$ & \cref{sec:su2} \\
kagome bow-tie NPT up to $\KagBowtieTL J$ & N & \cref{sec:su2} \\
catalog windows exist at their centers & P for \TransferN\ of \TransferTot, B otherwise & \cref{app:cat,app:fp} \\
four-spin windows of two octahedral faces at three fields & P & \cref{app:four} \\
grid statements above the thresholds & B at the grid points & \cref{app:grid} \\
TFIM$_3$ and four-site blocks & B, also with $c^2=4/5$ and $4/7$ & \cref{tab:tfim} \\
other full-separability certificates ($c^2=16/19$ or $32/53$~\cite{Hil06}) & B & Tables~\ref{tab:random}, \ref{tab:icosa}, \ref{tab:tfim}, \ref{tab:stress}, \ref{tab:noisy}, \ref{tab:mol}, \ref{tab:lat} and~\ref{tab:field}; \cref{fig:summaryP} \\
window widths, and edges at other fields and in the catalog & N & \cref{sec:other,app:cat} \\
lag between cut and full-separability thresholds & N, observation & \cref{sec:mech} \\
random-state benchmarks & N, 70 certificates exact & \cref{sec:bench} \\
\end{tabular}
\end{ruledtabular}
\end{table*}

``Verified exactly'' has three levels, which \cref{tab:status} assigns to every claim: exact for the computed binary64 state (B), proven for the exact Gibbs state at a temperature (P), and proven on a temperature interval (I). We trace the steps for the window of the icosahedral face at $h=3$.
\begin{enumerate}[leftmargin=*,itemsep=1pt]
\item \emph{Computed state.} Exact diagonalization in binary64 gives $\tilde\rho(T)$ for the face.
\item \emph{Certificate and witness.} \Cref{alg:multi} returns a decomposition for one cut, and the dual of the DPS test a witness $\mathcal W$; both are rounded to rational numbers.
\item \emph{Exact check (B).} The certificate passes the test of \cref{app:exact} and the witness the tests of \cref{app:dps} in exact rational arithmetic, so $\tilde\rho(T)$ is separable across the cut and entangled.
\item \emph{Robust margins.} Exact arithmetic gives a Frobenius radius $\epsilon$ around $\tilde\rho(T)$ inside which the certificate absorbs every perturbation, and a bound $\lvert\Tr[\mathcal W\tilde\rho]\rvert/\lVert\mathcal W\rVert_{\rm op}$ for the witness (\cref{app:fp}).
\item \emph{Transfer (P).} Verified bounds on the eigendecomposition give $\lVert\rho(T)-\tilde\rho(T)\rVert_1\le\delta$ with $\delta$ below both margins, so the statements hold for the exact Gibbs state $\rho(T)$ (\cref{app:fp}).
\item \emph{Interval (I).} By \cref{lem:chord}, between two such temperatures the Gibbs curve stays within $(\Delta\beta)^2/4$ times the largest energy variance on the segment, which is at most $e^{\Delta\beta(E_{\max}-E_{\min})}$ times the variance at its hotter end; if the margins at both ends exceed this distance plus $\delta$, the statements hold for every temperature in between, because each of the three properties defines a convex set (\cref{app:interval}).
\item \emph{Symmetry.} A rotation of the icosahedron permutes the spins of the face cyclically, so one cut certificate covers all three cuts.
\end{enumerate}
The deposited script \texttt{verify\_interval.py --transfer} performs steps 3--7 from the stored certificates, witnesses and the Hamiltonian, recomputing the verified eigendecomposition bounds; without the flag it reads the transfer bounds from the deposited logs. The XY ring and the full-separability chain of the face follow the same route.

\begin{table*}[t]
\caption{\label{tab:verify}The deposited verifiers and the statements they print. Commands are run from \texttt{certificates/} with the deposited Python environment (NumPy, SciPy, CVXPY, python-flint, mpmath); the scripts under \texttt{code/} are run from their own directories. Invoke the scripts with Python and check the summaries below, not just the exit status. These commands cover the principal computer-assisted claims of \cref{tab:status}. The legacy driver \texttt{verify\_all\_new.py} requires its original path constants to point to the corresponding directories of the local checkout.}
\footnotesize
\begin{ruledtabular}
\begin{tabular}{@{}p{0.42\textwidth}p{0.50\textwidth}@{}}
command & what a passing run reports \\
\hline
\texttt{verify\_certificates.py} [\texttt{catalog/*.json}, \texttt{extra/*.json}, \texttt{grid/*.json}]
& one line per deposited certificate or witness, \texttt{PASS}, each rechecked in exact rational arithmetic; exit $0$. Without file arguments it rechecks the records of \texttt{certificates/} and skips the one without a stored certificate (\texttt{wen\_tfim4\_full\_T1.51}) \\
\texttt{verify\_interval.py --transfer}
& \texttt{cut certificate ... exact=PASS}, the transfer bound recomputed at each point (\texttt{2.233--2.272e-11}), one \texttt{segment [...] cut PASS witness(...) PASS} line per pair, and \texttt{interval [2.3615, 2.4101]: PASS}; exit $0$ \\
\texttt{verify\_chains.py full --transfer}
& \texttt{icosahedral face fully separable for every T >= 2.4113: PASS} and \texttt{ALL PASS} \\
\texttt{verify\_chains.py full xy --published-radius --transfer}
& \texttt{XY ring fully separable for every T >= 3.0887 ...: PASS} and \texttt{ALL PASS} \\
\texttt{verify\_chains.py tet}
& \texttt{Heisenberg tetrahedron separable across every cut for every T in [..., 3/ln5]: PASS} \\
\texttt{verify\_kn.py} [\texttt{--all}]
& \texttt{all-to-all N=...: ... window PASS} for every $N$, then \texttt{ALL PASS}; \texttt{--all} also checks full separability for $N\le9$ and takes about an hour \\
\texttt{verify\_all\_new.py dps} with the additional DPS record filenames (in \texttt{code/v7/limits})
& for each checked record, \texttt{exact PSD True, cover True, negative True}; without filenames only the two built-in records are checked \\
\texttt{verify\_all\_new.py poly} (same directory)
& \texttt{failures []} \\
\texttt{verify\_all\_new.py full} with arguments $24,\ldots,34$ (same directory)
& each full-separability record passes the configuration, coverage and interval checks \\
\texttt{kn\_exact.py 14} (in \texttt{code/v6})
& the $6j$ symbols in exact rational arithmetic; for every block and channel $K$ the polynomial $\lambda_K$ has no root in $(0,1)$ below the largest root, which is that of $\lambda_{s-1}$ \\
\texttt{prove\_large\_N.py} (in \texttt{code/v8/sharp/allN})
& \texttt{all conditions hold for every s >= 2000 (N >= 4000): True} \\
\texttt{sharp\_run.py 14 4000 2} and \texttt{sharp\_run.py 15 3999 2} (in \texttt{code/v8/sharp})
& one line per $N=14,\dots,4000$ across both runs, each reporting \texttt{all=True} \\
\texttt{symmetry\_scan.py}
& the exchange symmetry or $U^{\otimes3}$ invariance of \SymTotMinusNeed\ of the \SymTot\ centres, to $10^{-10}$ \\
\hline
the claims of type A and N, and those flagged as assumptions
& no verifier is deposited: their evidence is the proof, the asymptotic expansion checked against exact sums up to $N=\KnLargeNmax$, or the numerical thresholds they quote \\
\end{tabular}
\end{ruledtabular}
\end{table*}

\subsection{Icosahedral Ising molecule}

\begin{figure*}[t]
\centering
\includegraphics[width=0.86\textwidth]{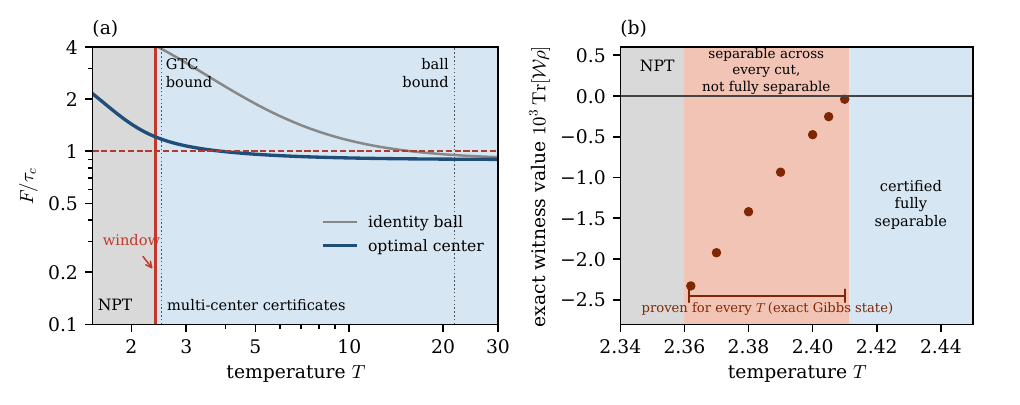}
\caption{\label{fig:icosaP}Triangular face of the icosahedral molecule at $h=3$. (a)~Single-ball criterion $F/\tau_c$, $\tau_c=1/(D-c^2)$ with $c^2=16/19$, for the ball around $\id$ (gray) and the optimal center (blue); a single ball certifies where the curve lies below $1$. Dotted: identity-ball bound ($T\approx22$) and generalized-trace-criterion bound ($T=2.5$) of Ref.~\cite{Parez24}. (b)~Exactly verified symmetric-extension witness values $\Tr[\mathcal W\rho]$; at every point each cut also has an exactly verified separability certificate, and the bar marks the interval on which both properties are proven for the exact Gibbs state (\cref{app:interval}). Shading in both panels: PPT fails (gray); separable across every cut but not fully separable (red, up to the numerical level-three threshold); fully separable (blue), proven for every $T\ge\FullAllTplain$ with $c^2=4/5$.}
\end{figure*}

The frustrated molecule of Ref.~\cite{Parez24} has twelve spins on the vertices of an icosahedron with $H=J\sum_{\langle ij\rangle}\sigma^x_i\sigma^x_j-h\sum_i\sigma^z_i$, $J=1$ and $h=3$. We diagonalize $H$ exactly ($2^{12}$ states) and study an adjacent pair and a triangular face. The three spins of a face are related by a rotation of the icosahedron, so all three cuts of a face are equivalent. As a check of conventions we reproduce the ball bounds of Ref.~\cite{Parez24}, $T_2^{\rm ball}=\IcoBallTwoplain$ and $T_3^{\rm ball}=\IcoBallThreeplain$ (quoted there as $8$ and $22$), which correspond to the conservative trace-fixed radii $c_n^2=1$ and $c_n^2=1/2$; for the pair the identity ball with the optimal two-qubit radius $c=1$~\cite{GB02} certifies from $T=7.15$.

\begin{table*}[t]
\centering
\small
\caption{Separability temperatures of the icosahedral Ising molecule ($J=1$, $h=3$). Ref.~\cite{Parez24}: temperature at which the logarithmic negativity of the pair vanishes, and upper bounds from the generalized trace criterion (GTC) of Ref.~\cite{Wen25}, which for full separability uses the trace-fixed radius $c_n=0.970$ (\cref{prop:radius}); its ball bounds, $T\approx8$ for the pair and $T\approx22$ for the face, are reproduced in the text. Our lower bound is a temperature at which the stated test proves entanglement in exact arithmetic (\cref{app:lower,app:dps}); DPS refers to level 3 of the symmetric-extension test and filtered DPS to level 2 after an optimized local filter (\cref{app:dps}); our upper bound is the smallest temperature with an exactly verified certificate. Status: B, exact for the binary64 state, except the entanglement of the face at $2.4112$ (P, \cref{app:fp}) and its full separability (I, with $c^2=4/5$ for every $T\ge\FullAllTplain$, \cref{app:interval}); the cuts of the face are proven separable for the exact Gibbs state on $[\IntClaimLoplain,\IntClaimHiplain]$, and the other full-separability certificates use $c^2=16/19$.}
\label{tab:icosa}
\begin{tabular}{lccc}
\toprule
 & Ref.~\cite{Parez24} & entangled at & certified from \\
\midrule
pair, separable & $1.792$ (negativity) & 1.791394 (PPT) & 1.79142 \\
face, separable across each cut & -- & 2.359891 (PPT) & 2.35993 \\
face, fully separable & $2.5$ (GTC, $c_n$) & 2.4112 (filtered DPS) & 2.4113 \\
face, biseparable & $2.0$ (GTC) & 1.662887 (PPT mixer) & 1.6635 \\
\bottomrule
\end{tabular}
\end{table*}

\begin{figure}[t]
\centering
\includegraphics[width=\columnwidth]{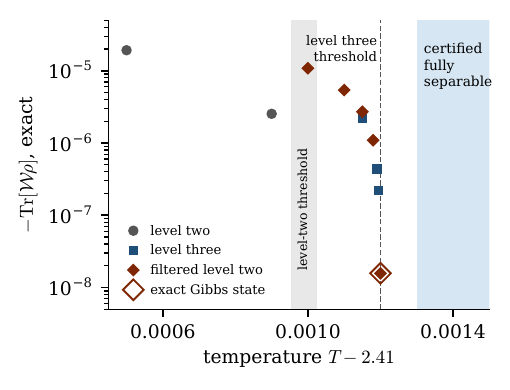}
\caption{Upper edge of the window of the icosahedral face ($J=1$, $h=3$). Points: values $-\Tr[\mathcal W\rho]>0$ of DPS witnesses verified in exact arithmetic for the computed Gibbs state, at level two, at level three and at level two after an optimized local filter. Open diamond: the filtered witness at $T=\IcoLowplain$, whose conclusion is carried over to the exact Gibbs state by the error bounds of \cref{app:fp}. Gray band: numerical level-two threshold; dashed line: numerical level-three threshold; blue: exactly verified full-separability certificates at $T=\IcoFullCertplain$ and on the grid above it.}
\label{fig:edge}
\end{figure}

\Cref{tab:icosa,fig:edge,fig:icosaP} summarize the results; \cref{fig:icosaP} shows the filtered-ball criterion and the witness values across the window. The face is certified fully separable at \IcoFullCert\ and at every point of the grid above it. At level two of the symmetric-extension hierarchy, a witness verified in exact arithmetic (\cref{app:dps}) proves full-separability entanglement at \IcoDPSTwoExact, and the numerical bisection of the same test places its threshold in $[2.41095,2.41103]$. Level three, solved in the symmetry-reduced form of \cref{app:dps}, raises the exactly verified bound to \IcoDPSExact, and a level-two witness sharpened by an optimized local filter (\cref{app:dps}) to \IcoLow; at this temperature, at \IcoFullCert\ and at the window center the rigorous error bounds of \cref{app:fp} carry the conclusions over to the exact Gibbs state. The numerical thresholds of levels three and four, \IcoLvlThree\ and \IcoLvlFour, agree within the accuracy of the conic solver, about $10^{-7}$ in $T$, so going from level three to level four no longer moves the lower bound appreciably. The face is thus entangled at \IcoLow\ and fully separable at \IcoFullCert, and \cref{app:interval} extends full separability to every $T\ge\FullAllTplain$. The face therefore stops being entangled between \IcoLow\ and \IcoFullCert, an interval of relative width \IcoGapPct. Reference~\cite{Parez24} reports full separability from $T_3^*=2.5$ with the criterion of Ref.~\cite{Wen25}, which for three qubits uses the trace-fixed radius $c_n=0.970$ in a free-scaling form (\cref{prop:radius}), so that value is not established by its original argument; our certificates prove it and extend full separability to every $T\ge\FullAllTplain$. The single optimal center alone already certifies from \IcoSingle, and the identity ball with the radius of \cref{prop:radius} from \IcoBallHild.

The two lower bounds for full separability differ. Numerically, every cut is NPT below $T=\IcoFullPPTplain$, and an exact NPT vector proves entanglement at $T=\IcoNPTplain$. Reflections of the icosahedron exchange any two spins of the face, so by \cref{prop:swap} each cut is separable exactly where it is PPT; independently of this, the certificates show that the face is separable across each cut at \IcoCutCert\ and on the grid above it. Full separability, however, is not reached at \IcoLow. Between these temperatures the face is separable across every bipartition and yet not fully separable. It is therefore entangled although no bipartition carries entanglement, and it is PPT with respect to every cut. At the center of the window, $T=\RigTCut$, every cut has an exactly verified separability certificate, and a level-two DPS dual witness $\mathcal W$ with $\Tr[\mathcal W\rho]<0$ was checked in exact rational arithmetic, including positive definiteness of all its decomposition blocks; both are deposited. \Cref{app:interval} extends this to a whole interval: certificates with rigorous margins at \IntN\ temperatures, \IntWN\ exactly verified witnesses, the bound of \cref{lem:chord} on the distance of the Gibbs curve from its chords and the threefold symmetry of the face prove that for every $T\in[\IntClaimLoplain,\IntClaimHiplain]$ the exact Gibbs state of the face is separable across every bipartition and not fully separable. There the face is biseparable, separable and PPT across every cut, and still not fully separable, so no test applied to a single bipartition can detect its entanglement and no entanglement can be distilled across any cut. This is a property of the three-spin marginal: the four spins of two adjacent faces are NPT up to $T=\IcoRhombusPPTplain$ (\cref{tab:four}), above the window.

States that are separable for all bipartitions but not fully separable have been constructed, for example as maximally robust states found with adaptive polytopes~\cite{Ohst24}. Bound entanglement in thermal states has been found before. In the three-spin Heisenberg chain, invariance under $U^{\otimes3}$ makes PPT across each cut equivalent to separability, so a window of the same type follows from the PPT thresholds, and optimal spin-squeezing inequalities detect its entanglement~\cite{Toth07}; \cref{sec:heis} gives this window in closed form. For XY and Heisenberg rings of up to nine spins, Ref.~\cite{Toth07} finds Gibbs states that are PPT across every bipartition and violate spin-squeezing inequalities; for a four-spin Heisenberg model with next-nearest-neighbor coupling it reports that symmetric-extension tests of every bipartition reproduce the PPT thresholds within numerical accuracy, which suggests separability across every cut, and concludes that spin-squeezing inequalities can detect bound entanglement for which all bipartitions are separable. In Refs.~\cite{Patane07,Ferraro08,Cavalcanti10} the absence of distillable entanglement follows from PPT across the relevant cuts. Across a cut of type $2\otimes4$ PPT does not in general imply separability~\cite{Hor97}; for the face, as for the XY ring, it does by \cref{prop:swap}, and the certificates prove separability of each cut independently. The state is thus of the type of the unextendible-product-basis constructions~\cite{UPB99}, and its entanglement is certified by an exactly verified symmetric-extension witness rather than by a numerical test.

For biseparability, an exactly verified PPT-mixer witness detects genuine tripartite entanglement at \IcoBisepExact, just below the numerical threshold \IcoBisepNum\ of the test, and the face is certified biseparable at \IcoBisepCert\ and on the grid above it, which lowers the upper bound $T^*_{\rm GME}\le2.0$ of Ref.~\cite{Parez24}. For the adjacent pair PPT is exact, and the certificate confirms the threshold \IcoPairPPT\ constructively. This threshold agrees with the value $T_{\mathcal E}=1.792$ at which the logarithmic negativity of an adjacent pair vanishes in Ref.~\cite{Parez24}. Since PPT is necessary and sufficient for two qubits~\cite{Hor96}, the value \IcoPairPPT\ is the exact threshold of the computed state.

\subsection{Transverse-field Ising chain}\label{sec:tfim}

We take the infinite chain $H=-\sum_i(X_iX_{i+1}-hZ_i)$ at the critical field $h=1$, the setting of Ref.~\cite{Wen25}. Reduced states of contiguous blocks of $\ell=3,4$ sites follow from the Majorana two-point function by Wick's theorem~\cite{Pfeuty70}. We evaluate them for the three central sites of an open chain of $160$ sites as a proxy for the infinite chain; from the decay of correlations we estimate that boundary effects are below $10^{-15}$ at all temperatures used, and our certificates refer to this proxy state. For an open chain of 10 sites the free-fermion construction agrees with exact diagonalization of the same chain to $2\times10^{-16}$ and agrees with the PPT thresholds of Ref.~\cite{Wen25}, which are our values truncated to the digits quoted there.

\begin{table*}[t]
\centering
\caption{Separability temperatures of $\ell$-site blocks of the critical transverse-field Ising chain. The lower bound is a temperature at which entanglement is proven in exact arithmetic, by a negative expectation value of a partial transpose ($^\dagger$by a PPT-mixer witness for biseparability; \cref{app:lower}). GTC and the iterative algorithm of Ref.~\cite{Kam12} are the upper bounds reported in Ref.~\cite{Wen25}; for full separability the GTC uses the trace-fixed radii $c_n(3)=0.970$ and $c_n(4)=0.792$ in the free-scaling criterion (\cref{prop:radius}), whereas the cut and biseparability values use the bipartite radius $1$. Our certificates confirm full separability at $1.3639$ and $1.370$ for three sites and at the GTC value $1.54$ for four sites; at the value $1.51$ of the iterative algorithm we found no certificate (\cref{sec:thermal}). The last column is our exactly verified certificate. Status: B, for the binary64 proxy state; the full-separability certificates use $c^2=16/19$ and $32/53$~\cite{Hil06} and also pass with the published radii $4/5$ and $4/7$~\cite{GB05}.}
\label{tab:tfim}
\begin{tabular}{lcccc}
\toprule
 & lower bound & GTC~\cite{Wen25} & iterative~\cite{Kam12,Wen25} & this work \\
\midrule
3 sites, full & 1.3637625 & 1.3639 & 1.370 & 1.3637636 \\
3 sites, cut $1|23$ & 1.1634345 & 1.1636 & 1.166 & 1.1634518 \\
3 sites, biseparable & 0.744869$^\dagger$ & 0.87 & 0.84 & 0.7452 \\
4 sites, full & 1.4977429 & 1.54 & 1.51 & 1.54 \\
\bottomrule
\end{tabular}
\end{table*}

For three sites the certified temperatures meet the PPT thresholds to within \TfimGapMax\ in absolute temperature, both for full separability and for the cut $1|23$; the largest difference occurs for the cut, a relative difference of \TfimGapCutRel, and for full separability the difference is \TfimGapFull. The separability temperatures of the proxy state are therefore determined to that resolution, and its three-site block has no PPT-entangled window of relative width above \TfimGapCutRel. For biseparability, the interval between the PPT-mixer bound and the upper bounds of Ref.~\cite{Wen25}, $0.87$ from the GTC and $0.84$ from the iterative algorithm of Ref.~\cite{Kam12}, narrows to \TfimBisepGap. \TfimFourText

\subsection{Survey: windows in other clusters}\label{sec:other}

\begin{figure}[t]
\centering
\includegraphics[width=\columnwidth]{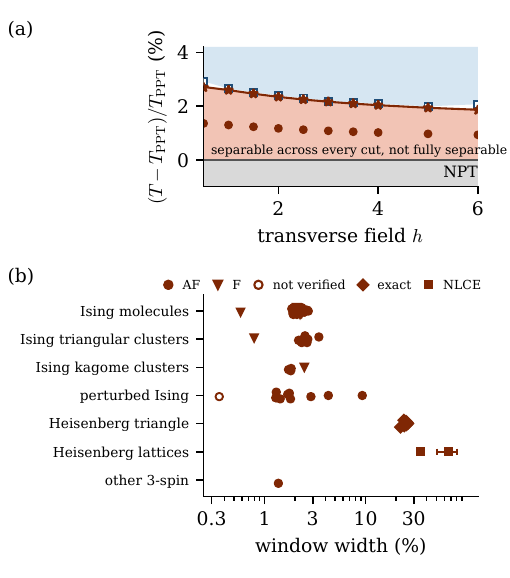}
\caption{\label{fig:summaryP}Overview of the windows. (a)~Window of the icosahedral face versus transverse field $h$, relative to the PPT threshold of every cut. Red: separable across every cut but not fully separable, up to the numerical level-two DPS threshold; gray: NPT; blue: above the lowest exact full-separability certificate (open squares, radius $c^2=16/19$), proven for all higher temperatures at $h=3$ only. Circles: window centers verified exactly; stars: exact DPS witnesses near the upper edge. (b)~Relative widths $(T_{\rm DPS}-T_{\rm PPT})/T_{\rm PPT}$ from the numerical thresholds, for triangles of Ising molecules (including panel (a)), of Ising lattice clusters and of perturbed Ising Hamiltonians, and for three-site subsystems with fewer than three bonds; three-site blocks of Ising chains have no window wider than $0.1\%$. Circles (triangles): antiferromagnetic (ferromagnetic); filled: verified exactly at the center; open: not verified; diamonds: exact widths of the Heisenberg triangle with one bond modulated by $\lvert\epsilon\rvert\le0.1$ (\cref{prop:heis,prop:ell}); squares: linked-cluster estimates for the Heisenberg lattices (\cref{fig:nlce}).}
\end{figure}

Windows of the same type are common (\cref{fig:summaryP}); \cref{app:cat} of the Supplemental Material~\cite{SM} gives the details and the tables. \FieldTextShort\ \MolTextShort\ \LatTextShort\ \RobTextShort\ Outside the icosahedral face and the XY ring, every window above except the one noted is verified at its center for the computed Gibbs state: there every cut has an exactly verified separability certificate and an exactly verified DPS witness is negative. Their widths, computed from the numerical PPT and level-two DPS thresholds, are numerical estimates, because a cut can stay entangled above its PPT threshold and the state can stay entangled above the level-two threshold.

\MechTextShort\ \Cref{sec:mech,app:mechq} give the details.

\section{Discussion}\label{sec:disc}

\Cref{tab:status} lists the status of the main claims. The filtered-ball method has a natural division of labor. The optimal single center is cheap: each block update is a linear solve of size $d_i^2$. It already captures most of the gain over the unfiltered ball, and it is invariant under local filtering. Column generation over filtered balls and product atoms makes the scheme complete, and every failure comes with a candidate witness. Column generation that keeps every generated atom, followed where necessary by polishing, settles near-boundary states, and \cref{lem:absorb} turns the resulting decomposition into a certificate that can be checked in exact arithmetic. In this way the conic machinery of the GTC hierarchy~\cite{Wen25} and the algorithmic machinery of Gilbert-type and polytope methods~\cite{Shang18,Ohst24} combine into one procedure whose output is a proof.

Combined with exactly verified outer witnesses, the certificates turn questions about thermal entanglement into statements with two rigorous sides. The icosahedral molecule shows why this matters. Bipartite tests are exact there, yet they miss a whole temperature window of entanglement. In this window the separable cone and the intersection of the cut-separable cones differ for a physical state, and only a test that is aware of the full multipartite structure resolves the difference. When a symmetry exchanges two of three qubits, the lower edge of such a window is the PPT threshold of the cut (\cref{prop:swap}), and the certificates matter most at the upper edge, full separability, unless further symmetries fix it too, as for the XY ring (\cref{prop:xy}); for triples without this symmetry, as under bond disorder or a Dzyaloshinskii--Moriya interaction, they are needed at both edges. All-to-all clusters show that the regime is not confined to subsystems: their whole Gibbs states are invisible to every bipartition over windows that widen with the number of spins (\cref{sec:kn}), and symmetry reduces their certificates to two-spin problems and to the face of the separable set on which the spin-squeezing inequality is tight, which carries the method well beyond the dimensions in which general certificates are feasible. Two of their features differ from what PPT alone would suggest: full separability sets in exactly at the spin-squeezing temperature (\cref{prop:full}), and from five to twenty spins, and for even sizes up to thirty, separability across the cuts sets in above the PPT temperature (\cref{prop:six,prop:pptent,prop:pptentbig}). Mixtures of spin coherent states and product-state certificates extend the proof of the windows to $N=\KnMomNmax$ and locate their lower edges within a relative $\KnPolyGapMax$ of the PPT temperature for $N\ge\KnMomNmin$ (\cref{prop:allN}). For every $N$, the matrix-exponential form of the partial transpose places the PPT edge exactly at $T_*(N)$, below the closed form $U(N/2)$, and the range from $T_*(N)$ to $T_{\rm SSI}(N)$, in which every cut is PPT and the state is entangled, never closes (\cref{prop:pptN,prop:winN}). Whether the spin-squeezing inequality is exact for every $N$ and whether the cuts are separable over most of this range for every $N$, as the numerical edge of the coherent-pair criterion for the largest block indicates up to $N=\KnMomLargeN$, are open. The remaining interval of relative width \IcoGapPct\ shows that, for this state, level three of the symmetric-extension hierarchy, made affordable by the symmetry reduction of \cref{app:dps}, already locates the full-separability temperature to that precision. \Cref{fig:summaryP}(b) collects the relative widths of the three-spin windows found in this work.

Four limitations remain. First, the certificates require product-state optimization and a cone program on the subsystem, which restricts them to a few spins; for Heisenberg magnets \cref{thm:su2} transfers the small-subsystem result to the thermodynamic limit, but for other interactions the windows are established on finite clusters. Second, the pricing problems are NP-hard in general, so \cref{thm:finite} bounds the number of oracle calls and not the running time, and it applies to a Frank--Wolfe variant of the scheme rather than to \cref{alg:multi} itself. In our runs seesaw pricing, column generation and polishing were reliable up to $D=16$, the largest dimension we tested, except for the four-site block of the Ising chain at $T=1.51$, close to its PPT threshold, where no certificate was found within $30$ minutes, whereas $T=1.54$ is certified; for the whole tetrahedral Ising cluster in a transverse field, polishing certified full separability \FourTetPct\ above the PPT threshold (\cref{sec:four}). Third, the master problem has $D^2$ equality constraints and one second-order cone of dimension $D^2+1$ per center, so each interior-point iteration with dense linear algebra costs $O(D^6)$ operations. The single-center step has no such limitation. For larger systems, symmetry-adapted centers and atoms are the natural next step, for example translation-invariant filters for chains. Fourth, apart from \IntervalSystems, our thermal upper bounds are certificates at the reported temperatures, supplemented by certificates on a temperature grid above them (\cref{app:grid}); since separability need not be monotone in temperature~\cite{Arnesen01}, the grid does not by itself exclude entanglement between its points. \Cref{lem:chord} closes this gap wherever the margins allow: a certificate with margin $m$ covers a step in $\beta$ of order $\sqrt{4m/\mathrm{Var}(H)}$. For the icosahedral face this required \IntN\ certificates for the window interval and certificates at \FullAllN\ temperatures for the whole range above the full-separability threshold (\cref{app:interval}); close to a threshold the margins shrink, so other systems would need correspondingly dense grids.

Three further questions are open. A refereed proof of the radius of Ref.~\cite{Hil06}, or a larger free-scaling radius for three qubits, would make the values that use it rigorous and improve every single-center bound immediately. The optimal-center problem also defines a computable local-filter invariant, $\min_WF$, whose relation to entanglement measures is unexplored. Finally, the DPS relaxation, unlike separability and unlike the optimal filtered ball, is not invariant under local filters (\cref{sec:heis}). Optimizing a local filter before the test brings level two to the level-three threshold for the icosahedral face (\cref{app:dps}); how far filtered low levels can replace higher levels in general is open.

\emph{Uniform thermal window.}---Beyond the size-by-size certificates, the
Kac-normalized model $H=(J/N)\sum_{i<j}\mathbf s_i\cdot\mathbf s_j$
admits a size-uniform window: for every $N\ge10^{12}$ and every
$t=T/J\in[49/100,99/200]$, the Gibbs state is separable across every
bipartition while not fully separable.  In the normalization
$H_N=J\sum_{i<j}\mathbf s_i\cdot\mathbf s_j$ used above, the same window is
$T/J\in[49N/100,99N/200]$.  For $N=6$, with the unnormalized cluster
Hamiltonian and a single-bond defect of relative strength at most $10^{-5}$,
two closed windows are certified, one with every cut PPT but a $3|3$ cut
entangled and one with every cut separable but the state not fully separable;
neither has been verified experimentally.  The derivation, constants and scope
follow.


\emph{Uniform all-to-all window.}---Take the Kac-normalized all-to-all
Heisenberg model $H=(J/N)\sum_{i<j}\mathbf s_i\cdot\mathbf s_j$ with $J>0$,
$t=T/J$ and $k_B=1$.  Since
$H=(J/2N)\bigl(\mathbf S^2-3N/4\bigr)$ with
$\mathbf S=\sum_i\mathbf s_i$, the Gibbs operator is, up to a scalar,
$\exp[-\mathbf S^2/(2Nt)]$, and the Casimir eigenvalue on total spin $J$ is
$J(J+1)$.  Then for every integer $N\ge N_0=10^{12}$ and every
$t\in[a,b]=[49/100,99/200]$, the Gibbs state is separable across every
bipartition and yet not fully separable.  The value $N_0$ is a sufficient
bound, not the minimal size, and the interval is not claimed to be sharp.
Here $H$ is Kac-normalized, with the coupling scaled by $1/N$.  In the
normalization $H_N=J\sum_{i<j}\mathbf s_i\cdot\mathbf s_j$ used for the
finite clusters below, the same window is
$T/J\in[49N/100,99N/200]$.

\emph{Reduction to dimer blocks.}---For a cut $A|B$, decompose
$\mathcal H_A=\bigoplus_j(V_j\otimes W_{A,j})$ into local SU(2) irreducibles
$V_j$ and multiplicities $W_{A,j}$, and likewise for $B$.  The Gibbs operator
is block diagonal in the local labels and acts as the identity on the
multiplicity factors, so each normalized block is the Gibbs state of a
Heisenberg dimer of spins $j_A,j_B$ tensored with the maximally mixed
multiplicity state; the full state is a classical mixture of these blocks with
local orthogonal labels.  Hence it suffices that every dimer block be
separable.  With $j_A\le j_B$ and $s=j_A+j_B\le N/2$, the inverse temperature
of a block is
\begin{equation}\label{eq:window-tau}
\tau=\frac{1}{2Nt}\le\frac{1}{4st}\qquad(s>0),
\end{equation}
and all estimates below are uniform in the imbalance $j_B-j_A$ and in the cut.

\emph{Large blocks: coherent channels and the exact residual.}---Let
$p=2j_A$, $q=2j_B$, $\delta=q-p$, $s=j_A+j_B$, $x=s+2$ and
$D=(p+1)(q+1)\le x^2$; consider $s\ge2000$.  Put $y=(1-\cos\theta)/2$ and
label the total-spin channels by $J=\delta/2+k$, $0\le k\le p$.  In the
finite angular-momentum space, let $f_J(y)=\langle\psi_y|\Pi_J|\psi_y\rangle$, where $\psi_y$ is the normalized coherent product with relative angle $\theta$ and $\Pi_J$ is the spin-$J$ projector. Thus $\sum_J f_J(y)=1$; these polynomials have degree at most $p$ and satisfy the Casimir equation
\begin{equation}\label{eq:window-casimir}
\mathcal Af_J=J(J+1)f_J,\qquad
\mathcal A=y^2(1-y)\partial_y^2
+\bigl[-(p+q)y+(p+q-1)y^2\bigr]\partial_y
+s(s+1)-pq\,y,
\end{equation}
with the elementary action
\begin{equation}\label{eq:window-action}
\mathcal A y^j=(s-j)(s-j+1)y^j-(p-j)(q-j)y^{j+1}.
\end{equation}
Writing $h=\delta+k$, $r=p-k$ and
$f_J(y)=y^r\sum_{i=0}^{h}B_{h-i}(1-y)^{h-i}y^i$, the coefficients obey
\begin{equation}\label{eq:window-coeff}
\frac{B_{h-i}}{B_h}
=\frac{(h)_{\underline i}^{\,2}}{(k+h)_{\underline i}\,i!},
\qquad
\frac{[y^{r+n}]f_J}{B_h}
=(-1)^n\binom{h}{n}\frac{(k)_{\underline n}}{(k+h)_{\underline n}},
\end{equation}
where $(a)_{\underline n}=a(a-1)\cdots(a-n+1)$; the second identity is an
inclusion--exclusion count, gives the adjacent ratio
$-{(k-n+1)(h-n+1)}/[{n(k+h+1-n)}]$, and vanishes for $n>k$, so the degree
is at most $p$.  Equivalently the adjacent ratio follows from
$E_r-E_{r+n}=n(2J+1-n)$ in \eqref{eq:window-casimir}.  These are exact
finite identities, not asymptotic approximations.

\emph{Heating positivity, and why cooling needs its own argument.}---For
$u\ge0$ the operator $e^{u\mathcal A}$ preserves nonnegativity on
polynomials of degree at most $p$ on $[0,1]$: after subtracting a constant
$K>\max V$ from the zero-order potential and adding $\epsilon e^u$ to the
solution, a first interior zero would force the time derivative to be
strictly positive, while at $y=0$ both derivative coefficients vanish and at
$y=1$ the second-order coefficient vanishes with drift $-1$.  Consequently,
if a block is a coherent-pair mixture at inverse temperature $\tau_0$, then
at $\tau_1\le\tau_0$ the functional
$\ell_1(g)=\ell_0(e^{u\mathcal A}g)/\ell_0(e^{u\mathcal A}1)$ with
$u=\tau_0-1/(2Nt_1)\ge0$ is again a coherent-pair mixture with the same
Gibbs weights $w_J(t_1)$. Thus a coherent-pair mixture representation propagates to higher temperature.  The cooling direction is an antidiffusion and is not covered
by this argument; it is treated by the finite truncation below.

\emph{Cooling: adjoint truncation, waiting times, endpoint flux.}---Let
$a(y),b(y),V(y)$ denote the diffusion, drift and potential coefficients of
$\mathcal A$.  Integration by parts gives
$\int_0^1 f\,\mathcal A g=\int_0^1(\mathcal A^*f)g$ with boundary term
$[afg'+(bf-(af)')g]_0^1=0$, because $a$ vanishes at both endpoints and
$b=a'$ there.  Directly,
\begin{equation}\label{eq:window-adjoint}
\mathcal A^*y^j=(s+j+1)(s+j+2)y^j-(p+j+2)(q+j+2)y^{j+1}.
\end{equation}
Set $c_0(0)=1$, $c_{j>0}(0)=0$ and
\begin{equation}\label{eq:window-recursion}
c_0'=-(s+1)(s+2)c_0,\qquad
c_j'=-(s+j+1)(s+j+2)c_j+(p+j+1)(q+j+1)c_{j-1}.
\end{equation}
All finite-order coefficients are nonnegative, but for
$f_M=\sum_{j=0}^M c_jy^j$ the exact residual is
\begin{equation}\label{eq:window-residual}
\partial_\tau f_M
=-\mathcal A^*f_M-(p+M+2)(q+M+2)c_M\,y^{M+1}.
\end{equation}
Hence nonnegative coefficients alone do not represent the Gibbs moments:
the monomial $y^r$ loses the term
$(p+M+2)(q+M+2)c_M/(M+r+2)$, and with
$D_j=(s+j+1)(s+j+2)$ the ratio of successive coefficients is
\begin{equation}\label{eq:window-ratio}
\frac{h_j}{h_{j-1}}
=\frac{(p+j+1)(q+j+1)}{(s+j+1)(s+j+2)}
=1-\frac1j+O_{p,q}(j^{-2}),
\end{equation}
which does not vanish.

To locate the missing mass, set $h_0=1$,
$h_j/h_{j-1}=(p+j+1)(q+j+1)/D_j$ and $c_j=h_ju_j$ (the $h_j$ are constants).
Then $u_{-1}=0$ and
\begin{equation}\label{eq:window-waiting}
u_j'=D_j(u_{j-1}-u_j).
\end{equation}
If $X_j\sim\mathrm{Exp}(D_j)$ are independent and
$S_j=\sum_{i=1}^{j}X_i$, then
$u_j(\tau)=\Pr(S_j\le\tau<S_j+X_0)$.  Since
$\mathbb E S_j=\sum_{i=1}^{j}D_i^{-1}$ is bounded,
$S_j\uparrow S_\infty<\infty$ almost surely, so $u_j\uparrow u_\infty$ and
$u_\infty(\tau)>0$ for every $\tau>0$: a sufficiently far tail sum is below
$\tau/2$ with positive probability, a finite prefix is confined to
$[0,\tau/2]$, and $X_0>\tau$ has positive probability.  Moreover
$jh_j\to H=\Gamma(s+2)\Gamma(s+3)/[\Gamma(p+2)\Gamma(q+2)]\le s+2$.  Also
$0\le u_j\le1$ and $h_j=O_{p,q}(1/j)$, so $f_M\to f_\infty$ in $L^1[0,1]$.
For a bounded polynomial $g$ the truncation deficit is
$(p+M+2)(q+M+2)c_M\int_0^1y^{M+1}g\,dy\to Hu_\infty g(1)$, because the
normalized measures $(M+2)y^{M+1}dy$ concentrate at $y=1$.  Thus every fixed
test monomial sees the same strictly positive endpoint flux $Hu_\infty$, and
for the coherent channel $f_J$,
\begin{equation}\label{eq:window-flux-identity}
w_J(0)e^{-E_J\tau}-\int_0^1f_\infty(y,\tau)f_J(y)\,dy
=f_J(1)\int_0^\tau Hu_\infty(v)e^{-E_J(\tau-v)}\,dv\ \ge0.
\end{equation}
So the truncation underestimates each channel's unnormalized Gibbs weight,
the missing mass sits at $y=1$, and it cannot be discarded on the basis of
pointwise positivity alone.

\emph{Chernoff integral and the flux ball.}---Take $Q=4x^2$.  Since
$D_j=(x+j-1)(x+j)\le(x+j)^2$,
\begin{equation}\label{eq:window-chernoff}
\sum_{j\ge1}\log\Bigl(1+\frac{Q}{D_j}\Bigr)
\ge x\int_1^\infty\log\Bigl(1+\frac4{v^2}\Bigr)dv-\log5
=xB-\log5,
\end{equation}
with $B=4\arctan2-\log5>196/75$ (the integral equals
$4\arctan2-\log5$ by parts, and $\log5<5/3$).  The Chernoff bound
$\Pr(S_\infty\le v)\le\exp(Qv)\prod_j(1+Q/D_j)^{-1}$ gives, for
$0\le v\le\tau$,
\begin{equation}\label{eq:window-uin}
u_\infty(v)\le5e^{-x(B-4x\tau)}.
\end{equation}
Let $R\ge0$ be the block operator whose $J$-sector is the missing weight
divided by $2J+1$, as in \eqref{eq:window-flux-identity}.  Since $H\le x$,
$E_J\ge0$ and $\sum_Jf_J(1)=1$,
\begin{equation}\label{eq:window-flux}
\|R\|_F\le\operatorname{tr}R
 \le 5x\tau\,e^{-x(B-4x\tau)},\qquad
 c_0=e^{-(x-1)x\tau},
\end{equation}
where $c_0$ is the constant term of $f_\infty$ from $c_0'=-(x-1)x\,c_0$.

For $s\ge2000$ one has $x\tau<511/1000$ (because $\tau\le1/(4st)$ and
$t\ge49/100$) and $B-5x\tau>1/20$, so
\begin{equation}\label{eq:window-ball}
\frac{\|R\|_F}{c_0}
 \le 5x\tau\,e^{-x(B-(5x-1)\tau)}
 \le 5x\tau\,e^{-x(B-5x\tau)}
 <3e^{-x/20}<\frac{1}{x^2}\le\frac{1}{D},
\end{equation}
the last comparison using $e^{x/20}\ge(x/20)^6/6!>3x^2$ for $x\ge2002$.
The uniform angular measure contributes $I/D$.  Write the unnormalized
operator as
\begin{equation}\label{eq:window-split}
X=\frac{I}{D}+\frac{R}{c_0}
=\Bigl(1+t\Bigr)\frac{I}{D}+M,\qquad
t=\operatorname{tr}\frac{R}{c_0}\ge0,\quad \operatorname{tr}M=0,
\end{equation}
where $M$ is the Frobenius-orthogonal projection of $R/c_0$ onto the
trace-zero subspace, so $\|M\|_F\le\|R/c_0\|_F$.  The traceless projection
is therefore taken \emph{after} the scalar part has been removed and the
state normalized: the normalized block is
\begin{equation}\label{eq:window-normalized}
\frac{X}{\operatorname{tr}X}
=\frac{I}{D}+\frac{M}{1+t},
\qquad
\Bigl\|\frac{X}{\operatorname{tr}X}-\frac{I}{D}\Bigr\|_F
\le\frac{\|R\|_F}{c_0}<\frac1D\le\frac{1}{\sqrt{D(D-1)}}.
\end{equation}
The last radius is exactly the normalized Gurvits--Barnum separable-ball
radius~\cite{GB02}; the unnormalized $I$-centred ball of radius one is not
used, since $X$ itself is at Frobenius distance of order $\sqrt D$ from $I$.
Thus $X/\operatorname{tr}X$ is separable, hence so is the positive multiple
$X$ and the whole block.  The remaining part $f_\infty-c_0$ is an exact
nonnegative mixture of co-rotating coherent product states.  No closure of
the separable cone under heating and no moment-cone positivity is assumed.

\emph{Small blocks and assembly.}---For $s<2000$ we have
$D\le(s+1)^2\le2001^2$ and $E_J\in[0,s(s+1)]$.  The unnormalized block is
$B=\sum_Je^{-\tau E_J}P_J=I+\Delta$ with
$\|\Delta\|_F\le\tau s(s+1)\sqrt D$ and
$|\operatorname{tr}\Delta|\le\tau s(s+1)D$.  Since the eigenvalues of $B$
lie in $[e^{-\tau s(s+1)},1]$, its trace is at least
$De^{-\tau s(s+1)}$, and the normalized block obeys
\begin{equation}\label{eq:window-small-dist}
\Bigl\|\frac{B}{\operatorname{tr}B}-\frac{I}{D}\Bigr\|_F
\le\frac{\tau s(s+1)e^{\tau s(s+1)}}{\sqrt D}.
\end{equation}
The single sufficient condition
\begin{equation}\label{eq:window-small}
\tau\cdot2000\cdot2001^2<1
\end{equation}
holds for $N\ge10^{12}$ and $t\ge49/100$ (then $\tau\le1.1\times10^{-12}$ and
$\tau s(s+1)<5\times10^{-6}$), and the same normalized separable ball then
applies.  Zero-spin blocks are trivial.  Combining the blocks over all cuts
yields separability of the Gibbs state across every bipartition throughout
$[a,b]$.

\emph{Not fully separable.}---Every fully separable state satisfies
$\langle\mathbf S^2\rangle\ge N/2$: for a product state with Bloch vectors
$\mathbf m_i=\langle\mathbf s_i\rangle$, $\|\mathbf m_i\|\le1/2$ and
\begin{equation}\label{eq:window-ssi}
\langle\mathbf S^2\rangle
=\frac{3N}{4}-\sum_i\|\mathbf m_i\|^2
+\Bigl\|\sum_i\mathbf m_i\Bigr\|^2\ge\frac N2,
\end{equation}
and linearity extends the bound to mixtures.  At $t=b=99/200$ the Gibbs
weights $P_S$, with $M=N/2$ and $S=S_{\min},\dots,M$, are proportional to
\begin{equation}\label{eq:window-weights}
P_S\propto(2S+1)^2
\frac{\binom{N}{M-S}}{M+S+1}
\exp\!\Bigl[-\frac{S(S+1)}{2Nt}\Bigr].
\end{equation}
Comparing with the reference weights
$Q_S\propto(2S+1)^2e^{-AS(S+1)/N}$, where
$A=N/(M+1)+1/(2t)\in[3+1/200,4]$, shows that $P_S/Q_S$ is nonincreasing, so
$P$ gives a smaller expectation to every increasing function than $Q$.  With
$x=(S+1/2)/\sqrt N$ and step $h=1/\sqrt N$, the reference weight is
proportional to $f(x)=x^2e^{-Ax^2}$, since $(2S+1)^2=4Nx^2$ and
$S(S+1)=Nx^2-1/4$ differ from these expressions only by $S$-independent
constants.  For even $N$ the allowed $S$ are integers, so the points $x_S$
are the midpoints of the grid $h\mathbb Z$; for odd $N$ they are
half-integers, so the same $x_S$ are the right endpoints.  In both cases the
sum over $S$ of a bounded-variation $\phi$ differs from $\int_0^\infty\phi$
by at most $h\,\mathrm{TV}(\phi)$, plus a tail that is far below $h$.  For
$m=0,1,2$ and $A\ge3$, the function $x^{m+2}e^{-Ax^2}$ is unimodal, so
$\mathrm{TV}(x^{m+2}e^{-Ax^2})=2\max_x x^{m+2}e^{-Ax^2}\le1$; the total
quadrature error in the numerator below is therefore at most $3h$.  With
$I_m=\int_0^\infty x^m e^{-Ax^2}dx$,
\begin{equation}\label{eq:window-moments}
I_2=\frac{\sqrt\pi}{4A^{3/2}}\ge\frac1{32},\qquad
\frac{I_4}{I_2}=\frac{3}{2A},\qquad
\frac12I_2-I_4=\frac{I_2(A-3)}{2A}\ge\frac1{51200}>3h .
\end{equation}
The drift term $S^2/N=x^2-hx+h^2/4$ contributes
$hI_3-h^2I_2/4>0$, so the quadrature bound gives
$\sum_SQ_S(\tfrac12-S^2/N)>0$.  Hence the reference, and therefore the
Gibbs, value of $\langle\mathbf S^2\rangle/N$ is strictly below $1/2$.  Since
$d\langle\mathbf S^2\rangle/dT$ is proportional to the energy variance and is
nonnegative, the same violation holds for all $t\le b$, in particular on
$[a,b]$, for both parities of $N$.  This gives the claimed failure of full
separability without assuming monotonicity of the fully separable set.

\emph{Certified $N=6$ defect windows.}---For six spin-$1/2$ with the
unnormalized cluster Hamiltonian
$H/J=\sum_{i<j}\mathbf S_i\cdot\mathbf S_j+\varepsilon\,\mathbf S_1\cdot
\mathbf S_2$ and every real $|\varepsilon|\le10^{-5}$, two closed windows of
positive width are certified: for $t\in[1.859199,1.859201]$ the Gibbs state is
strictly PPT across every cut but entangled across the designated $3|3$ cut
carrying the largest $(3/2,3/2)$ block; for
$t\in[2.299999,2.300001]$ it is separable across every cut but not fully
separable.  The windows are disjoint and neither is claimed tight.  In the
first window the certification uses exact angular-momentum coefficients with
rigorous interval arithmetic; after projection onto the $(3/2,3/2)$ block and
averaging over common rotations, neither of which can create $3|3$
entanglement, the Breuer witness $P_2-P_0$ has margin $w_1>10^{-4}$ and norm
one, with $p>3\times10^{-5}$ at the center.  In the second window the
certificate subtracts $\delta I/64$ with $\delta=10^{-3}$, which is dominated
by the smallest Gibbs weight, and the unsubtracted state has a
not-fully-separable witness of margin $w_2>1/5$ and norm $9$.  A Duhamel
estimate with Schatten H\"older gives a trace-norm error below
$8\times10^{-6}$ from each center to its whole rectangle.  The certified
bond defect is isotropic: it changes the Heisenberg exchange on the $1$--$2$
bond by $|\Delta J_{12}|/J\le10^{-5}$ (0.001\%), with operator-norm deviation
$\|\Delta H\|_{\rm op}\le7.5\times10^{-6}J$; it is not an anisotropic
(XXZ-type) spin term.  Here
$t=T/J$ refers to this unnormalized scale, not to the Kac-normalized scale of
the uniform window.

\emph{Experimental status.}---These two windows are model certificates, not
predictions for a material.  The V6 molecule has two triangles rather than
$K_6$ geometry; its reported fitted couplings are about $65$, $7$ and
$0.3\,$K, with same-material bond ratios $0.108$ and $0.0046$ relative to
$65\,$K, while the largest reported relative inhomogeneity is already
$O(1)$.  Thus the certified $10^{-5}$ isotropic bond defect is far more conservative
than existing fits, but is not an extrapolation to V6 and does not identify
the weakest coupling with a single-bond defect.  No material realizing the
$K_6$ defect model is claimed, and the certified windows have not been
verified experimentally.

\section*{Data availability}
\DataAvail

\appendix
\section{Radius conversion}\label{app:radius}

\begin{proof}[Proof of \cref{prop:radius}]
The cone generated by the free-scaling ball $\{X:\fro{X-\id}\le c_u\}$ is the circular cone with axis $\id$ whose half-angle $\theta$ satisfies $\sin\theta=c_u/\sqrt D$: the tangent from the origin to a ball of radius $c_u$ centered at distance $\fro{\id}=\sqrt D$. The cone generated by the trace-fixed ball is the circular cone over a disc of radius $c_n$ in the hyperplane $\Tr X=D$ at distance $\sqrt D$ from the origin, so $\tan\theta=c_n/\sqrt D$. Since $\mathcal S$ is a closed convex cone, it contains one ball if and only if it contains the common circular cone. The identity $1/\sin^2\theta=1+1/\tan^2\theta$ gives $D/c_u^2=1+D/c_n^2$.
\end{proof}

Inserting $c_n^2=(54/17)(2/3)^m$ gives Eq.~\eqref{eq:hild}, because $1/c_u^2=2^{-m}\big(\tfrac{17}{54}3^m+1\big)=2^{-m}\big(\tfrac{17}{2}3^{m-3}+1\big)$.

\section{Proofs for Sections \ref{sec:balls}--\ref{sec:multi}}\label{app:proofs}

\begin{proof}[Proof of \cref{rem:sopt}]
$\fro{sX_0-\id}^2=s^2\Tr X_0^2-2s\Tr X_0+D$ is minimized at $s=\Tr X_0/\Tr X_0^2$ with value $D-(\Tr X_0)^2/\Tr X_0^2$, and $\Tr X_0=\Tr[\rho W]$, $\Tr X_0^2=\Tr[\rho W\rho W]$. If $F\le\tau_c$, the optimal $sX_0$ lies in the free-scaling ball, so $X_0$ and hence $\rho=A^{-1}X_0A^{-\dagger}$ are separable.
\end{proof}

\begin{proof}[Proof of \cref{prop:equiv}]
Write the polar decomposition $A_i=U_iP_i^{1/2}$. Then $\rho_{\rm prod}^{-1/2}=\bigotimes_i(\Tr P_i^{-1})^{1/2}P_i^{1/2}$, so $A=\lambda^{1/2}\big(\bigotimes_iU_i\big)\rho_{\rm prod}^{-1/2}$ with $\lambda=\prod_i(\Tr P_i^{-1})^{-1}$.
\end{proof}

\begin{proof}[Proof of \cref{prop:dual}]
With $Y=W^{1/2}XW^{1/2}$, the cone $\mathcal L_W$ becomes the circular cone around $\id$ with $\sin\theta=c/\sqrt D$. Its dual is the circular cone of half-angle $\pi/2-\theta$, that is $\Tr\tilde Z\ge c\,\fro{\tilde Z}$ for $\tilde Z=V^{1/2}ZV^{1/2}$. Since $\Tr[ZX]=\Tr[\tilde ZY]$, this is the stated set.
\end{proof}

\begin{proof}[Proof of \cref{thm:block}]
Because $(\id\otimes Q^{-1/2})(P\otimes Q)(\id\otimes Q^{-1/2})=P\otimes\id$, we have $\Tr[\rho(P\otimes Q)\rho(P'\otimes Q)]=\Tr[\sigma(P\otimes\id)\sigma(P'\otimes\id)]=\langle P,\mathcal M(P')\rangle$, and the Kraus form follows by expanding in blocks. The lower bound follows from $\Tr[\sigma B\sigma B]=\fro{\sigma^{1/2}B\sigma^{1/2}}^2\ge\lambda_{\min}(\sigma)^2\fro B^2$ with $B=P\otimes\id$. The minimum follows from the Cauchy--Schwarz inequality $(\Tr[CP])^2\le\Tr[C\mathcal M^{-1}(C)]\,\langle P,\mathcal M(P)\rangle$ in the inner product defined by $\mathcal M$.
\end{proof}

\begin{proof}[Proof of \cref{thm:descent}]
On the slice $\Tr[CP]=1$ we have $F=\langle P,\mathcal M(P)\rangle$. With $\Delta=\hat P-\hat P^*$, $\Tr[C\Delta]=0$ and $\mathcal M(\hat P^*)\propto C$, so $\langle\Delta,\mathcal M(\hat P^*)\rangle=0$. Expanding $F(\hat P^*+(1-t)\Delta)$ gives the formula.
\end{proof}

\begin{proof}[Proof of \cref{thm:pd}]
If $P$ is Hermitian and singular, $\sigma^{1/2}(P\otimes\id)\sigma^{1/2}$ has rank at most $D-D/d_i$, so $\Tr Y^2\ge(\Tr Y)^2/\operatorname{rank}Y$ gives $F(P)\ge\omega_i$. The sublevel set $\{F<\omega_i\}$ on the slice $\Tr[CP]=1$ is convex, contains no singular matrix, and contains $\hat P\succ0$. Hence all its elements are positive definite, and $\hat P^*$ belongs to it because $F(\hat P^*)\le F(\hat P)$.
\end{proof}

\begin{proof}[Proof of \cref{cor:pd}]
The first statement is $\tau_c<\omega$, which holds since $c^2\le1<D/d_{\max}$. Every free-scaling radius satisfies $c\le1$, because for a unit vector $v$ the operator $\id-c\,vv^\dagger$ lies in the ball and has the eigenvalue $1-c$, which is negative for $c>1$. For the second statement, apply the singular case of the previous proof to each factor: a singular $P_i$ forces $F\ge\omega>\tau_c$. Thus every $P_i$ is invertible. If some $P_i$ were indefinite, then $W$ would have at most $D-D/d_i$ eigenvalues of each sign, and, after fixing the sign so that $\Tr[\rho W]>0$, Sylvester's law of inertia applied to $\rho^{1/2}W\rho^{1/2}$ gives $F\ge1/n_+(W)\ge1/(D-D/d_i)=\omega_i\ge\omega>\tau_c$.
\end{proof}

\begin{proof}[Proof of \cref{thm:conv}]
The sublevel set $\{F\le F^0\}$ intersected with the unit-trace normalization is compact and, by \cref{cor:pd}, does not meet the boundary of the positive-definite cone. It is therefore a compact subset of the interior. We apply Ref.~\cite{ABS13} to the sequence $P^k$ of full sweeps, one cyclic pass over all blocks. Denote this compact set by $K$. On $K$ the eigenvalues of every factor are bounded below by some $\pi>0$, so $\lambda_{\min}(\sigma)\ge\lambda_{\min}(\rho)\pi^{m-1}$ and, by \cref{thm:block}, $\langle P,\mathcal M(P)\rangle\ge\mu\fro P^2$ with $\mu=\lambda_{\min}(\rho)^2\pi^{2(m-1)}\min_iD/d_i>0$ for every block and every point of $K$. For block $i$ of sweep $k$, \cref{thm:descent} with $t=1$ gives $F(\hat P)-F_i^*=\langle\Delta_i,\mathcal M\Delta_i\rangle\ge\mu\fro{\Delta_i}^2$, where $\Delta_i=\hat P^*-\hat P$. The normalized factors are $P_i^k=N(\hat P)$ and $P_i^{k+1}=N(\hat P^*)$ with $N(X)=X/\Tr X$. For $A,B\succ0$ with $\Tr A=a$ and $\Tr B=b$, $\fro{N(A)-N(B)}\le\fro{A-B}/a+\fro B\,\lvert a-b\rvert/(ab)\le(1+\sqrt{d_i})\fro{A-B}/a$, because $\fro B\le b$ and $\lvert a-b\rvert\le\sqrt{d_i}\fro{A-B}$. Here $\Tr\hat P=1/\Tr[CP_i]\ge1/\lambda_{\max}(C)\ge\kappa$ for a constant $\kappa>0$ on $K$, so $N$ is Lipschitz with constant $\ell=\max_i(1+\sqrt{d_i})/\kappa$. Summing over the blocks of a sweep gives the sufficient-decrease inequality $F(P^k)-F(P^{k+1})\ge(\mu/\ell^2)\fro{P^{k+1}-P^k}^2$. For the relative-error condition, let $y^{k,i}=(P_1^{k+1},\dots,P_i^{k+1},P_{i+1}^k,\dots,P_m^k)$ be the point after the $i$th block update of sweep $k$. Block $i$ is minimized exactly over $P_i\succ0$, and $F$ is invariant under rescaling each $P_i$, so the partial gradient $\nabla_iF(y^{k,i})$ vanishes. All $y^{k,i}$ lie in the sublevel set, and $F$ is $C^2$ on a compact neighborhood of it, so $\nabla F$ has a Lipschitz constant $L$ there. Hence $\lVert\nabla_iF(P^{k+1})\rVert=\lVert\nabla_iF(P^{k+1})-\nabla_iF(y^{k,i})\rVert\le L\fro{P^{k+1}-P^k}$ for every $i$, and $\lVert\nabla F(P^{k+1})\rVert\le\sqrt mL\fro{P^{k+1}-P^k}$. Finally, $F$ is real analytic on $\mathcal M=\{(P_1,\dots,P_m):P_i\succ0,\ \Tr P_i=1\}$, an open subset of a product of affine spaces; here and above, gradients are taken in its trace-zero tangent space. Let $\bar P$ be a cluster point of the iterates. It lies in the compact sublevel set and hence in $\mathcal M$, and by the {\L}ojasiewicz gradient inequality for real-analytic functions $F$ satisfies the Kurdyka--{\L}ojasiewicz inequality on a neighborhood of $\bar P$. The argument of Ref.~\cite{ABS13} uses this inequality only near a cluster point, so no extension of $F$ beyond $\mathcal M$ is needed; with the sufficient-decrease and relative-error conditions above it yields finite length and convergence of the whole sequence to $\bar P$, which is stationary because $\nabla F(P^{k+1})\to0$.
\end{proof}

\begin{proof}[Proof of \cref{thm:stat}]
Let $X(t)=e^{tK_i}Xe^{tK_i^\dagger}$ with $K_i$ acting on factor $i$ and $\phi(t)=\log\Tr X(t)^2-2\log\Tr X(t)$. Then $\phi'(0)=4\operatorname{Re}\Tr[K_iX^2]/\Tr X^2-4\operatorname{Re}\Tr[K_iX]/\Tr X$. This vanishes for all $K_i$ if and only if the stated marginal identity holds. Substituting $X=\id+E$ gives the second form.
\end{proof}

\begin{proof}[Proof of \cref{thm:fnf}]
For $E=\sum_lt_l\sigma_l\otimes\sigma_l$ we have $\Tr_{\bar i}E=0$ and $\Tr_{\bar i}E^2\propto\id$, so \cref{thm:stat} holds. Along $K=\sum_l(a_l\sigma_l\otimes\id+b_l\id\otimes\sigma_l)$ a direct expansion gives
\begin{multline*}
\phi''(0)=\sum_l\Big[(a_l^2+b_l^2)\Big(\frac{16(1+t_l^2)}{1+s_2}-8\Big)\\
+a_lb_lt_l\Big(\frac{64}{1+s_2}-16\Big)\Big].
\end{multline*}
The quadratic form decouples into $2\times2$ blocks $\alpha_l(a_l^2+b_l^2)+2\beta_la_lb_l$, which are positive definite if and only if $\alpha_l>|\beta_l|$ and indefinite if $\alpha_l<|\beta_l|$. This is the stated condition.
\end{proof}

\begin{proof}[Proof of \cref{thm:axial}]
By the local unitary $\sigma_x\otimes\id$ we may assume $t>0$. Because $X_t$ is diagonal, replacing $W$ by its diagonal part (still a positive-definite product) leaves $\Tr[X_tW]$ unchanged and does not increase $\Tr[X_tWX_tW]$. Let $a,b,e,d$ be the diagonal entries of $X_tW$ for $00,01,10,11$. The product structure imposes $ad=\kappa be$ with $\kappa=((1+t)/(1-t))^2$. With $A=a+d$, $B=b+e$ and $g=be$, we get $F=(A^2+B^2-2(\kappa+1)g)/(A+B)^2$, with $g\le\min\{A^2/(4\kappa),B^2/4\}$. The branch $g=B^2/4$ gives the FNF value $(1+t^2)/4$. On the branch $g=A^2/(4\kappa)$, set $B=1$ and $v=(\kappa-1)/(2\kappa)$; then $F=(vA^2+1)/(1+A)^2$ is minimized at $A=1/v$ with value $v/(1+v)$. This point is feasible, $A^2\le\kappa$, exactly when $t\ge\sqrt2-1$. Otherwise the minimum on this branch lies at $A^2=\kappa$ and equals the FNF value. Substituting $\kappa$ gives $2t/(1+4t+t^2)$. On the second branch $b\ne e$, so $(b,e)$ and $(e,b)$ give two distinct minimizers. Finally $6t<1+4t+t^2$ is equivalent to $(1-t)^2>0$.
\end{proof}

\begin{theorem}[Local optimality for general systems]\label{thm:localopt}
Let $X=\id+E$ be stationary with $F\le2/D$ and $\varepsilon=\fro E$, and define
\begin{equation*}
\zeta^2=\frac1D\max_{a\in\Delta_m}\Big[\sum_ia_i^2\frac{(d_i-2)^2}{d_i-1}+4\sum_{i<j}a_ia_j\Big],
\end{equation*}
where $\Delta_m$ is the probability simplex. If $D-\varepsilon^2>(3D-\varepsilon^2)\varepsilon\zeta$, the stationary point is a strict local minimum modulo local unitaries and scaling.
\end{theorem}

\begin{proof}
For a traceless local Hermitian direction $K$ with $\kappa^2=\Tr K^2$ and $u=\Tr[EK^2]$, the second derivative at a stationary point is
\begin{multline*}
\phi''=\frac{8\kappa^2(D-\varepsilon^2)+8u(3D-\varepsilon^2)}{D(D+\varepsilon^2)}\\
+\frac{4\Tr[(EK+KE)^2]}{D+\varepsilon^2}-\frac{8(\Tr EK)^2}{D^2}.
\end{multline*}
By Cauchy--Schwarz, $(\Tr EK)^2\le\frac D4\Tr[(EK+KE)^2]$, so the last two terms have a non-negative sum when $\varepsilon^2\le D$. Moreover $|u|\le\varepsilon\fro{(K^2)_0}$, where $(\cdot)_0$ is the traceless part. To bound this, write $K=\sum_ik_i\otimes\id_{\bar i}$ with $k_i$ traceless Hermitian on $\C^{d_i}$ and $t_i=\Tr k_i^2$. Cross terms are traceless, so $\kappa^2=\sum_iDt_i/d_i$, and $a_i=Dt_i/(d_i\kappa^2)$ defines a point of $\Delta_m$. Further, $(K^2)_0=\sum_i(k_i^2)_0\otimes\id_{\bar i}+2\sum_{i<j}k_i\otimes k_j\otimes\id_{\overline{ij}}$, and these terms are orthogonal in the Hilbert--Schmidt inner product, because any two of them differ on a factor where one carries a traceless operator and the other the identity. Hence $\fro{(K^2)_0}^2=\sum_i\frac D{d_i}\fro{(k_i^2)_0}^2+4\sum_{i<j}\frac D{d_id_j}t_it_j$. For a traceless Hermitian $k$ on $\C^d$ with eigenvalues $\lambda_l$ and $t=\Tr k^2$, $\fro{(k^2)_0}^2=\sum_l\lambda_l^4-t^2/d$, and the bound $d\sum_l\lambda_l^4\le\frac{d^2-3d+3}{d-1}t^2$ on the standardized fourth moment of $d$ numbers with zero mean~\cite{Dalen87} gives $\fro{(k^2)_0}^2\le\frac{(d-2)^2}{d(d-1)}t^2$. Substituting $t_i=a_id_i\kappa^2/D$ yields $\fro{(K^2)_0}^2\le\frac{\kappa^4}D\big[\sum_ia_i^2\frac{(d_i-2)^2}{d_i-1}+4\sum_{i<j}a_ia_j\big]\le\zeta^2\kappa^4$. Therefore $\phi''\ge8\kappa^2[(D-\varepsilon^2)-(3D-\varepsilon^2)\varepsilon\zeta]/[D(D+\varepsilon^2)]>0$ for every nonzero traceless local Hermitian direction.
\end{proof}

\begin{proof}[Proof of \cref{thm:complete}(ii)]
Let $\mathcal C=\operatorname{cone}\bigcup_W\mathcal L_W\subset\SEP$. For a pure product vector $\pi=\bigotimes_ia_i$, the centers $W_\delta^{-1}=\bigotimes_i(\proj{a_i}+\delta\id)$ have axes converging to $\proj\pi$ as $\delta\to0$. Hence $\overline{\mathcal C}=\SEP$. A convex set and its closure have the same interior in finite dimension, so $\operatorname{int}\SEP\subset\mathcal C$. The number of terms follows from Carath\'eodory's theorem in the real space $\Herm(D)$ of dimension $D^2$.
\end{proof}

\begin{proof}[Proof of \cref{thm:witness}]
Let $V_\delta\to\proj\pi$ be positive-definite products. Then $g(V_\delta)\to\operatorname{sgn}\bra\pi Z\ket\pi$, and $g\ge c>0$ forces $\bra\pi Z\ket\pi\ge0$. Hence $Z$ is block positive and $\Tr[Z\sigma]\ge0$ for all separable $\sigma$. Conversely, $\mathcal L_W\subset\SEP$ implies $\SEP^*\subset\mathcal L_W^*$.
\end{proof}

\begin{proof}[Proof of \cref{prop:slocc}]
The operator $(A^{-\dagger}WA^{-1})^{1/2}AXA^\dagger(A^{-\dagger}WA^{-1})^{1/2}$ is unitarily equivalent to $W^{1/2}XW^{1/2}$, and $\Tr[A^{-\dagger}WA^{-1}AXA^\dagger]=\Tr[WX]$. Product vectors are mapped to product vectors by $A$, and $\Tr[A^{-\dagger}ZA^{-1}AXA^\dagger]=\Tr[ZX]$.
\end{proof}

\begin{proof}[Proof of \cref{thm:bisep}]
For a cut $S|\bar S$ the bipartite radius $c=1$ applies to any local dimensions~\cite{GB02}, so every cut-filtered cone lies in the cut-separable cone and hence in the biseparable cone. The extreme rays of the biseparable cone are pure states that are product across some cut. The closure, Carath\'eodory, pricing-limit and Frank--Wolfe arguments above therefore carry over verbatim, with product states replaced by cut-product states and $W=\id$ used as the absorbing center.
\end{proof}

\section{Exact verification protocol}\label{app:exact}

A certificate consists of filter factors $P_i^{(k)}$ for each piece, product factors $a^{(j)}_1,\dots,a^{(j)}_{m_j}$ and weights $\alpha_j\ge0$ for each atom, the pieces $X_k$ for $k\ge1$, and the partition attached to each object. The verifier works in $\mathbb Q[i]$:
\begin{enumerate}[leftmargin=*,itemsep=1pt]
\item convert $\rho$, all factors, pieces and weights to rationals equal to their binary64 values;
\item build each atom as $\alpha_j\,vv^\dagger$ with $v=\Pi_j^{\mathsf T}\bigotimes_la_l^{(j)}$, where $\Pi_j$ is the permutation attached to its partition;
\item set $X_0=\rho-\sum_{k\ge1}X_k-\sum_j\alpha_jv_jv_j^\dagger$;
\item check every $P_i^{(k)}\succ0$ by exact Hermitian Gaussian elimination;
\item form $W_k=\Pi_k^{\mathsf T}\big(\bigotimes_iP_i^{(k)}\big)\Pi_k$ and check $\Tr[X_kW_k]>0$ and $\Tr[X_kW_kX_kW_k](D-c_k^2)\le(\Tr[X_kW_k])^2$ with a rational $c_k^2$ no larger than the radius of the partition: $1$ for two parties, $4/5$ for three qubits from Ref.~\cite{GB05}, or $16/19$, $32/53$ and $64/155$ for three to five qubits from Ref.~\cite{Hil06}.
\end{enumerate}
Each step is exact, so a passed check proves that the binary64 state is separable (or biseparable). The certified margin of \cref{sec:multi} extends the conclusion to all states within that Frobenius distance; the margins of the thermal certificates are listed in \cref{tab:grid} as floating-point estimates. The rigorous margins of \cref{app:fp} bound the largest eigenvalue of each filter factor by its trace and are therefore conservative, for the interval cut certificates by up to a factor of about four; they are the ones the proofs use.

\section{Exactly verified lower bounds}\label{app:lower}

The lower bounds for cuts and for biseparability are also checked in exact arithmetic. For PPT we take the eigenvector $v$ of $\rho^{\Gamma_S}$ with the smallest eigenvalue, convert its entries to rationals equal to their binary64 values and evaluate $v^{\mathsf T}\rho^{\Gamma_S}v$ exactly; a negative value proves that $\rho$ is entangled across the cut $S$. For biseparability we use the dual of the PPT mixer~\cite{JMG11}: a fully decomposable witness $\mathcal W=P_M+Q_M^{\Gamma_M}$ with $P_M,Q_M\succeq0$ for every bipartition $M$ satisfies $\Tr[\mathcal W\sigma]\ge0$ on every biseparable $\sigma$, because each component of $\sigma$ is separable, and hence PPT, across its bipartition. We solve the dual program with real symmetric variables and $\Tr \mathcal W=1$, replace $Q_M$ by $Q_M+\eta\id$ and $\mathcal W$ by $\mathcal W+10\eta\id$, convert to rationals, and check exactly that every $Q_M$ and every $P_M=\mathcal W-Q_M^{\Gamma_M}$ is positive definite and that $\Tr[\mathcal W\rho]<0$. We start from the numerical threshold and lower the temperature in steps $10^{-7},10^{-6},\dots$ until the check passes; the first passing temperature is the lower bound we report. For all thresholds in \cref{sec:thermal} the check passed within $10^{-4}$ of the numerical threshold.

\section{Exactly verified symmetric-extension witnesses}\label{app:dps}

Let $\rho$ act on $m$ qubits and fix a party $j$. Let $\Pi$ be the projector onto the symmetric subspace of qubit $j$ and a copy $j'$, tensored with the identity on the other qubits, and let $\Gamma_S$ denote the partial transpose on a subset $S$ of the $m+1$ qubits.

\begin{lemma}\label{lem:dps}
Let $\mathcal W$ be Hermitian on $m$ qubits and $Q_S\succeq0$ for a family of subsets $S$. If $\Pi\big(\mathcal W\otimes\id_{j'}-\sum_SQ_S^{\Gamma_S}\big)\Pi\succeq0$, then $\Tr[\mathcal W\sigma]\ge0$ for every fully separable $\sigma$.
\end{lemma}

\begin{proof}
Write $\sigma=\sum_ip_i\bigotimes_l\proj{\psi_l^{(i)}}$ and let $\tilde\sigma$ be the same sum with $\proj{\psi_j^{(i)}}$ replaced by $\proj{\psi_j^{(i)}}^{\otimes2}$ on $jj'$. Then $\Tr_{j'}\tilde\sigma=\sigma$, $\tilde\sigma=\Pi\tilde\sigma\Pi\succeq0$ and $\tilde\sigma^{\Gamma_S}\succeq0$ for every $S$. Hence $\Tr[\mathcal W\sigma]=\Tr[\Pi(\mathcal W\otimes\id)\Pi\tilde\sigma]\ge\sum_S\Tr[Q_S^{\Gamma_S}\tilde\sigma]=\sum_S\Tr[Q_S\tilde\sigma^{\Gamma_S}]\ge0$.
\end{proof}

A state with $\Tr[\mathcal W\rho]<0$ is therefore not fully separable. This is the dual of the level-two DPS test~\cite{DPS04,DPS05} with partial transposes on all subsets. We obtain $\mathcal W$ and $Q_S$ from the dual semidefinite program, minimizing $\Tr[\mathcal W\rho]$ subject to $\Tr \mathcal W=1$, for each choice of the extended party, and keep the best one. The verifier then works in $\mathbb Q[i]$:
\begin{enumerate}[leftmargin=*,itemsep=1pt]
\item replace $Q_S$ by $Q_S+\eta\id$ and $\mathcal W$ by $\mathcal W+8N\eta\id$, where $N$ is the number of subsets, and convert all entries to rationals equal to their binary64 values;
\item check every $Q_S\succ0$ by exact Hermitian Gaussian elimination;
\item form $M=\mathcal W\otimes\id_{j'}-\sum_SQ_S^{\Gamma_S}$ exactly and check $V^{\mathsf T}MV\succ0$, where the integer matrix $V$ has as columns the indicator vectors of the Hamming-weight classes of $jj'$, tensored with the standard basis of the other qubits, so that its range is the range of $\Pi$;
\item evaluate $\Tr[\mathcal W\rho]$ exactly and check that it is negative.
\end{enumerate}
Since the identity is invariant under partial transposition, the shift of each $Q_S$ lowers $M$ by $N\eta\,\Pi$, so in exact arithmetic any shift of $\mathcal W$ by at least $N\eta\id$ compensates it; the larger factors used here, $8N\eta$, $4N\eta$ for the symmetry-reduced witnesses and $10\eta$ for the PPT mixer of \cref{app:lower}, where each $P_M$ loses $\eta$, leave room for the rounding of the numerical solution, and the resulting increase of $\Tr[\mathcal W\rho]$ is included in the exact evaluation of step 4. We use the smallest power of ten $\eta\ge10^{-13}$ for which all checks pass; every deposited witness records its $\eta$, which lies between $10^{-10}$ and $10^{-8}$ for all deposited symmetry-reduced witnesses. For the icosahedral face we partially transpose on all seven subsets of the four qubits up to complements, and all checks passed at every temperature listed in \cref{sec:thermal}.

\paragraph{Higher levels and symmetry reduction.} \Cref{lem:dps} and its proof hold verbatim for $k-1$ copies $j'_1,\dots,j'_{k-1}$ of qubit $j$, with $\Pi$ the projector onto the symmetric subspace of $j,j'_1,\dots,j'_{k-1}$ and $\proj{\psi_j^{(i)}}^{\otimes k}$ in place of $\proj{\psi_j^{(i)}}^{\otimes2}$. This is the dual of level $k$ of the DPS hierarchy. For $k\ge3$ we reduce the dual program by symmetry without changing its optimal value. Our Gibbs states are real and commute with the parity $Z^{\otimes m}$. First, replacing $\mathcal W$ and every $Q_S$ by its real part preserves feasibility and $\Tr[\mathcal W\rho]$, because partial transposition commutes with complex conjugation. Second, averaging over conjugation by $Z^{\otimes(m+k-1)}$, which commutes with $\Pi$ and with every partial transpose, makes each $Q_S$ block diagonal in the two parity sectors. Third, $\Pi P=\Pi$ for every permutation $P$ of the $k$ copies of $j$, and $Q^{\Gamma_S}=Q^{\Gamma_{\bar S}}$ for real symmetric $Q$. Averaging over these permutations therefore shows that the terms of all subsets in one orbit under copy permutations and complementation can be merged into a single term $\Pi Q^{\Gamma_S}\Pi$. We keep one subset per orbit: $5$, $7$ and $9$ subsets for $m=3$ at $k=2,3,4$, each with two real parity blocks of size $2^{m+k-2}$. A solution of the reduced program is a feasible point of the full dual, with $Q_S=0$ on the subsets not kept, so \cref{lem:dps} applies to it directly. The verifier is the one above, except that the entries of $\mathcal W$ and $Q_S$ are rounded to multiples of $2^{-40}$, the parity blocks of $Q_S+\eta\id$ are checked separately, $\mathcal W$ is shifted by $4N\eta\id$ with $N$ the number of subsets kept, and the columns of $V$ are the indicator vectors of the $k+1$ Hamming-weight classes of the copies, tensored with the standard basis of the other qubits. As a check, at $k=2$ the reduced and the full program give optimal values that agree to within $3\times10^{-8}$ for a triangle of the tetrahedral cluster inside its window and for two four-spin states of \cref{sec:four}.

\paragraph{Filtered witnesses.} \FiltText

\section{From the binary64 state to the Gibbs state}\label{app:fp}

The exact checks concern the reduced state $\tilde\rho$ computed in binary64 arithmetic. To transfer the conclusions to the reduced state $\rho$ of the exact Gibbs state we bound $\lVert\rho-\tilde\rho\rVert_1$.

\begin{lemma}\label{lem:gibbs}
For Hermitian $A,B$ and $\beta>0$, the Gibbs states $\rho_A=e^{-\beta A}/\Tr e^{-\beta A}$ and $\rho_B$ satisfy $\lVert\rho_A-\rho_B\rVert_1\le\beta\lVert A-B\rVert_{\rm op}$, and the same bound holds for all their reduced states.
\end{lemma}

\begin{proof}
$S(\rho_A\Vert\rho_B)+S(\rho_B\Vert\rho_A)=\beta\Tr[(\rho_A-\rho_B)(B-A)]\le\beta\lVert\rho_A-\rho_B\rVert_1\lVert A-B\rVert_{\rm op}$, and by Pinsker's inequality the left-hand side is at least $\lVert\rho_A-\rho_B\rVert_1^2$. Partial traces do not increase the trace norm.
\end{proof}

Let $\tilde V$ and $\tilde\Lambda$ be the computed eigenvectors and eigenvalues of $H$, $R=H\tilde V-\tilde V\tilde\Lambda$ and $\eta=\lVert\tilde V^{\mathsf T}\tilde V-\id\rVert_{\rm op}<1$. With the polar decomposition $\tilde V=QP$, the Hamiltonian $H'=Q\tilde\Lambda Q^{\mathsf T}$ satisfies $HQ-Q\tilde\Lambda=RP^{-1}+Q[P-\id,\tilde\Lambda]P^{-1}$, hence $\lVert H-H'\rVert_{\rm op}\le(\lVert R\rVert_{\rm op}+2\eta\lVert\tilde\Lambda\rVert_{\rm op})/(1-\eta)$. The state assembled from $\tilde V$ with Gibbs weights differs from the Gibbs state of $H'$ by $Q(P\Gamma P-\Gamma)Q^{\mathsf T}$, with $\Gamma$ the diagonal matrix of Gibbs weights, whose trace norm is at most $\eta(2+\eta)$. By \cref{lem:gibbs},
\begin{equation*}
\lVert\rho-\tilde\rho\rVert_1\le\frac{\lVert R\rVert_{\rm op}+2\eta\lVert\tilde\Lambda\rVert_{\rm op}}{T(1-\eta)}+\eta(2+\eta)+\epsilon_{\rm asm},
\end{equation*}
where $\epsilon_{\rm asm}$ is the rounding error of the final assembly and partial trace. For the icosahedral molecule at $h=3$ we find $\lVert R\rVert_F=\ErrResplain$ and $\lVert\tilde V^{\mathsf T}\tilde V-\id\rVert_F=\ErrOrthplain$, which bound the operator norms, so the first two terms are at most \ErrDelta\ at every temperature we report, all of which satisfy $T\ge\ErrDeltaTminplain$; for the octahedral states the bound is smaller. An independent computation of $\rho$ by Pad\'e matrix exponentiation of $-H/T$ agrees with $\tilde\rho$ to within \ErrExpm\ in Frobenius norm, which indicates that $\epsilon_{\rm asm}$ is of the same order. These distances lie below the rigorous margins, computed in exact arithmetic, of all \ErrMarginAllN\ deposited certificates for the icosahedral face, which range from \ErrMarginAll, for the cut certificate at $T=\ErrMarginAllT$ next to the PPT threshold, to \ErrMarginAllMax; the smallest ratio of margin to distance, computed from the unrounded values, is \ErrMarginRatio. Since a margin is a radius in Frobenius norm and $\lVert E\rVert_F\le\lVert E\rVert_1$, a trace-norm distance below it is covered. For a witness, $\lvert\Tr[\mathcal W(\rho-\tilde\rho)]\rvert\le\lVert\mathcal W\rVert_{\rm op}\lVert\rho-\tilde\rho\rVert_1$ with $\lVert\mathcal W\rVert_{\rm op}\le\ErrWopplain$ for the witnesses closest to the thresholds, against $\lvert\Tr[\mathcal W\tilde\rho]\rvert\ge\ErrWitplain$. Every conclusion therefore carries over to the exact Gibbs state, provided the norms above, which were evaluated in binary64 arithmetic, are accurate. For the headline statements about the icosahedral face at $h=3$ we removed this proviso. We split $\tilde V$ column by column into slices of at most $20$ significant bits, so that every product of slices, $\tilde V_a^{\mathsf T}\tilde V_b$ and $H\tilde V_a$, is computed without rounding~\cite{Ozaki12}, and we accumulated the slices with error-free transformations. This gives the verified bounds $\lVert\tilde V^{\mathsf T}\tilde V-\id\rVert_F\le\RigOrthplain$ and $\lVert R\rVert_F\le\RigResplain$, including the remainders of the splitting. The partial trace was recomputed in the same way and compared entry by entry with $\tilde\rho$, and the rounding of the Gibbs weights was bounded explicitly, so that $\epsilon_{\rm asm}\le\RigAsmplain$. The temperatures are the decimal numbers quoted, except the window center, which is the binary64 number $2.3854223577720455$ stored with the certificates. The computation uses the binary64 value of each decimal temperature; this changes $1/T$ by a relative amount of at most $2^{-53}$ and hence, by \cref{lem:gibbs}, the state by at most $2^{-53}\lVert H\rVert_{\rm op}/T<2\times10^{-15}$ in trace norm, with $\lVert H\rVert_{\rm op}=41.29$, which is included below. Altogether $\lVert\rho-\tilde\rho\rVert_1\le\RigDeltaplain$ is proven at $T=\RigTCut$, the center of the window, which we added for this purpose, at $T=\RigTWit$, $\IcoLowplain$ and $\RigTFull$. At the same temperatures we computed robust margins in exact arithmetic: with $Y=W^{1/2}XW^{1/2}$ the residual piece of a certificate, $\kappa=c/\sqrt{D(D-c^2)}$ and $\lVert W\rVert_{\rm op}$ bounded by the product of the largest eigenvalues of the filter factors, every $E$ with $\fro{E}\le(\kappa\Tr Y-\fro{Y-\Tr Y\,\id/D})/[\lVert W\rVert_{\rm op}(1+\sqrt D\kappa)]$ leaves $X+E$ inside its ball. These margins are $\RigMarginFullplain$ for the full-separability certificate at $T=\RigTFull$, the first certificate of the chain of \cref{app:interval} (\texttt{full\_all\_gb/full\_T0x1.34a57a786c227p+1.json}), which uses $c^2=4/5$, and at least $\RigMarginCutplain$ for the three cut certificates at the window center $T=\RigTCut$; the witnesses at $T=\RigTWit$ and $T=\RigTCut$ satisfy $\lvert\Tr[\mathcal W\tilde\rho]\rvert\ge\RigWitplain$ with $\fro{\mathcal W}\le\RigWFplain$. At $T=\IcoLowplain$ the filtered level-two witness of \cref{app:dps} satisfies the same comparison with a margin of more than \IcoLowMargin. Hence, for the exact Gibbs state of the icosahedral molecule, the face is fully separable at $T=\RigTFull$, not fully separable at $T=\RigTWit$ and at $T=\IcoLowplain$, and separable across every cut but not fully separable at $T=\RigTCut$, with all rounding errors accounted for. The other temperatures of \cref{sec:thermal} refer to the computed state.

\emph{Catalog and supplementary certificates.} For all \MarginN\ deposited catalog and supplementary certificates and witnesses we computed rigorous margins in exact arithmetic: at least \MarginCatCert\ for the catalog certificates and \MarginExtraCert\ for the supplementary ones, and, for the witnesses, $\lvert\Tr[\mathcal W\tilde\rho]\rvert/\fro{\mathcal W}\ge\MarginCatWitplain$. For the transfer we used a cheaper verified bound. For any order of summation, a floating-point product satisfies $\lvert\mathrm{fl}(AB)-AB\rvert\le\gamma_n\lvert A\rvert\lvert B\rvert$ entrywise, with $\gamma_n=nu/(1-nu)$, $u=2^{-53}$ and $n$ the inner dimension~\cite{Hig02}. We apply it to $H\tilde V$ with $n$ the largest number of nonzero entries in a row of $H$, and to $\tilde V^{\mathsf T}\tilde V$ in row blocks of $64$, whose partial sums we accumulate without error by error-free transformations; the rounding of the decimal couplings into $H$ is bounded by $\gamma_8$ times the largest absolute row sum. With the assembly bound of \cref{lem:gibbs} computed exactly as above, this gives transfer bounds of at most \TransferMaxDelta\ for \TransferRows\ certificates and witnesses, at least \TransferMinRatio\ times smaller than their margins. It covers \TransferN\ of the \TransferTot\ catalog window centers and the supplementary four-spin, modulated-Heisenberg, perturbed and narrow windows; it does not cover the 16-site torus, which we diagonalize in symmetry sectors, the 12-site kagome cluster with anisotropy, whose Hamiltonian is complex, and the single tetrahedron points, which the interval proof of \cref{sec:heis} supersedes.

\section{Verification on a temperature interval}\label{app:interval}

Pointwise certificates become statements for every temperature in an interval through convexity.

\begin{lemma}\label{lem:chord}
Let $\rho(\beta)$ be a reduced state of the Gibbs state $e^{-\beta H}/\Tr e^{-\beta H}$ of a finite system, let $\beta_a<\beta_b$, $\Delta=\beta_b-\beta_a$, and $\lambda=(\beta_b-\beta)/\Delta$ for $\beta\in[\beta_a,\beta_b]$. Then
\begin{multline*}
\lVert\rho(\beta)-\lambda\rho(\beta_a)-(1-\lambda)\rho(\beta_b)\rVert_1\\
\le\frac{\Delta^2}4\,e^{\Delta(E_{\max}-E_{\min})}\,\mathrm{Var}_{\beta_a}(H),
\end{multline*}
where $E_{\max}$ and $E_{\min}$ are the extreme eigenvalues of $H$ and $\mathrm{Var}_{\beta_a}(H)$ is the energy variance at $\beta_a$.
\end{lemma}

\begin{proof}
For the full Gibbs state $\varrho(\beta)$, $\varrho''=\varrho[(H-\langle H\rangle_\beta)^2-\mathrm{Var}_\beta(H)]$, so $\lVert\varrho''\rVert_1\le2\mathrm{Var}_\beta(H)$, and partial traces do not increase the trace norm. The linear interpolation error of a twice differentiable curve is $-\int_{\beta_a}^{\beta_b}G(\beta,s)\rho''(s)\,ds$ with $G\ge0$ and $\int G\,ds=(\beta-\beta_a)(\beta_b-\beta)/2\le\Delta^2/8$, so the left-hand side is at most $\frac{\Delta^2}4\sup_{s}\mathrm{Var}_s(H)$. With the energies shifted so that $E_{\min}=0$, the Gibbs weights satisfy $p_i(s)\le e^{(s-\beta_a)E_{\max}}p_i(\beta_a)$ for $s\ge\beta_a$, hence $\mathrm{Var}_s(H)\le\sum_ip_i(s)(E_i-\langle H\rangle_{\beta_a})^2\le e^{\Delta E_{\max}}\mathrm{Var}_{\beta_a}(H)$.
\end{proof}

Here $\beta_a$ is the smaller inverse temperature, that is, the higher temperature. The proof gives the sharper bound $\frac{\Delta^2}4\sup_{s\in[\beta_a,\beta_b]}\mathrm{Var}_s(H)$, and applying its last step on $n$ equal subintervals bounds the supremum by $e^{\Delta(E_{\max}-E_{\min})/n}\max_{0\le k<n}\mathrm{Var}_{\beta_a+k\Delta/n}(H)$; the deposited verification scripts use this form.

Let $\mathcal C$ be convex, and suppose that $\rho(\beta_k)+E\in\mathcal C$ for $k=a,b$ and every Hermitian $E$ with $\lVert E\rVert_1\le\epsilon$. If the right-hand side of \cref{lem:chord} is at most $\epsilon$, then $\rho(\beta)=\lambda[\rho(\beta_a)+d]+(1-\lambda)[\rho(\beta_b)+d]\in\mathcal C$ for every $\beta\in[\beta_a,\beta_b]$, where $d$ is the interpolation error. We apply this to the states separable across a cut and to the half-space $\{\sigma:\Tr[\mathcal W\sigma]<0\}$ of a fixed witness $\mathcal W$. For a certificate of the binary64 state $\tilde\rho(\beta_k)$ with robust Frobenius margin $m_k$ (\cref{app:fp}), which also covers every perturbation of trace norm at most $m_k$ because $\fro E\le\lVert E\rVert_1$, and a transfer bound $\lVert\rho(\beta_k)-\tilde\rho(\beta_k)\rVert_1\le\delta_k$, the condition reads $\delta_k+\Delta^2e^{\Delta(E_{\max}-E_{\min})}\mathrm{Var}_{\beta_a}(H)/4\le m_k$ for $k=a,b$; for a witness it reads $\Tr[\mathcal W\tilde\rho(\beta_k)]+\lVert\mathcal W\rVert_{\rm op}[\delta_k+\Delta^2e^{\Delta(E_{\max}-E_{\min})}\mathrm{Var}_{\beta_a}(H)/4]<0$ for $k=a,b$.

For the icosahedral face at $h=3$ we computed separability certificates for the cut $0|12$ at \IntN\ temperatures from \IntTloplain\ to \IntThiplain, chosen adaptively, verified each in exact arithmetic and computed its robust margin in exact arithmetic; the margins lie between \IntMarginMin\ and \IntMarginMax. At each of these temperatures the bound of \cref{app:fp} gives $\delta_k\le\IntDeltaplain$. The energy variance lies between \IntVarMin\ and \IntVarMax\ at these temperatures; including the factor $e^{\Delta(E_{\max}-E_{\min})}$ of \cref{lem:chord}, the bound used on every pair is at most \IntVar, with $E_{\max}-E_{\min}\le\IntRplain$. The deposited script evaluates the variance, the spectral range and the whole left-hand side of the condition in interval arithmetic, with the exact eigenvalues of $H$ enclosed by Weyl's inequality in intervals of half-width $\lVert H-H'\rVert_{\rm op}\le\IntDHplain$ around the computed ones. On every pair of consecutive temperatures the left-hand side of the condition, which is never larger than \IntNeed, lies below the smaller of the two margins. The condition is tightest on the segment $[2.363636748173769,2.365226647337765]$: there the left-hand side is $5.369407954685002\times10^{-7}$ and the smaller of the two end margins is $5.441508071739190\times10^{-7}$, so the test passes with the ratio $0.986750$, the largest over any pair of consecutive temperatures. Recomputing the transfer bounds instead of reading them from the log gives $\delta_k$ between $2.233\times10^{-11}$ and $2.272\times10^{-11}$, the range of the logged values and below the $\IntDeltaplain$ used above, so every segment test and the closing line \texttt{interval [2.3615, 2.4101]: PASS} of the deposited log \texttt{verify\_interval\_transfer\_iv.log} rest on recomputed numbers. The same pairs are covered by \IntWN\ level-two DPS witnesses verified in exact arithmetic, each evaluated exactly at both ends of the pairs it covers. Finally, a rotation of the icosahedron permutes the three spins of the face cyclically and commutes with $H$, so the exact reduced state is invariant under this permutation and separability across $0|12$ implies separability across $1|20$ and $2|01$. Hence, for every $T\in[\IntTloplain,\IntThiplain]$ the exact Gibbs state of the face is separable across every bipartition and not fully separable. The proven interval is narrower than the window indicated by the pointwise results, $[\IcoCutCertplain,\IcoLowplain]$, because close to the PPT threshold the margins of the cut certificates shrink, and close to the upper edge the witness values become too small to absorb the chord bound, so that ever denser certificates would be needed. The certificates, witnesses and a script that rechecks every inequality are deposited with the data.

The same argument proves full separability for every temperature above a threshold. At $\beta=0$ the state is $\id/8$, and every Hermitian $E$ with $\fro E\le\FullAllRadiusplain$ leaves $8(\id/8+E)$ in the separable ball of radius $\sqrt{4/5}$ around the identity~\cite{GB05}, so the maximally mixed state is a certificate with this margin and no transfer error. All certificates of this chain use only this published three-qubit radius; a second deposited chain of \FullAllHildN\ certificates with the radius $\sqrt{16/19}$ of Ref.~\cite{Hil06} gives the same conclusion. For the icosahedral face we computed full-separability certificates at \FullAllN\ temperatures from \FullAllT\ to \FullAllTlast, with the tolerance of the master problem chosen so that each margin covers the next step; the rigorous margins lie between \FullAllMarginMin\ and \FullAllMarginMax, and the transfer bounds are at most \FullAllDelta. Here we bound the variance on each pair of consecutive temperatures by its maximum over $n$ equally spaced inverse temperatures, enlarged by the factor of \cref{lem:chord} for one subinterval, with $n$ chosen per pair; the deposited script evaluates these bounds and the condition in interval arithmetic, as above. Every pair, including the last certificate and $\beta=0$, satisfies the condition, so the face is fully separable for every $T\ge\FullAllTplain$.

For the three-spin XY ring of \cref{sec:xy} the spectrum $\{-2,0,4\}$ is integer and the spectral projectors are rational, so the transfer bound follows from interval arithmetic with these projectors, and the witness tests are evaluated in exact rational arithmetic. \XyN\ cut certificates and \XyWit\ cover $[\XyLoplain,\XyHiplain]$, and \XyFN\ full-separability certificates from \XyF\ to \XyFTmax, joined to $\beta=0$, cover every $T\ge\XyFplain$.

\section{All-to-all clusters: proofs for every $N$}\label{app:allN}

\emph{Proof of \cref{prop:ptexp}.} Write $r_K(J)=(-1)^{2s}\{\begin{smallmatrix}j_A&j_B&J\\j_A&j_B&K\end{smallmatrix}\}$ and $X_J=J(J+1)$. The Schulten--Gordon recurrence of the $6j$ symbol in the entry $K$, divided by $2K(K+1)(2K+1)$, reads $X_Jr_K(J)=\sum_{K'}M_{KK'}r_{K'}(J)$, with $M$ of Eq.~\eqref{eq:Mjac}; at $K=0$, $r_1(0)=-r_0(0)$ gives $M_{00}=s(s+2)/2$. Thus $r(J)$ is an eigenvector of $M$ with eigenvalue $X_J$, and for $w_J=(2J+1)e^{-\beta X_J/2}/Z$, $\lambda=\sum_Jw_Jr(J)=e^{-\beta M/2}\sum_J(2J+1)r(J)/Z$. The last sum is $(2j_A+1)(2j_B+1)$ times the spectrum of the partial transpose of the maximally mixed state, which is $\mathbf 1$; this is Eq.~\eqref{eq:ptexp}. (i) For $\beta'<\beta$, $\lambda(\beta')=[Z(\beta)/Z(\beta')]e^{(\beta-\beta')M/2}\lambda(\beta)$. The off-diagonal entries of $M$ are positive, so $M+a\id$ is non-negative and irreducible for large $a$ and $e^{\tau M}$ has positive entries for $\tau>0$; a non-negative, non-zero $\lambda(\beta)$ is mapped to a positive vector.

For (ii) and (iii) we use a second representation. On the sector $K=s$ the partial transpose leaves the product $|j_A,j_A\rangle|j_B,-j_B\rangle$ invariant, so $r_s(J)=q_J/(2J+1)$ with $q_J$ of Eq.~\eqref{eq:ptbind}. Solving the recurrence downwards from $K=s$ gives $r_{s-n}(J)=r_s(J)p_n(X_J)$, where $p_0=1$, $p_{-1}=0$ and $M_{K,K-1}p_{n+1}(X)=(X-M_{KK})p_n(X)-M_{K,K+1}p_{n-1}(X)$ with $K=s-n$. By the orthogonality of the $6j$ symbols the polynomials $p_n$, $0\le n\le2j_A$, are orthogonal with respect to $\nu_J\propto q_J^2/(2J+1)$, and $\lambda_{s-n}\propto\langle F_\beta,p_n\rangle_\nu$ with a positive factor independent of $n$, where $F_\beta(J)=f_0(J)e^{-\beta X_J/2}$ and $f_0(J)=(s-J)!(s+J+1)!$. Let $\mathbb J$ be the matrix of multiplication by $X$ in the basis $p_n$, $\mathbb J_{nn}=M_{s-n,s-n}$ and $\mathbb J_{n\pm1,n}=M_{s-n,s-n\mp1}$; its entries are non-negative and its diagonal increases with $n$. The coefficients of a function $G$ on the lattice $\{X_J\}$ in this basis are $G(\mathbb J)e_0$, so the dimer is PPT if and only if $F_\beta(\mathbb J)e_0\ge0$ entrywise.

With $S=s+\frac32$ and $v=X+\frac14=(J+\frac12)^2$, the Weierstrass product of $\Gamma$ gives
\begin{equation*}
f_0=\Gamma(S)^2\prod_{k\ge0}\Bigl(1-\frac v{(S+k)^2}\Bigr)^{-1}=\Gamma(S)^2\,\mathbb E\bigl[e^{v\eta}\bigr],
\end{equation*}
where $\eta=\sum_kE_k$ with independent exponential variables $E_k$ of rates $(S+k)^2>v$. (ii) Then $\langle F_\beta,p_n\rangle_\nu\propto\mathbb E_\eta[H_n(\eta-\beta/2)]$ with $H_n(t)=\sum_J\nu_Jp_n(X_J)e^{tv_J}$. By orthogonality, $H_n$ and its first $n-1$ derivatives vanish at $t=0$. The coefficients $\nu_Jp_n(X_J)$ change sign at most $n$ times along increasing $v_J$, so by Descartes' rule of signs for exponential sums $H_n$ has no other real zero, and $H_n(t)=t^nA_n(t)$ with $A_n>0$, since for $t\to\infty$ the term $J=s$ dominates and $p_n(X_s)>0$, $X_s$ lying above the zeros of $p_n$. For even $n$ the integrand is non-negative and not identically zero. (iii) The function $\Lambda=\ln f_0$ has derivatives $\Lambda^{(j)}(X)=(j-1)!\sum_k[(S+k)^2-v]^{-j}>0$, and the lattice lies inside the disk of convergence of its Taylor series about $c=\mathbb J_{00}$. With $A=\mathbb J-c$, which is entrywise non-negative, $F_\beta(\mathbb J)\propto e^{Q}$ with $Q=\Lambda(\mathbb J)-\beta\mathbb J/2$ and $\Lambda(\mathbb J)=\Lambda(c)+\sum_{j\ge1}\Lambda^{(j)}(c)A^j/j!$. If $Q$ has non-negative off-diagonal entries, $e^Q$ is entrywise non-negative. The entries of $\Lambda(\mathbb J)$ are non-negative, and the path that stays at $n+1$ for $j-1$ steps gives $(A^j)_{n,n+1}\ge A_{n,n+1}A_{11}^{j-1}$, and likewise for $(n+1,n)$, so
\begin{equation*}
\begin{aligned}
\frac{[\Lambda(\mathbb J)]_{n,n\pm1}}{\mathbb J_{n,n\pm1}}&\ge\sum_{j\ge1}\frac{\Lambda^{(j)}(c)}{j!}A_{11}^{j-1}\\
&=\frac{\Lambda(M_{s-1,s-1})-\Lambda(M_{ss})}{M_{s-1,s-1}-M_{ss}},
\end{aligned}
\end{equation*}
since $c+A_{11}=M_{s-1,s-1}$. For $\beta/2$ below this slope, that is, $T\ge T_{\rm sec}$, $Q$ has non-negative off-diagonal entries.

\emph{Proof of \cref{prop:pptN}.} For $T<T_*(N)$ the balanced cut is NPT by \cref{prop:dimer}. $\Lambda$ depends on $s$ only and is convex, and $M_{ss}=s/2+d^2(2s+1)/(2s)$ and $M_{s-1,s-1}=(3s+d^2)/2+d^2(s+1)^2/[2s(s-1)]$ increase with $d^2$, so the slope in Eq.~\eqref{eq:tsec} increases with $d$ and $T_{\rm sec}(j_A,j_B)\le T_{\rm sec}$ at $d=0$, where the end points are $s/2$ and $3s/2$. With $r_k=(s+1+k)(s+2+k)$,
\begin{equation*}
\Lambda\Bigl(\frac{3s}2\Bigr)-\Lambda\Bigl(\frac s2\Bigr)=\sum_{k\ge0}\sum_{m\ge1}\frac{(3s/2)^m-(s/2)^m}{m\,r_k^m},
\end{equation*}
with positive terms. Keeping $m\le3$, the sums $\sum_kr_k^{-m}$ telescope to $1/x$, $2\psi'(x)-1/x^2-2/x$ and $6/x+3/x^2+1/x^3-6\psi'(x)$, $x=s+1$, and the enveloping asymptotic series of the trigamma function $\psi'$ bounds them from below; this gives a slope larger than $1/[2U(s)]$, that is, $T_{\rm sec}\le U(s)$ for every block with $j_A+j_B=s$. Sturm sequences show that the numerator of $U'$ and the denominator of $U$ have no root for $x\ge3/2$ and are positive there, so $U$ increases. Every block of a cut of $H_N$ has $j_A+j_B\le N/2$, blocks with $j_A=0$ are products, and by \cref{prop:ptexp}(iii) all others are PPT for $T\ge U(N/2)$.

For $N\le\KnPPTexactNmax$ it suffices, by \cref{prop:ptexp}(i), that the $T_*(N)$ increase with $N$ and that for each $s$ every block with $j_A+j_B=s$ is PPT at $T_*(2s)$: a block of size $s$ occurs only for $N\ge2s$. The deposited script \texttt{reduce.py} encloses $T_*(2s)$ by bisection of the binding equation in ball arithmetic~\cite{Arb17}, evaluates Eq.~\eqref{eq:ptexp}, and shows that every channel of the largest block other than $\lambda_{s-1}$ is positive on the enclosure, that every other block of size $s$ is positive definite at its lower end, and that the enclosures increase with $N$; \KnPPTexactBlocks\ blocks are checked.

For $\KnPPTsharpNmin\le N\le\KnPPTsharpNmax$ a second argument uses only sums over $J$ at a few temperatures. Let $\nu_J\propto q_J^2/(2J+1)$, and for $0\le\alpha\le1$ let $\theta_b(\alpha)$ be the root of $\mathbb E_\pi[X]=c$ for $\pi\propto\nu f_0^\alpha e^{-\theta X}$, so that $\theta_b(0)=0$ and $\theta_b(1)=\beta_*/2$. The coefficient vector $w(\alpha)=\gamma(f_0^\alpha e^{-\theta_b(\alpha)X})$ solves $w'=[\Lambda(\mathbb J)-\theta_b'(\alpha)\mathbb J]w$ with $w(0)=e_0$ and $w_1\equiv0$. The path bound used for (iii), with $A_{m+1,m+1}\ge A_{22}$, gives $[\Lambda(\mathbb J)]_{m,m\pm1}\ge\sigma_2\mathbb J_{m,m\pm1}$ for $m\ge1$, where $\sigma_2$ is the slope of $\Lambda$ between $M_{ss}$ and $M_{s-2,s-2}$. If $\theta_b'\le\sigma_2$ on $(0,1]$, the components $w_n$, $n\ge2$, are driven by non-negative couplings and stay non-negative, so the dimer is PPT at $T_*$ and, by (i), exactly for $T\ge T_*$. Now $\theta_b'=\mathrm{Cov}_\pi(\Lambda,X)/\mathrm{Var}_\pi(X)=\int\Lambda'(t)K(t)\,dt/\mathrm{Var}_\pi(X)$ with $K(t)=\mathbb E_\pi[(X-c)\mathbf 1_{X>t}]\ge0$, and Taylor's theorem for $\Lambda'$, whose derivatives are positive and increasing, gives
\begin{equation*}
\theta_b'\le\Lambda'(c)+\Lambda''(c)\frac{\mu_3}{2\mu_2}+\frac{\mathbb E_\pi[\Lambda'''(\max(X,c))(X-c)^4]}{6\mu_2},
\end{equation*}
with the central moments $\mu_k$ of $\pi$, whereas $\sigma_2\ge\Lambda'(c)+\Lambda''(c)A/2+\Lambda'''(c)A^2/6$ with $A=M_{s-2,s-2}-c$. Every $\pi$ on the path has the form $(2J+1)e^{-r(X-c)-aD(X)}$ with $a=2-\alpha\in[1,2]$, $D(X)=\Lambda(X)-\Lambda(c)-\Lambda'(c)(X-c)\ge0$ and $r$ fixed by the mean. Replacing $e^{-aD}$ by $1$ or by $e^{-2D}$, according to the sign of the term, bounds the moments and confines $r$ to an interval, uniformly in $\alpha$.

A block of size $s$ with $d>d_0$, where $d_0\in\{0,\frac12\}$ belongs to the largest block, has the distribution $\mu_\beta$ of the largest block conditioned on $J\ge d$, so $T_*(s,d)<T_*(s,d_0)$ if $\sum_{J<d}p_J(c_d-X_J)>c_d-c_{d_0}$ at $T_*(s,d_0)$, with $p_J=\mu_\beta(J)$ and $c_d$ the constant $c$ of the block. For $d(d-1)\le c_{d_0}$ the left side increases with $\beta$ between $1/U(s)$ and $\beta_*$, because $\mathbb E[X]\ge X_J$ there for $J<d$, so it suffices to check the inequality at $T=U(s)$. Finally, with $T_A=U(s)-\frac1{20}$, $\mathbb E[X]<c_{d_0}$ at $T_A$ shows $T_*(N)>T_A$; the blocks of size $s$ with $d\ge d_1$, the first $d$ with $d(d-1)>c_{d_0}$, are PPT from $T_{\rm sec}(s,d)\le T_{\rm sec}(s,d_1)\le T_A$, and blocks of size $s'<s$ from $T_{\rm sec}\le U(s')\le U(s-\frac12)\le T_A$. The deposited script \texttt{sharp.py} checks these inequalities in ball arithmetic for every $N$ in this range; the bound on $\theta_b'$ holds with a relative margin of at least $\KnSharpBmin$, which approaches $\frac12$ for large $N$.

For $N>\KnPPTsharpNmax$, $s=N/2>2000$, the same structure is proved with fewer blocks and with bounds that hold for all such $s$ at once. With $u=J+\frac12$, $v=u^2$ and $\kappa=\zeta_1+\beta/2$, where $\zeta_m=\sum_{k\ge0}(s+\frac32+k)^{-2m}$, the weights of the largest block are $2u\,e^{-\kappa v-\rho(v)}$ with $\rho(v)=\sum_{m\ge2}\zeta_mv^m/m$, from the product formula. Truncating $e^{-\rho}$ to polynomials in $v$ with one-sided remainders, the Euler--Maclaurin formula on the lattice of $u$, with explicit remainders, reduces every sum to rational functions of $t=1/s$ and of the $\zeta_m$, which the Euler--Maclaurin formula gives with explicit remainders as well; terms with $v>(s+\frac32)^2/2$ are below $t^{10}$. In exact rational arithmetic on Taylor models in $t$, valid for $0<t\le1/2000$, the script \texttt{prove\_large\_N.py} then shows: (A) $\mathbb E[X]<c_{d_0}$ at $T_A=U(s)-\frac2{5s}$, so $T_*(N)>T_A$; (H) the hazard inequality $p_{d_0}(s-d_0)^2>(2d_0+1)(2s+1)\,\mu_\beta(J>d_0)$ at $T=U(s)$, which increases with $\beta$ and gives $T_*(s,d_0+1)<T_*(s,d_0)$ through the conditioned distributions; (D) $T_{\rm sec}(s,d_0+2)<T_A$; (E) $U(s-\frac12)<T_A$; and (B) for the blocks $d=d_0,d_0+1$ the path bound in the form $\mathbb E_\pi[\Lambda''(\max(X,c))(X-c)_+^3]\le\Lambda''(c)A\,\mathrm{Var}_\pi(X)$, which implies $\theta_b'\le\sigma_2$, using $(X-c)_+^3\le(X-c)^3+m(X-c)^2$ with $m$ the distance from $c$ to the lowest point of the block and a confinement of $r$ by the mean. The leading coefficients of these inequalities agree with direct evaluation of the sums (\texttt{sanity.py}).

\emph{Proof of \cref{prop:winN}.} With $u=S+\frac12$ and $R=N/2+\frac32$, the Gibbs weight of total spin $S$ is $x_S\propto u^2\prod_k[1-u^2/(R+k)^2]e^{-u^2/(2T)}$, by the same product formula. Each factor $(1-y)e^y$ decreases on $[0,1)$, so the ratio of $x_S$ to $u^2e^{-\kappa u^2}$, $\kappa=1/(2T)+\psi'(R)$, decreases with $u$, and $\mathbb E_x[u^2]$ is at most the mean of $u^2$ under $u^2e^{-\kappa u^2}$ on the same lattice. At $T=U(N/2)\le N/4+1$, a bound that Sturm sequences prove, $\kappa\ge4/(N+4)$. Comparing the lattice sums with the Gaussian integrals, with explicit bounds on the derivatives of $u^2e^{-u^2}$ and $u^4e^{-u^2}$, gives $\langle\mathbf S^2\rangle=\mathbb E_x[u^2]-\frac14\le\frac38(N+4)(1+az)/(1-cz)-\frac14$ with $z=2/\sqrt N$, $a=32e^{-2}/(3\sqrt\pi)$ and $c=4e^{-1}/\sqrt\pi$, which is below $N/2$ for $N\ge\KnWinExactN$. For $3\le N\le\KnWinExactN$ the exact sums in ball arithmetic give $\langle\mathbf S^2\rangle<N/2$ at $T=U(N/2)$ (\texttt{ssi\_window.py}). Since $\langle\mathbf S^2\rangle$ increases with $T$, $T_{\rm SSI}(N)>U(N/2)$; the statement then follows from \cref{prop:pptN} and the spin-squeezing inequality.

\section{All-to-all clusters: large-$N$ asymptotics and windows up to $N=\KnMomNmax$}\label{app:largeN}

Both edges of Eq.~\eqref{eq:largeN} are averages of $y^2$, $y=J+\frac12$ or $y=S+\frac12$, over distributions of the same form. For the dimer of two spins $j$, \cref{prop:dimer} sets $\mathbb E_T[J(J+1)]=j$ with weights $q_Je^{-J(J+1)/(2T)}$, $q_J\propto(2J+1)/[(2j-J)!(2j+J+1)!]$. With $z=2j+\frac32$, $(2j-J)!(2j+J+1)!=\Gamma(z-y)\Gamma(z+y)$, and the Taylor expansion of $\ln\Gamma$ about $z$ gives
\begin{equation*}
q_Je^{-J(J+1)/(2T)}\propto y\exp\Bigl[-by^2-\frac{y^4}{6z^3}+O\Bigl(\frac{y^4}{z^4},\frac{y^6}{z^5}\Bigr)\Bigr],
\end{equation*}
with $b=\psi'(z)+1/(2T)$ and $\psi'$ the trigamma function. The relevant $y$ are of order $\sqrt j$. Summing over $y\in\{\frac12,\frac32,\dots\}$ with the Euler--Maclaurin formula, $\sum ye^{-by^2}=1/(2b)+1/24+O(b)$ and $\sum y^3e^{-by^2}=1/(2b^2)+O(1)$, so without the quartic term $\mathbb E[y^2]=1/b-1/12+O(b)$. The quartic term shifts the average by $-\mathrm{Cov}(y^2,y^4)/(6z^3)$ to leading order; $y^2$ is then exponentially distributed with rate $b$, so the shift is $-\frac23(zb)^{-3}=-\frac1{12}+O(1/j)$, since $zb=2+O(1/j)$. Hence $\mathbb E_T[J(J+1)]=\mathbb E[y^2]-\frac14=1/b-\frac5{12}+O(1/j)$, and setting it equal to $j$ gives $b=1/(j+\frac5{12})+O(j^{-3})$. With $\psi'(z)=1/z+1/(2z^2)+O(z^{-3})$, $1/(2T_*)=1/(2j)-1/(6j^2)+O(j^{-3})$, that is, $T_*(j,j)=j+\frac13+O(1/j)$; an error $\epsilon$ in the average moves $T_*$ by about $2\epsilon$, so the neglected terms contribute $O(1/j)$.

For the upper edge, the weight of total spin $S$ of $N$ spins in the Gibbs state is $x_S\propto(2S+1)^2N!/[(N/2-S)!(N/2+S+1)!]\,e^{-S(S+1)/(2T)}$. With $z=(N+3)/2$ the same expansion gives $x_S\propto y^2\exp[-by^2-y^4/(6z^3)+\dots]$, $b=\psi'(z)+1/(2T)$, where $y$ runs over the integers or the half-integers. Either way, by Poisson summation $\sum y^2e^{-by^2}$ and $\sum y^4e^{-by^2}$ equal half the corresponding Gaussian integrals up to exponentially small terms, so without the quartic term $\mathbb E[y^2]=3/(2b)$. Now $y^2$ is gamma distributed with shape $3/2$, $\mathrm{Cov}(y^2,y^4)=15/(2b^3)$, and $zb=\frac32+O(1/N)$, so the quartic term shifts the average by $-\frac54(zb)^{-3}=-\frac{10}{27}$. Setting $\langle\mathbf S^2\rangle=\mathbb E[y^2]-\frac14=N/2$ gives $b=3/(N+\frac{67}{54})+O(N^{-3})$ and $1/(2T_{\rm SSI})=1/N+5/(18N^2)+O(N^{-3})$, that is, $T_{\rm SSI}=N/2-\frac5{36}+O(1/N)$.

Carried to higher order, with the midpoint Euler--Maclaurin formula and the terms $\psi^{(2k-1)}(z)y^{2k}$ of all orders, the same expansion gives, for a block with $j_A+j_B=s$ and $d=j_B-j_A$ fixed,
\begin{equation*}
T_*=\frac s2+\frac13+\frac1s\Bigl(\frac7{120}-\frac{d^2}6\Bigr)+\frac1{s^2}\Bigl(\frac{373}{30240}-\frac{4d^2}{45}\Bigr)+O(s^{-3}),
\end{equation*}
which yields $a_N$ in Eq.~\eqref{eq:largeN} with $s=N/2$ and $d=0$ or $\frac12$ (\texttt{asym2.py}). At $s=2000$ the exact values deviate from the two terms in $1/s$ by amounts proportional to $s^{-3}$. Within a cut, blocks of the same size with larger $d$ thus have lower $T_*$, and each decrease of $s$ by $\frac12$ lowers $T_*$ by about $\frac14$, so the largest block of a balanced cut sets the PPT edge, as \cref{prop:pptN} proves for $N\le\KnPPTedgeNmax$.

\begin{figure}[t]
\centering
\includegraphics[width=\columnwidth]{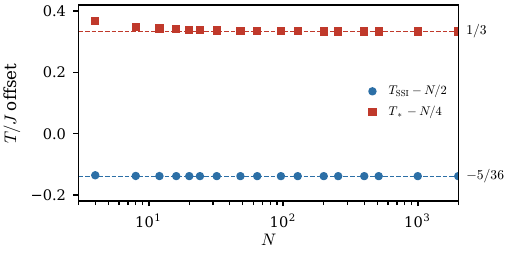}
\caption{\label{fig:knasym}Offsets of $T_{\rm SSI}(N)$ and of the PPT threshold $T_*(N/4,N/4)$ of the balanced cut from their leading terms, for $N$ divisible by four, computed from the exact sums; dashed: the limits $-5/36$ and $1/3$ of Eq.~\eqref{eq:largeN}.}
\end{figure}

The deposited script \texttt{kn\_largeN.py} evaluates both edges from the exact sums, without expansion, for $N\le\KnLargeNmax$; the differences $T_{\rm SSI}-N/2+\frac5{36}$ and $T_*-N/4-\frac13$ decrease in proportion to $1/N$, to $5\times10^{-7}$ and $6\times10^{-5}$ at $N=\KnLargeNmax$ (\cref{fig:knasym}).

\Cref{tab:knall} lists the windows of \cref{prop:allN} for $\KnMomNmin\le N\le\KnMomNmax$.

\begin{table}[t]
\caption{\label{tab:knall}Windows of the all-to-all Heisenberg clusters $H_N$ for $10\le N\le40$ (\cref{prop:allN}), $J=1$; smaller $N$ are in \cref{tab:kn}. $T_*$: PPT threshold of the largest block of a balanced cut, below which that cut is NPT (\cref{prop:dimer}). $T_{\rm ent}$: entangled across a balanced cut for every $T\le T_{\rm ent}$, by exactly verified symmetric-extension certificates (\cref{prop:pptentbig}); --: none computed. $T_{\rm cut}$: separable across every cut for every $T\ge T_{\rm cut}$, computer-assisted with product-state certificates for the largest block of a balanced cut, which sets $T_{\rm cut}$, and for the blocks whose coherent-pair edge lies above it, and with coherent-pair mixtures (\cref{lem:coh}) for the other blocks (\cref{prop:allN,prop:pptentbig}). $T_{\rm SSI}$: not fully separable for every $T<T_{\rm SSI}$, and fully separable for every $T\ge T_{\rm SSI}$ if $N\le\KnFaceNmax$ (\cref{prop:full}). $T_{\rm m}$: the value of $T_{\rm cut}$ obtained from coherent-pair mixtures alone (\cref{lem:coh}). Last column: lower and upper bounds, in $\%$, on the relative width of the window $[T_-,T_{\rm SSI})$, where $T_-$ is the separability temperature of the cuts, from $T_{\rm cut}$ and from $T_{\rm ent}$ or, where none is given, from $T_*$. $T_*$, $T_{\rm ent}$ and $T_{\rm SSI}$ are rounded down, $T_{\rm cut}$ and $T_{\rm m}$ up.}
\footnotesize
\setlength{\tabcolsep}{1.4pt}
\begin{ruledtabular}
\begin{tabular}{rcccccc}
$N$ & $T_*$ & $T_{\rm ent}$ & $T_{\rm cut}$ & $T_{\rm SSI}$ & $T_{\rm m}$ & width \\
\hline
10 & 2.845539 & 2.849301 & 2.849884 & 4.861526 & 3.2837 & $70.58$--$70.63$ \\
11 & 3.085972 & 3.087447 & 3.087637 & 5.361458 & 3.5091 & $73.64$--$73.66$ \\
12 & 3.343424 & 3.347807 & 3.347887 & 5.861407 & 3.8847 & $75.07$--$75.09$ \\
13 & 3.585625 & 3.587143 & 3.587332 & 6.361367 & 4.1149 & $77.32$--$77.34$ \\
14 & 3.841934 & 3.844866 & 3.845526 & 6.861336 & 4.5161 & $78.42$--$78.46$ \\
15 & 4.085355 & 4.086783 & 4.087003 & 7.361310 & 4.7503 & $80.11$--$80.13$ \\
16 & 4.340828 & 4.343467 & 4.344120 & 7.861289 & 5.1262 & $80.96$--$81.00$ \\
17 & 4.585141 & 4.586569 & 4.586758 & 8.361272 & 5.3635 & $82.29$--$82.30$ \\
18 & 4.839974 & 4.842539 & 4.843067 & 8.861257 & 5.7582 & $82.96$--$82.99$ \\
19 & 5.084966 & 5.086354 & 5.086536 & 9.361244 & 5.9981 & $84.03$--$84.05$ \\
20 & 5.339295 & 5.341776 & 5.342230 & 9.861234 & 6.3734 & $84.59$--$84.61$ \\
21 & 5.584822 & -- & 5.586342 & 10.361224 & 6.6154 & $85.47$--$85.53$ \\
22 & 5.838742 & 5.841084 & 5.841545 & 10.861216 & 7.0055 & $85.93$--$85.95$ \\
23 & 6.084701 & -- & 6.086174 & 11.361209 & 7.2495 & $86.67$--$86.72$ \\
24 & 6.338283 & 6.340495 & 6.340968 & 11.861202 & 7.6240 & $87.05$--$87.08$ \\
25 & 6.584598 & -- & 6.586028 & 12.361197 & 7.8695 & $87.68$--$87.73$ \\
26 & 6.837895 & 6.839982 & 6.840387 & 12.861192 & 8.2561 & $88.01$--$88.03$ \\
27 & 7.084509 & -- & 7.085897 & 13.361187 & 8.5030 & $88.56$--$88.60$ \\
28 & 7.337564 & 7.339531 & 7.339889 & 13.861183 & 8.8766 & $88.84$--$88.86$ \\
29 & 7.584432 & -- & 7.585779 & 14.361179 & 9.1247 & $89.31$--$89.36$ \\
30 & 7.837278 & 7.839134 & 7.839433 & 14.861176 & 9.5086 & $89.56$--$89.58$ \\
31 & 8.084364 & -- & 8.085676 & 15.361173 & 9.7578 & $89.98$--$90.02$ \\
32 & 8.337028 & -- & 8.339077 & 15.861170 & 10.1306 & $90.20$--$90.25$ \\
33 & 8.584305 & -- & 8.585584 & 16.361167 & 10.3807 & $90.56$--$90.60$ \\
34 & 8.836808 & -- & 8.838779 & 16.861165 & 10.7624 & $90.76$--$90.81$ \\
35 & 9.084251 & -- & 9.085498 & 17.361163 & 11.0134 & $91.08$--$91.12$ \\
36 & 9.336613 & -- & 9.338489 & 17.861160 & 11.3854 & $91.26$--$91.31$ \\
37 & 9.584203 & -- & 9.585421 & 18.361159 & 11.6372 & $91.55$--$91.58$ \\
38 & 9.836438 & -- & 9.838235 & 18.861157 & 12.0170 & $91.71$--$91.75$ \\
39 & 10.084160 & -- & 10.085353 & 19.361155 & 12.2695 & $91.97$--$92.00$ \\
40 & 10.336281 & -- & 10.338018 & 19.861153 & 12.6408 & $92.11$--$92.15$ \\
\end{tabular}
\end{ruledtabular}
\end{table}

\section{Grid verification}\label{app:grid}

A certificate at the reported threshold does not by itself exclude entangled states at higher temperatures. We therefore repeated the certification on a grid above each threshold, with step $0.01$ over the first interval of length $0.1$ and step $0.05$ beyond, and checked every certificate in exact arithmetic. \Cref{tab:grid} lists the results: \GridExact\ of \GridPoints\ grid certificates passed the exact check, and the smallest floating-point margin, over the certificates at $T_{\rm cert}$ and on the grids, is \GridMinMargin. For full separability of the icosahedral face the grid is superseded by the chain of \cref{app:interval}, which covers every temperature above the threshold; the deposited data contain that chain and the other grid certificates, but not the superseded grid certificates of the face.

\begin{table*}[t]
\centering
\small
\caption{Exact verification of the reported thermal certificates and of certificates on a temperature grid above them (step $0.01$ for the first $0.1$, then $0.05$; where column generation with all atoms lowered a threshold, an additional finer grid up to the previous threshold). Margins are floating-point estimates (\cref{sec:multi}) of the certified Frobenius radius, for the certificate at $T_{\rm cert}$ and as the smallest value on the grid. The grid certificates were computed independently of the one at $T_{\rm cert}$, so a grid that starts at $T_{\rm cert}$ can have a larger minimum margin; \cref{app:fp} gives rigorous margins for the deposited certificates of the icosahedral face, whose full separability above $T_{\rm cert}$ is proven for every temperature in \cref{app:interval}. The grid certificates of the face are superseded by those chains and are not deposited; all other grid certificates are. Full-separability certificates on the grids use $c^2=16/19$ or $32/53$~\cite{Hil06}; status B.}
\label{tab:grid}
\begin{tabular}{lcccccccc}
\toprule
 & $T_{\rm cert}$ & exact & margin & grid & points & exact & min.\ margin \\
\midrule
TFIM, 3 sites, full & 1.3637636 & yes & $1.1\times10^{-9}$ & $[1.3637636,2.00]$ & 19 & 19 & $5.2\times10^{-8}$ \\
TFIM, 3 sites, cut $1|23$ & 1.1634518 & yes & $4.4\times10^{-8}$ & $[1.1634518,1.70]$ & 17 & 17 & $2.3\times10^{-9}$ \\
TFIM, 3 sites, bisep. & 0.7452 & yes & $1.7\times10^{-7}$ & $[0.7452,0.7525]$ & 15 & 15 & $8.9\times10^{-8}$ \\
TFIM, 3 sites, bisep. & 0.7530407 & yes & $2.8\times10^{-9}$ & $[0.7530407,1.20]$ & 16 & 16 & $2.2\times10^{-8}$ \\
icosahedron face, full & 2.4113 & yes & $1.3\times10^{-8}$ & $[2.4113,2.4295]$ & 10 & 10 & $2.5\times10^{-7}$ \\
icosahedron face, full & 2.42984 & yes & $1.3\times10^{-7}$ & $[2.42984,4.00]$ & 39 & 39 & $6.2\times10^{-9}$ \\
icosahedron face, cut & 2.35993 & yes & $2.6\times10^{-10}$ & $[2.35993,3.00]$ & 20 & 20 & $2.6\times10^{-9}$ \\
icosahedron face, bisep. & 1.6635 & yes & $1.3\times10^{-9}$ & $[1.6635,1.6775]$ & 8 & 8 & $1.3\times10^{-9}$ \\
icosahedron face, bisep. & 1.67862 & yes & $1.0\times10^{-9}$ & $[1.67862,2.50]$ & 24 & 24 & $5.7\times10^{-10}$ \\
icosahedron pair & 1.79142 & yes & $3.2\times10^{-7}$ & $[1.79142,2.50]$ & 21 & 21 & $6.7\times10^{-7}$ \\
\bottomrule
\end{tabular}
\end{table*}

\bibliographystyle{apsrev4-2}
\bibliography{refs}

@article{GB02,
  author        = {Gurvits, Leonid and Barnum, Howard},
  title         = {Largest separable balls around the maximally mixed bipartite quantum state},
  journal       = {Phys. Rev. A},
  volume        = {66},
  number        = {6},
  pages         = {062311},
  year          = {2002},
  doi           = {10.1103/PhysRevA.66.062311},
  eprint        = {quant-ph/0204159},
  archivePrefix = {arXiv}
}

@article{GB03,
  author        = {Gurvits, Leonid and Barnum, Howard},
  title         = {Separable balls around the maximally mixed multipartite quantum states},
  journal       = {Phys. Rev. A},
  volume        = {68},
  number        = {4},
  pages         = {042312},
  year          = {2003},
  doi           = {10.1103/PhysRevA.68.042312},
  eprint        = {quant-ph/0302102},
  archivePrefix = {arXiv}
}

@article{GB05,
  author        = {Gurvits, Leonid and Barnum, Howard},
  title         = {Better bound on the exponent of the radius of the multipartite separable ball},
  journal       = {Phys. Rev. A},
  volume        = {72},
  number        = {3},
  pages         = {032322},
  year          = {2005},
  doi           = {10.1103/PhysRevA.72.032322},
  eprint        = {quant-ph/0409095},
  archivePrefix = {arXiv}
}

@article{Hil07,
  author        = {Hildebrand, Roland},
  title         = {Entangled states close to the maximally mixed state},
  journal       = {Phys. Rev. A},
  volume        = {75},
  number        = {6},
  pages         = {062330},
  year          = {2007},
  doi           = {10.1103/PhysRevA.75.062330},
  eprint        = {quant-ph/0702040},
  archivePrefix = {arXiv}
}

@misc{Hil06,
  author        = {Hildebrand, Roland},
  title         = {Separable balls around the maximally mixed state for a 3-qubit system},
  year          = {2006},
  eprint        = {quant-ph/0601201},
  archivePrefix = {arXiv}
}

@article{Wen25,
  author        = {Wen, Robin Y. and Parez, Gilles and Lyu, Liuke and Witczak-Krempa, William and Kempf, Achim},
  title         = {Separable ellipsoids around multipartite states},
  journal       = {Phys. Rev. A},
  volume        = {112},
  number        = {1},
  pages         = {012426},
  year          = {2025},
  doi           = {10.1103/tyhj-1wlq},
  eprint        = {2410.05400},
  archivePrefix = {arXiv},
}

@article{Ball23,
  author        = {Wen, Robin Yunfei and Kempf, Achim},
  title         = {Separable ball around any full-rank multipartite product state},
  journal       = {J. Phys. A: Math. Theor.},
  volume        = {56},
  number        = {33},
  pages         = {335302},
  year          = {2023},
  doi           = {10.1088/1751-8121/ace810},
  eprint        = {2305.05686},
  archivePrefix = {arXiv},
}

@article{Ohst24,
  author        = {Ohst, Ties-Albrecht and Yu, Xiao-Dong and G{\"u}hne, Otfried and Nguyen, H. Chau},
  title         = {Certifying quantum separability with adaptive polytopes},
  journal       = {SciPost Phys.},
  volume        = {16},
  number        = {3},
  pages         = {063},
  year          = {2024},
  doi           = {10.21468/SciPostPhys.16.3.063},
  eprint        = {2210.10054},
  archivePrefix = {arXiv},
}

@article{Pandya20,
  author = {Pandya, Palash and Sakarya, Omer and Wie{\'s}niak, Marcin},
  title = {Hilbert-{S}chmidt distance and entanglement witnessing},
  journal = {Phys. Rev. A},
  volume = {102},
  pages = {012409},
  year = {2020}
}

@article{Shang18,
  author        = {Shang, Jiangwei and G{\"u}hne, Otfried},
  title         = {Convex optimization over classes of multiparticle entanglement},
  journal       = {Phys. Rev. Lett.},
  volume        = {120},
  number        = {5},
  pages         = {050506},
  year          = {2018},
  doi           = {10.1103/PhysRevLett.120.050506},
  eprint        = {1707.02958},
  archivePrefix = {arXiv},
}

@article{Parez24,
  author        = {Parez, Gilles and Witczak-Krempa, William},
  title         = {The fate of entanglement},
  journal       = {SciPost Phys.},
  volume        = {20},
  number        = {1},
  pages         = {002},
  year          = {2026},
  doi           = {10.21468/SciPostPhys.20.1.002},
  eprint        = {2402.06677},
  archivePrefix = {arXiv},
}

@inproceedings{Bakshi24,
  author        = {Bakshi, Ainesh and Liu, Allen and Moitra, Ankur and Tang, Ewin},
  title         = {High-temperature {G}ibbs states are unentangled and efficiently preparable},
  booktitle     = {2024 IEEE 65th Annual Symposium on Foundations of Computer Science (FOCS)},
  publisher     = {IEEE},
  pages         = {1027--1036},
  year          = {2024},
  doi           = {10.1109/FOCS61266.2024.00068},
  eprint        = {2403.16850},
  archivePrefix = {arXiv},
}

@article{VDD03,
  author        = {Verstraete, Frank and Dehaene, Jeroen and De Moor, Bart},
  title         = {Normal forms and entanglement measures for multipartite quantum states},
  journal       = {Phys. Rev. A},
  volume        = {68},
  number        = {1},
  pages         = {012103},
  year          = {2003},
  doi           = {10.1103/PhysRevA.68.012103},
  eprint        = {quant-ph/0105090},
  archivePrefix = {arXiv}
}

@article{VDD01,
  author        = {Verstraete, Frank and Dehaene, Jeroen and De Moor, Bart},
  title         = {Local filtering operations on two qubits},
  journal       = {Phys. Rev. A},
  volume        = {64},
  number        = {1},
  pages         = {010101},
  year          = {2001},
  doi           = {10.1103/PhysRevA.64.010101},
  eprint        = {quant-ph/0011111},
  archivePrefix = {arXiv}
}

@inproceedings{Gur03,
  author        = {Gurvits, Leonid},
  title         = {Classical deterministic complexity of {E}dmonds' problem and quantum entanglement},
  booktitle     = {Proceedings of the Thirty-Fifth Annual ACM Symposium on Theory of Computing (STOC '03)},
  publisher     = {ACM},
  pages         = {10--19},
  year          = {2003},
  doi           = {10.1145/780542.780545},
  eprint        = {quant-ph/0303055},
  archivePrefix = {arXiv}
}

@article{Gha10,
  author        = {Gharibian, Sevag},
  title         = {Strong {NP}-hardness of the quantum separability problem},
  journal       = {Quantum Inf. Comput.},
  volume        = {10},
  number        = {3\&4},
  pages         = {343--360},
  year          = {2010},
  doi           = {10.26421/QIC10.3-4-11},
  eprint        = {0810.4507},
  archivePrefix = {arXiv},
}

@article{DPS04,
  author        = {Doherty, Andrew C. and Parrilo, Pablo A. and Spedalieri, Federico M.},
  title         = {Complete family of separability criteria},
  journal       = {Phys. Rev. A},
  volume        = {69},
  number        = {2},
  pages         = {022308},
  year          = {2004},
  doi           = {10.1103/PhysRevA.69.022308},
  eprint        = {quant-ph/0308032},
  archivePrefix = {arXiv}
}

@article{Peres96,
  author        = {Peres, Asher},
  title         = {Separability criterion for density matrices},
  journal       = {Phys. Rev. Lett.},
  volume        = {77},
  number        = {8},
  pages         = {1413--1415},
  year          = {1996},
  doi           = {10.1103/PhysRevLett.77.1413},
  eprint        = {quant-ph/9604005},
  archivePrefix = {arXiv}
}

@article{Hor96,
  author        = {Horodecki, Micha{\l} and Horodecki, Pawe{\l} and Horodecki, Ryszard},
  title         = {Separability of mixed states: necessary and sufficient conditions},
  journal       = {Phys. Lett. A},
  volume        = {223},
  number        = {1--2},
  pages         = {1--8},
  year          = {1996},
  doi           = {10.1016/S0375-9601(96)00706-2},
  eprint        = {quant-ph/9605038},
  archivePrefix = {arXiv}
}

@article{JMG11,
  author        = {Jungnitsch, Bastian and Moroder, Tobias and G{\"u}hne, Otfried},
  title         = {Taming multiparticle entanglement},
  journal       = {Phys. Rev. Lett.},
  volume        = {106},
  number        = {19},
  pages         = {190502},
  year          = {2011},
  doi           = {10.1103/PhysRevLett.106.190502},
  eprint        = {1010.6049},
  archivePrefix = {arXiv},
}

@inproceedings{Jaggi13,
  author        = {Jaggi, Martin},
  title         = {Revisiting {F}rank-{W}olfe: Projection-free sparse convex optimization},
  booktitle     = {Proceedings of the 30th International Conference on Machine Learning},
  editor        = {Dasgupta, Sanjoy and McAllester, David},
  series        = {Proceedings of Machine Learning Research},
  volume        = {28},
  pages         = {427--435},
  publisher     = {PMLR},
  address       = {Atlanta, Georgia, USA},
  year          = {2013},
  url           = {https://proceedings.mlr.press/v28/jaggi13.html}
}

@article{FW56,
  author        = {Frank, Marguerite and Wolfe, Philip},
  title         = {An algorithm for quadratic programming},
  journal       = {Nav. Res. Logist. Q.},
  volume        = {3},
  number        = {1--2},
  pages         = {95--110},
  year          = {1956},
  doi           = {10.1002/nav.3800030109}
}

@article{ABS13,
  author        = {Attouch, Hedy and Bolte, J{\'e}r{\^o}me and Svaiter, Benar Fux},
  title         = {Convergence of descent methods for semi-algebraic and tame problems: proximal algorithms, forward--backward splitting, and regularized {G}auss--{S}eidel methods},
  journal       = {Math. Program.},
  volume        = {137},
  pages         = {91--129},
  year          = {2013},
  doi           = {10.1007/s10107-011-0484-9}
}

@article{Pfeuty70,
  author        = {Pfeuty, Pierre},
  title         = {The one-dimensional {I}sing model with a transverse field},
  journal       = {Ann. Phys.},
  volume        = {57},
  number        = {1},
  pages         = {79--90},
  year          = {1970},
  doi           = {10.1016/0003-4916(70)90270-8}
}

@article{Qian18,
  author        = {Qian, Lilong},
  title         = {Separability of multipartite quantum states with strong positive partial transpose},
  journal       = {Phys. Rev. A},
  volume        = {98},
  number        = {1},
  pages         = {012307},
  year          = {2018},
  doi           = {10.1103/PhysRevA.98.012307},
  eprint        = {1804.10923},
  archivePrefix = {arXiv},
}

@article{Hor97,
  author        = {Horodecki, Pawe{\l}},
  title         = {Separability criterion and inseparable mixed states with positive partial transposition},
  journal       = {Phys. Lett. A},
  volume        = {232},
  number        = {5},
  pages         = {333--339},
  year          = {1997},
  doi           = {10.1016/S0375-9601(97)00416-7},
  eprint        = {quant-ph/9703004},
  archivePrefix = {arXiv}
}

@article{UPB99,
  author        = {Bennett, Charles H. and DiVincenzo, David P. and Mor, Tal and Shor, Peter W. and Smolin, John A. and Terhal, Barbara M.},
  title         = {Unextendible product bases and bound entanglement},
  journal       = {Phys. Rev. Lett.},
  volume        = {82},
  number        = {26},
  pages         = {5385--5388},
  year          = {1999},
  doi           = {10.1103/PhysRevLett.82.5385},
  eprint        = {quant-ph/9808030},
  archivePrefix = {arXiv}
}

@article{DC00,
  author        = {D{\"u}r, W. and Cirac, J. I.},
  title         = {Classification of multiqubit mixed states: Separability and distillability properties},
  journal       = {Phys. Rev. A},
  volume        = {61},
  number        = {4},
  pages         = {042314},
  year          = {2000},
  doi           = {10.1103/PhysRevA.61.042314},
  eprint        = {quant-ph/9911044},
  archivePrefix = {arXiv}
}

@article{Clarabel,
  author        = {Goulart, Paul J. and Chen, Yuwen},
  title         = {Clarabel: An interior-point solver for conic programs with quadratic objectives},
  journal       = {Math. Program. Comput.},
  year          = {2026},
  doi           = {10.1007/s12532-026-00320-7},
  eprint        = {2405.12762},
  archivePrefix = {arXiv},
}

@article{CVXPY,
  author        = {Diamond, Steven and Boyd, Stephen},
  title         = {{CVXPY}: A {P}ython-embedded modeling language for convex optimization},
  journal       = {J. Mach. Learn. Res.},
  volume        = {17},
  number        = {83},
  pages         = {1--5},
  year          = {2016},
  url           = {https://jmlr.org/papers/v17/15-408.html},
  eprint        = {1603.00943},
  archivePrefix = {arXiv}
}

@article{Toth07,
  author        = {T{\'o}th, G{\'e}za and Knapp, Christian and G{\"u}hne, Otfried and Briegel, Hans J.},
  title         = {Optimal spin squeezing inequalities detect bound entanglement in spin models},
  journal       = {Phys. Rev. Lett.},
  volume        = {99},
  pages         = {250405},
  year          = {2007},
  doi           = {10.1103/PhysRevLett.99.250405},
  eprint        = {quant-ph/0702219},
  archivePrefix = {arXiv}
}

@article{Ferraro08,
  author        = {Ferraro, A. and Cavalcanti, D. and Garc{\'i}a-Saez, A. and Ac{\'i}n, A.},
  title         = {Thermal bound entanglement in macroscopic systems and area law},
  journal       = {Phys. Rev. Lett.},
  volume        = {100},
  pages         = {080502},
  year          = {2008},
  doi           = {10.1103/PhysRevLett.100.080502},
  eprint        = {0804.4867},
  archivePrefix = {arXiv}
}

@article{Cavalcanti10,
  author        = {Cavalcanti, D. and Aolita, L. and Ferraro, A. and Garc{\'i}a-Saez, A. and Ac{\'i}n, A.},
  title         = {Macroscopic bound entanglement in thermal graph states},
  journal       = {New J. Phys.},
  volume        = {12},
  pages         = {025011},
  year          = {2010},
  doi           = {10.1088/1367-2630/12/2/025011},
  eprint        = {0909.5609},
  archivePrefix = {arXiv}
}

@misc{Letter,
  author = {Qian, Lilong and Zhang, Teng},
  title = {Exact edges of thermal entanglement invisible to every bipartition in spin clusters},
  note = {companion preprint},
  year = {2026}
}

@article{Toth09,
  author        = {T{\'o}th, G{\'e}za and Knapp, Christian and G{\"u}hne, Otfried and Briegel, Hans J.},
  title         = {Spin squeezing and entanglement},
  journal       = {Phys. Rev. A},
  volume        = {79},
  pages         = {042334},
  year          = {2009},
  eprint        = {0806.1048},
  archivePrefix = {arXiv}
}

@misc{Bakshi26,
  author        = {Bakshi, Ainesh and Choi, Soonwon and Pilatowsky-Cameo, Sa{\'u}l},
  title         = {Entanglement in quantum spin chains is strictly finite at any temperature},
  year          = {2026},
  eprint        = {2602.13386},
  archivePrefix = {arXiv}
}

@misc{Scalet26,
  author        = {Scalet, Samuel O.},
  title         = {Spatial entanglement sudden death in spin chains at all temperatures},
  year          = {2026},
  eprint        = {2602.20694},
  archivePrefix = {arXiv}
}

@article{Ozaki12,
  author        = {Ozaki, Katsuhisa and Ogita, Takeshi and Oishi, Shin'ichi and Rump, Siegfried M.},
  title         = {Error-free transformations of matrix multiplication by using fast routines of matrix multiplication and its applications},
  journal       = {Numer. Algorithms},
  volume        = {59},
  pages         = {95--118},
  year          = {2012}
}

@article{EW01,
  author = {Eggeling, Tilo and Werner, Reinhard F.},
  title = {Separability properties of tripartite states with {$U\otimes U\otimes U$} symmetry},
  journal = {Phys. Rev. A},
  volume = {63},
  pages = {042111},
  year = {2001}
}

@article{Toth05,
  author = {T\'oth, G\'eza},
  title = {Entanglement witnesses in spin models},
  journal = {Phys. Rev. A},
  volume = {71},
  pages = {010301(R)},
  year = {2005}
}

@article{WVB05,
  author = {Wie\'sniak, Marcin and Vedral, Vlatko and Brukner, {\v{C}}aslav},
  title = {Magnetic susceptibility as a macroscopic entanglement witness},
  journal = {New J. Phys.},
  volume = {7},
  pages = {258},
  year = {2005}
}

@article{Stone07,
  author = {Stone, M. B. and Fernandez-Alonso, F. and Adroja, D. T. and Dalal, N. S. and Villagr\'an, D. and Cotton, F. A. and Nagler, S. E.},
  title = {Excitation spectrum of a model antiferromagnetic spin trimer},
  journal = {Phys. Rev. B},
  volume = {75},
  pages = {214427},
  year = {2007}
}

@article{DDB04,
  author = {Dowling, Mark R. and Doherty, Andrew C. and Bartlett, Stephen D.},
  title = {Energy as an entanglement witness for quantum many-body systems},
  journal = {Phys. Rev. A},
  volume = {70},
  pages = {062113},
  year = {2004}
}

@article{Rigol06,
  author = {Rigol, Marcos and Bryant, Tyler and Singh, Rajiv R. P.},
  title = {Numerical linked-cluster approach to quantum lattice models},
  journal = {Phys. Rev. Lett.},
  volume = {97},
  pages = {187202},
  year = {2006}
}

@article{Rigol07,
  author = {Rigol, Marcos and Bryant, Tyler and Singh, Rajiv R. P.},
  title = {Numerical linked-cluster algorithms. {I}. {S}pin systems on square, triangular, and kagom\'e lattices},
  journal = {Phys. Rev. E},
  volume = {75},
  pages = {061118},
  year = {2007}
}

@article{Depenbrock12,
  author = {Depenbrock, Stefan and McCulloch, Ian P. and Schollw\"ock, Ulrich},
  title = {Nature of the spin-liquid ground state of the {$S=1/2$} {H}eisenberg model on the kagome lattice},
  journal = {Phys. Rev. Lett.},
  volume = {109},
  pages = {067201},
  year = {2012}
}

@article{Gonzalez22,
  author = {Gonzalez, Mat\'ias G. and Bernu, Bernard and Pierre, Laurent and Messio, Laura},
  title = {Ground-state and thermodynamic properties of the spin-$\frac12$ {H}eisenberg model on the anisotropic triangular lattice},
  journal = {SciPost Phys.},
  volume = {12},
  pages = {112},
  year = {2022}
}

@misc{Sabharwal25,
  author = {Sabharwal, Snigdh and Gohlke, Matthias and Skrzypczyk, Paul and Shannon, Nic},
  title = {Characterizing entanglement at finite temperature: how does a ``classical'' paramagnet become a quantum spin liquid?},
  eprint = {2511.15144},
  archivePrefix = {arXiv},
  year = {2025}
}

@article{RigolSingh07,
  author = {Rigol, Marcos and Singh, Rajiv R. P.},
  title = {Magnetic susceptibility of the kagome antiferromagnet {ZnCu$_3$(OH)$_6$Cl$_2$}},
  journal = {Phys. Rev. Lett.},
  volume = {98},
  pages = {207204},
  year = {2007}
}

@article{HB74,
  author = {Hohenberg, P. C. and Brinkman, W. F.},
  title = {Sum rules for the frequency spectrum of linear magnetic chains},
  journal = {Phys. Rev. B},
  volume = {10},
  pages = {128},
  year = {1974}
}

@article{Zorko08,
  author = {Zorko, A. and Nellutla, S. and van Tol, J. and Brunel, L. C. and Bert, F. and Duc, F. and Trombe, J.-C. and de Vries, M. A. and Harrison, A. and Mendels, P.},
  title = {Dzyaloshinsky-{M}oriya anisotropy in the spin-1/2 kagome compound {ZnCu$_3$(OH)$_6$Cl$_2$}},
  journal = {Phys. Rev. Lett.},
  volume = {101},
  pages = {026405},
  year = {2008}
}

@article{Sherman16,
  author = {Sherman, Nicholas E. and Devakul, Trithep and Hastings, Matthew B. and Singh, Rajiv R. P.},
  title = {Nonzero-temperature entanglement negativity of quantum spin models: {A}rea law, linked cluster expansions, and sudden death},
  journal = {Phys. Rev. E},
  volume = {93},
  pages = {022128},
  year = {2016}
}

@article{Fawzi21,
  author = {Fawzi, Hamza},
  title = {The set of separable states has no finite semidefinite representation except in dimension $3\times2$},
  journal = {Commun. Math. Phys.},
  volume = {386},
  pages = {1319},
  year = {2021},
  doi = {10.1007/s00220-021-04163-2}
}

@article{GT09,
  author = {G{\"u}hne, Otfried and T{\'o}th, G{\'e}za},
  title = {Entanglement detection},
  journal = {Phys. Rep.},
  volume = {474},
  pages = {1},
  year = {2009}
}

@article{Amico08,
  author = {Amico, Luigi and Fazio, Rosario and Osterloh, Andreas and Vedral, Vlatko},
  title = {Entanglement in many-body systems},
  journal = {Rev. Mod. Phys.},
  volume = {80},
  pages = {517},
  year = {2008},
  doi = {10.1103/RevModPhys.80.517}
}

@article{Zyc98,
  author = {{\.Z}yczkowski, Karol and Horodecki, Pawe{\l} and Sanpera, Anna and Lewenstein, Maciej},
  title = {Volume of the set of separable states},
  journal = {Phys. Rev. A},
  volume = {58},
  pages = {883},
  year = {1998},
  doi = {10.1103/PhysRevA.58.883}
}

@article{Braun99,
  author = {Braunstein, Samuel L. and Caves, Carlton M. and Jozsa, Richard and Linden, Noah and Popescu, Sandu and Schack, R{\"u}diger},
  title = {Separability of very noisy mixed states and implications for {NMR} quantum computing},
  journal = {Phys. Rev. Lett.},
  volume = {83},
  pages = {1054},
  year = {1999},
  doi = {10.1103/PhysRevLett.83.1054}
}

@article{VT99,
  author = {Vidal, Guifr{\'e} and Tarrach, Rolf},
  title = {Robustness of entanglement},
  journal = {Phys. Rev. A},
  volume = {59},
  pages = {141},
  year = {1999},
  doi = {10.1103/PhysRevA.59.141}
}

@article{LMO06,
  author = {Leinaas, Jon Magne and Myrheim, Jan and Ovrum, Eirik},
  title = {Geometrical aspects of entanglement},
  journal = {Phys. Rev. A},
  volume = {74},
  pages = {012313},
  year = {2006},
  doi = {10.1103/PhysRevA.74.012313}
}

@article{Dahl07,
  author = {Dahl, Geir and Leinaas, Jon Magne and Myrheim, Jan and Ovrum, Eirik},
  title = {A tensor product matrix approximation problem in quantum physics},
  journal = {Linear Algebra Appl.},
  volume = {420},
  pages = {711},
  year = {2007}
}

@article{HB05,
  author = {Hulpke, Florian and Bru{\ss}, Dagmar},
  title = {A two-way algorithm for the entanglement problem},
  journal = {J. Phys. A: Math. Gen.},
  volume = {38},
  pages = {5573},
  year = {2005}
}

@article{NOP09,
  author = {Navascu{\'e}s, Miguel and Owari, Masaki and Plenio, Martin B.},
  title = {Complete criterion for separability detection},
  journal = {Phys. Rev. Lett.},
  volume = {103},
  pages = {160404},
  year = {2009},
  doi = {10.1103/PhysRevLett.103.160404}
}

@article{PP08,
  author = {Peyrl, Helfried and Parrilo, Pablo A.},
  title = {Computing sum of squares decompositions with rational coefficients},
  journal = {Theor. Comput. Sci.},
  volume = {409},
  pages = {269},
  year = {2008}
}

@article{DCT99,
  author = {D{\"u}r, Wolfgang and Cirac, J. Ignacio and Tarrach, Rolf},
  title = {Separability and distillability of multiparticle quantum systems},
  journal = {Phys. Rev. Lett.},
  volume = {83},
  pages = {3562},
  year = {1999},
  doi = {10.1103/PhysRevLett.83.3562}
}

@article{ABLS01,
  author = {Ac{\'i}n, Antonio and Bru{\ss}, Dagmar and Lewenstein, Maciej and Sanpera, Anna},
  title = {Classification of mixed three-qubit states},
  journal = {Phys. Rev. Lett.},
  volume = {87},
  pages = {040401},
  year = {2001},
  doi = {10.1103/PhysRevLett.87.040401}
}

@article{DPS05,
  author = {Doherty, Andrew C. and Parrilo, Pablo A. and Spedalieri, Federico M.},
  title = {Detecting multipartite entanglement},
  journal = {Phys. Rev. A},
  volume = {71},
  pages = {032333},
  year = {2005},
  doi = {10.1103/PhysRevA.71.032333},
  eprint = {quant-ph/0407143},
  archivePrefix = {arXiv}
}

@article{GT06,
  author = {G{\"u}hne, Otfried and T{\'o}th, G{\'e}za},
  title = {Energy and multipartite entanglement in multidimensional and frustrated spin models},
  journal = {Phys. Rev. A},
  volume = {73},
  pages = {052319},
  year = {2006},
  doi = {10.1103/PhysRevA.73.052319}
}

@article{Arnesen01,
  author = {Arnesen, M. C. and Bose, S. and Vedral, V.},
  title = {Natural thermal and magnetic entanglement in the {1D} {Heisenberg} model},
  journal = {Phys. Rev. Lett.},
  volume = {87},
  pages = {017901},
  year = {2001},
  doi = {10.1103/PhysRevLett.87.017901}
}

@article{BVZ06,
  author = {Brukner, {\v{C}}aslav and Vedral, Vlatko and Zeilinger, Anton},
  title = {Crucial role of quantum entanglement in bulk properties of solids},
  journal = {Phys. Rev. A},
  volume = {73},
  pages = {012110},
  year = {2006},
  doi = {10.1103/PhysRevA.73.012110}
}

@article{MW66,
  author = {Mermin, N. D. and Wagner, H.},
  title = {Absence of Ferromagnetism or Antiferromagnetism in One- or Two-Dimensional Isotropic {Heisenberg} Models},
  journal = {Phys. Rev. Lett.},
  volume = {17},
  pages = {1133},
  year = {1966},
  doi = {10.1103/PhysRevLett.17.1133}
}

@article{Dalen87,
  author = {Dal\'en, J.},
  title = {Algebraic bounds on standardized sample moments},
  journal = {Stat. Probab. Lett.},
  volume = {5},
  pages = {329},
  year = {1987}
}

@article{Patane07,
  author = {Patan\`e, D. and Fazio, R. and Amico, L.},
  title = {Bound entanglement in the {XY} model},
  journal = {New J. Phys.},
  volume = {9},
  pages = {322},
  year = {2007}
}

@article{Sch03,
  author = {Schliemann, J.},
  title = {Entanglement in {SU}(2)-invariant quantum spin systems},
  journal = {Phys. Rev. A},
  volume = {68},
  pages = {012309},
  year = {2003}
}

@article{Sch05,
  author = {Schliemann, J.},
  title = {Entanglement in {SU}(2)-invariant quantum systems: The positive partial transpose criterion and others},
  journal = {Phys. Rev. A},
  volume = {72},
  pages = {012307},
  year = {2005}
}

@article{WZ02,
  author  = {Wang, Xiaoguang and Zanardi, Paolo},
  title   = {Quantum entanglement and {Bell} inequalities in {Heisenberg} spin chains},
  journal = {Phys. Lett. A},
  volume  = {301},
  pages   = {1},
  year    = {2002},
  doi     = {10.1016/S0375-9601(02)00885-X}
}

@article{Kam12,
  author  = {Kampermann, Hermann and G\"uhne, Otfried and Wilmott, Colin and Bru{\ss}, Dagmar},
  title   = {Algorithm for characterizing stochastic local operations and classical communication classes of multiparticle entanglement},
  journal = {Phys. Rev. A},
  volume  = {86},
  pages   = {032307},
  year    = {2012},
  doi     = {10.1103/PhysRevA.86.032307}
}

@article{Lancien15,
  author  = {Lancien, C\'ecilia and G\"uhne, Otfried and Sengupta, Ritabrata and Huber, Marcus},
  title   = {Relaxations of separability in multipartite systems: Semidefinite programs, witnesses and volumes},
  journal = {J. Phys. A: Math. Theor.},
  volume  = {48},
  pages   = {505302},
  year    = {2015},
  doi     = {10.1088/1751-8113/48/50/505302}
}

@misc{SM,
  note = {See Supplemental Material at [URL will be inserted by publisher] for further benchmarks, anisotropic kagome clusters, the catalog of windows, the isolated triangle, four-spin subsystems, detection by collective spin moments and the quantitative lag rule}
}

@book{Hig02,
  author = {Higham, Nicholas J.},
  title = {Accuracy and Stability of Numerical Algorithms},
  edition = {2nd},
  publisher = {SIAM},
  address = {Philadelphia},
  year = {2002},
  doi = {10.1137/1.9780898718027}
}

@article{Chen12,
  author        = {Chen, Ze-Hui and Ma, Zhi-Hao and G{\"u}hne, Otfried and Severini, Simone},
  title         = {Estimating entanglement monotones with a generalization of the {Wootters} formula},
  journal       = {Phys. Rev. Lett.},
  volume        = {109},
  pages         = {200503},
  year          = {2012},
  doi           = {10.1103/PhysRevLett.109.200503}
}

@article{Zhou22,
  author        = {Zhou, Weifeng and Ge, Li-Li and Huang, Zixin and Jiang, Li-Zhen and Chen, Xiao-Yu},
  title         = {Full separability of four-qubit {GHZ} and {W} mixed states in white noise},
  journal       = {Quantum Inf. Process.},
  volume        = {21},
  year          = {2022},
  doi           = {10.1007/s11128-021-03392-7}
}

@article{VSDP08,
  author        = {Jansson, Christian and Chaykin, Denis and Keil, Christian},
  title         = {Rigorous error bounds for the optimal value in semidefinite programming},
  journal       = {SIAM J. Numer. Anal.},
  volume        = {46},
  pages         = {180--200},
  year          = {2008},
  doi           = {10.1137/050622870}
}

@article{Bre05,
  author = {Breuer, Heinz-Peter},
  title = {Entanglement in {SO}(3)-invariant bipartite quantum systems},
  journal = {Phys. Rev. A},
  volume = {71},
  pages = {062330},
  year = {2005}
}

@article{Bre06,
  author = {Breuer, Heinz-Peter},
  title = {Optimal entanglement criterion for mixed quantum states},
  journal = {Phys. Rev. Lett.},
  volume = {97},
  pages = {080501},
  year = {2006}
}

@article{LMG65,
  author = {Lipkin, H. J. and Meshkov, N. and Glick, A. J.},
  title = {Validity of many-body approximation methods for a solvable model: (I). Exact solutions and perturbation theory},
  journal = {Nucl. Phys.},
  volume = {62},
  pages = {188},
  year = {1965}
}

@article{HHHO05,
  author  = {Horodecki, Karol and Horodecki, Micha{\l} and Horodecki, Pawe{\l} and Oppenheim, Jonathan},
  title   = {Secure key from bound entanglement},
  journal = {Phys. Rev. Lett.},
  volume  = {94},
  pages   = {160502},
  year    = {2005}
}

@article{Hal06,
  author  = {Hall, William},
  title   = {A new criterion for indecomposability of positive maps},
  journal = {J. Phys. A: Math. Gen.},
  volume  = {39},
  pages   = {14119},
  year    = {2006},
  doi     = {10.1088/0305-4470/39/45/020}
}

@article{KCKL00,
  author  = {Kraus, B. and Cirac, J. I. and Karnas, S. and Lewenstein, M.},
  title   = {Separability in $2\times{N}$ composite quantum systems},
  journal = {Phys. Rev. A},
  volume  = {61},
  pages   = {062302},
  year    = {2000}
}

@article{Arecchi72,
  author = {Arecchi, F. T. and Courtens, E. and Gilmore, R. and Thomas, H.},
  title = {Atomic Coherent States in Quantum Optics},
  journal = {Phys. Rev. A},
  volume = {6},
  pages = {2211},
  year = {1972}
}

@book{KN77,
  author = {Kre\u{\i}n, M. G. and Nudel'man, A. A.},
  title = {The {M}arkov Moment Problem and Extremal Problems},
  series = {Translations of Mathematical Monographs},
  volume = {50},
  publisher = {American Mathematical Society},
  address = {Providence, RI},
  year = {1977}
}

@book{Schm17,
  author = {Schm\"udgen, K.},
  title = {The Moment Problem},
  series = {Graduate Texts in Mathematics},
  volume = {277},
  publisher = {Springer},
  address = {Cham},
  year = {2017}
}

@article{Arb17,
  author = {Johansson, F.},
  title = {Arb: Efficient Arbitrary-Precision Midpoint-Radius Interval Arithmetic},
  journal = {IEEE Trans. Comput.},
  volume = {66},
  pages = {1281},
  year = {2017}
}

@misc{Merkli25,
  author        = {Merkli, Marco and Zagrodnik, Mitch},
  title         = {Stability of {PPT} in equilibrium states},
  year          = {2025},
  eprint        = {2505.06882},
  archivePrefix = {arXiv}
}

@misc{Negari25,
  author        = {Negari, Amir-Reza and Lessa, Leonardo A. and Sahu, Subhayan},
  title         = {Symmetry enforces entanglement at high temperatures},
  year          = {2025},
  eprint        = {2508.20166},
  archivePrefix = {arXiv}
}

@misc{Mo26,
  author        = {Mo, Siqi and Altman, Ehud and Garratt, Samuel J.},
  title         = {Thermal entanglement transitions from strong {SU(2)} symmetry},
  year          = {2026},
  eprint        = {2610.00826},
  archivePrefix = {arXiv}
}

@misc{Kiani26,
  author        = {Kiani, Bobak T.},
  title         = {Sharp universal death of entanglement threshold for {P}auli {H}amiltonians},
  year          = {2026},
  eprint        = {2609.30149},
  archivePrefix = {arXiv}
}

@misc{Putterman26,
  author        = {Putterman, Harald and Zlokapa, Alexander and Cotler, Jordan},
  title         = {When quantum thermal states look classical},
  year          = {2026},
  eprint        = {2607.28536},
  archivePrefix = {arXiv}
}

@misc{Pourkhodabakhshi26,
  author        = {Pourkhodabakhshi, Reza and Dominie, Francis and Gajera, Deep and Curnoe, Stephanie H.},
  title         = {Thermal entanglement on a frustrated tetrahedron: Probing quantum resources through concurrence and stabilizer structure},
  year          = {2026},
  eprint        = {2609.18721},
  archivePrefix = {arXiv}
}

@article{Matera08,
  author  = {Matera, J. M. and Rossignoli, R. and Canosa, N.},
  title   = {Thermal entanglement in fully connected spin systems and its random-phase-approximation description},
  journal = {Phys. Rev. A},
  volume  = {78},
  pages   = {012316},
  year    = {2008},
  doi     = {10.1103/PhysRevA.78.012316}
}

@article{TG09,
  author  = {T{\'o}th, G{\'e}za and G{\"u}hne, Otfried},
  title   = {Entanglement and permutational symmetry},
  journal = {Phys. Rev. Lett.},
  volume  = {102},
  pages   = {170503},
  year    = {2009},
  doi     = {10.1103/PhysRevLett.102.170503}
}

@article{QC19,
  author        = {Qian, Lilong and Chu, Delin},
  title         = {Decomposition of completely symmetric states},
  journal       = {Quantum Inf. Process.},
  volume        = {18},
  pages         = {208},
  year          = {2019},
  doi           = {10.1007/s11128-019-2318-2},
  eprint        = {1810.03125},
  archivePrefix = {arXiv},
}

@article{CCQS19,
  author        = {Chen, Lin and Chu, Delin and Qian, Lilong and Shen, Yi},
  title         = {Separability of completely symmetric states in a multipartite system},
  journal       = {Phys. Rev. A},
  volume        = {99},
  number        = {3},
  pages         = {032312},
  year          = {2019},
  doi           = {10.1103/PhysRevA.99.032312},
  eprint        = {1812.04182},
  archivePrefix = {arXiv},
}

@article{QCC20,
  author        = {Qian, Lilong and Chen, Lin and Chu, Delin},
  title         = {Separability of symmetric states and {V}andermonde decomposition},
  journal       = {New J. Phys.},
  volume        = {22},
  number        = {3},
  pages         = {033019},
  year          = {2020},
  doi           = {10.1088/1367-2630/ab74a3},
}

@article{QC21,
  author        = {Qian, Lilong and Chu, Delin},
  title         = {Enhance capability of separable ball criterion for the bipartite quantum states},
  journal       = {J. Phys. A: Math. Theor.},
  volume        = {54},
  number        = {15},
  pages         = {155302},
  year          = {2021},
  doi           = {10.1088/1751-8121/abea63},
}

@misc{Malavolta26,
  author        = {Malavolta, Giulio},
  title         = {Quantum separability in polynomial time},
  year          = {2026},
  eprint        = {2607.23773},
  archivePrefix = {arXiv},
}

\end{document}


\title{Supplemental Material for ``Filtered separable balls: Exact separability certificates and thermal multipartite bound entanglement''}

\author{Lilong Qian}
\email{qian.lilong@u.nus.edu}
\affiliation{Independent Research, Singapore}
\author{Teng Zhang}
\email{zhangteng@gxu.edu.cn}
\affiliation{Guangxi University, Nanning, China}

\maketitle

References to sections, equations, figures, tables and results without the prefix S are to the main article.

\section{Further benchmarks}\label{sm:bench}

\subsection{Near-boundary states and baselines}\label{sm:stress}

States with few product terms lie close to the boundary of $\SEP$; their smallest eigenvalues are of order $10^{-4}$--$10^{-3}$. \Cref{tab:stress} compares three procedures on such states. All \StressOk\ of \StressTot\ states are certified by \cref{alg:multi} and pass the exact check; column generation alone suffices for all but \StressPolish\ of them. Column generation with product atoms and the identity ball only, the certification analogue of Gilbert's algorithm~\cite{Shang18}, certifies \StressAtoms\ states in the same time. It certifies all $2\otimes3$ states and six of the eight three-qubit states, but none of the $3\otimes3$ states and only two of the $2\otimes4$ states, so the filtered balls carry most of the weight near the boundary. The adaptive-polytope SDP~\cite{Ohst24} certifies \StressPolyOk\ of the \StressPolyTot\ bipartite states, but it returns a visibility, not a verifiable decomposition.

\begin{table*}[t]
\centering
\small
\caption{Near-boundary random separable states (small $K$). ``Ours'' counts certificates of \cref{alg:multi} verified in exact arithmetic; here column generation keeps every generated atom and runs for at most $60$\,s before polishing. ``Atoms only'' is column generation over product atoms with the identity ball as the only absorbing center (a Gilbert-type scheme equipped with \cref{lem:absorb}), run for the same time. ``Polytope'' is our implementation of the alternating inner-polytope SDP of Ref.~\cite{Ohst24} (bipartite only), counted as certified if its visibility reaches $1-10^{-7}$; it starts from $60$, $100$, $120$ or $200$ random pure vertices for $2\otimes3$, $2\otimes4$, $3\otimes3$ and $4\otimes4$, alternates the side at most $10$ times, stops when the visibility changes by less than $10^{-4}$ or after $300$\,s, and its times reflect this implementation rather than the original code. Times are mean wall-clock seconds on two shared CPU cores. Three-qubit balls use the preprint radius $c^2=16/19$~\cite{Hil06}.}
\label{tab:stress}
\begin{tabular}{lrrrrrrrr}
\toprule
system & $K$ & $N$ & $\min\lambda(\rho)$ & ours & atoms only & polytope & $t_{\rm ours}$ & $t_{\rm poly}$ \\
\midrule
$2\otimes3$ & 7 & 8 & 2.3e-04 & 8 & 8 & 7 & 2.0 & 2.6 \\
$2\otimes4$ & 9 & 8 & 1.5e-04 & 8 & 2 & 8 & 12.0 & 35.6 \\
$3\otimes3$ & 10 & 8 & 2.0e-04 & 8 & 0 & 7 & 38.5 & 23.4 \\
$2\otimes2\otimes2$ & 9 & 8 & 4.2e-04 & 8 & 6 & -- & 22.8 & -- \\
\bottomrule
\end{tabular}
\end{table*}

\subsection{Noisy multiqubit states}\label{sm:noisy}

\Cref{tab:noisy} reports full-separability thresholds of pure states mixed with white noise, the benchmark of Ref.~\cite{Ohst24}. Our thresholds are certificates verified in exact arithmetic. For all four states the exact threshold is known~\cite{DC00,Chen12,Zhou22}, and our certified values with the preprint radii lie at most $\NoisyExactGapplain$ below it, a statement that holds to the three or four digits to which the exact values of W$_3$ and W$_4$ are quoted\NoisyPubSentence; for \NoisyAbove\ of the \NoisyN\ states they also exceed the numerical lower bounds of Ref.~\cite{Ohst24}, a comparison that holds only to the digits quoted there.

\begin{table*}[t]
\centering
\small
\caption{Full-separability thresholds of $p\,\proj\psi+(1-p)\id/D$. PPT gives an upper bound. The lower bounds of Ref.~\cite{Ohst24} are numerical (accuracy about $10^{-4}$); ours are certificates verified in exact arithmetic at the stated $p$, with the preprint radii $c^2=16/19$ (three qubits) and $32/53$ (four qubits)~\cite{Hil06} and with the published radii $c^2=4/5$ and $4/7$~\cite{GB05}; a certificate with a published radius is also one with the preprint radius, so the preprint column gives the larger of the two certified values. Exact values: GHZ states from Ref.~\cite{DC00}; $^a$Ref.~\cite{Chen12}, quoted to three digits in Ref.~\cite{Ohst24}; $^b$Ref.~\cite{Zhou22}, to the digits quoted there.}
\label{tab:noisy}
\begin{tabular}{lccccc}
\toprule
state & PPT bound & Ref.~\cite{Ohst24} & preprint radius & published radius & exact value \\
\midrule
GHZ$_3$ & 0.20000 & 0.199 & 0.19990 & 0.19990 & 0.2 \\
W$_3$ & 0.20959 & 0.178 & 0.17797 & 0.17797 & 0.178$^a$ \\
GHZ$_4$ & 0.11111 & 0.1111 & 0.11106 & 0.11106 & 1/9 \\
W$_4$ & 0.11111 & 0.0926 & 0.09250 & 0.09250 & 0.0926$^b$ \\
\bottomrule
\end{tabular}
\end{table*}

\subsection{PPT-entangled families}\label{sm:pptent}

For PPT-entangled families, PPT gives no information, and the symmetric-extension hierarchy~\cite{DPS04} gives outer bounds on the white-noise visibility. \Cref{tab:pptent} brackets the visibility of PPT-entangled states between our certified inner bounds and the DPS bound at level $k=2$.

\begin{table*}[t]
\centering
\small
\caption{White-noise visibilities $p$ of PPT-entangled families $p\,\rho+(1-p)\id/D$: the unextendible-product-basis state built from the Tiles basis~\cite{UPB99} and the states of Ref.~\cite{Hor97} with parameters $a=1/2$ and $b=1/2$. Our certificates prove separability at the stated $p$ (exact check). The DPS test at level $k=2$ (numerical SDP), a two-copy extension of one party supported on the symmetric subspace of the two copies and with positive partial transposes on all subsets, applied with either party extended, proves entanglement above the stated value; PPT holds for all $p$. The last column is the relative width of the remaining interval.}
\label{tab:pptent}
\begin{tabular}{lcccc}
\toprule
state & certified separable & exact check & DPS, $k=2$ & gap \\
\midrule
UPB (Tiles), $3\otimes3$ & 0.86052 & yes & 0.86482 & 0.5\% \\
Horodecki, $3\otimes3$, $a=1/2$ & 0.94228 & yes & 0.94641 & 0.44\% \\
Horodecki, $2\otimes4$, $b=1/2$ & 0.96885 & yes & 0.97766 & 0.91\% \\
\bottomrule
\end{tabular}
\end{table*}

\section{Anisotropic kagome clusters}\label{sm:dm}

\DMText

\begin{table}[t]
\centering
\small
\caption{Elementary triangle of the 12-site kagome torus with $H=J\sum_{\langle ij\rangle}[S^x_iS^x_j+S^y_iS^y_j+\Delta S^z_iS^z_j]+D_z\sum_{\langle i\to j\rangle}\hat z\cdot(\mathbf S_i\times\mathbf S_j)$, bonds oriented counterclockwise in every triangle; temperatures in units of $J$. Columns as in \cref{tab:heis}; thresholds are numerical (N), and the certificates and witnesses at the window centers are exact for the binary64 states (B).}
\label{tab:dm}
\begin{tabular}{lcccc}
\toprule
case & $T_{\rm PPT}$ & $T_{\rm DPS}$ & width & exact \\
\midrule
isotropic & 0.9458 & 1.2648 & $33.7\%$ & yes \\
$D_z=0.1J$ & 0.9493 & 1.2665 & $33.4\%$ & yes \\
$D_z=0.2J$ & 0.9601 & 1.2718 & $32.5\%$ & yes \\
$\Delta=0.9$ & 0.9138 & 1.2217 & $33.7\%$ & yes \\
$\Delta=1.1$ & 0.9769 & 1.3061 & $33.7\%$ & yes \\
\bottomrule
\end{tabular}
\end{table}

\section{Catalog of windows}\label{app:cat}\label{sm:tables}

\Cref{tab:mol,tab:lat,tab:rob,tab:four} list the thresholds of every subsystem discussed in \cref{sec:other} of the main article and below: three-spin subsystems of the Platonic molecules and of a 12-site ring, elementary triangles of periodic lattice clusters, the icosahedral face under perturbations, and four-spin subsystems.

\begin{table*}[t]
\centering
\small
\caption{Bound-entanglement windows of three-spin subsystems of Platonic Ising molecules and of a 12-site Ising ring, $H=J\sum_{\langle ij\rangle}\sigma^x_i\sigma^x_j-h\sum_i\sigma^z_i$ (AF: $J=1$, F: $J=-1$). The subsystem is a triangle, a path of two bonds, three spins with one bond, or three spins with no bond. $T_{\rm PPT}$: PPT threshold of every cut; $T_{\rm DPS}$: numerical level-two DPS threshold, shown when it exceeds $T_{\rm PPT}$; width: $(T_{\rm DPS}-T_{\rm PPT})/T_{\rm PPT}$; exact: every cut certified separable and a DPS witness verified exactly at the center of the window; $T_{\rm cert}$: temperature of an exactly verified full-separability certificate, with $c^2=16/19$~\cite{Hil06}. Edges and widths are numerical (N); the exact checks are B.}
\label{tab:mol}
\begin{tabular}{lcccccc}
\toprule
subsystem & $h$ & $T_{\rm PPT}$ & $T_{\rm DPS}$ & width & exact & $T_{\rm cert}$ \\
\midrule
tetrahedron, AF, triangle & 1 & 1.0872 & 1.1080 & $1.9\%$ & yes & 1.1103 \\
tetrahedron, AF, triangle & 2 & 1.8064 & 1.8412 & $1.9\%$ & yes & 1.8423 \\
tetrahedron, AF, triangle & 3 & 2.4309 & 2.4775 & $1.9\%$ & yes & 2.4789 \\
tetrahedron, F, triangle & 1 & 1.4640 & 1.4945 & $2.1\%$ & yes & 1.5020 \\
tetrahedron, F, triangle & 2 & 2.0841 & 2.1310 & $2.3\%$ & yes & 2.1418 \\
octahedron, AF, triangle & 1 & 1.2546 & 1.2804 & $2.1\%$ & yes & 1.2811 \\
octahedron, AF, triangle & 2 & 1.9054 & 1.9450 & $2.1\%$ & yes & 1.9461 \\
octahedron, AF, triangle & 3 & 2.4871 & 2.5369 & $2.0\%$ & yes & 2.5383 \\
octahedron, AF, path & 2 & 1.4447 & 1.4645 & $1.4\%$ & yes & 1.4653 \\
octahedron, F, triangle & 2 & 2.0784 & 2.1270 & $2.3\%$ & yes & 2.1377 \\
icosahedron, AF, triangle & 1 & 1.0187 & 1.0451 & $2.6\%$ & yes & 1.0457 \\
icosahedron, AF, triangle & 3 & 2.3599 & 2.4110 & $2.2\%$ & yes & 2.4113 \\
icosahedron, AF, triangle & 6 & 3.9519 & 4.0256 & $1.9\%$ & yes & 4.0338 \\
icosahedron, AF, path & 3 & 2.0861 & -- & $0$ & -- & 2.0882 \\
icosahedron, AF, one bond & 3 & 1.8895 & -- & $0$ & -- & 1.8914 \\
icosahedron, AF, no bond & 3 & -- & -- & -- & -- & -- \\
icosahedron, F, triangle & 1 & 1.7139 & 1.7239 & $0.6\%$ & yes & 1.7274 \\
icosahedron, F, triangle & 3 & 2.5324 & 2.5965 & $2.5\%$ & yes & 2.6018 \\
12-site ring, F, path & 1 & 1.3632 & -- & $0$ & -- & 1.3646 \\
12-site ring, F, path & 3 & 2.6191 & -- & $0$ & -- & 2.6217 \\
\bottomrule
\end{tabular}
\end{table*}

\begin{table}[t]
\centering
\small
\caption{Windows of an elementary triangle of the triangular and kagome lattices, $H=J\sum_{\langle ij\rangle}\sigma^x_i\sigma^x_j-h\sum_i\sigma^z_i$ on periodic clusters; the number of sites is given in parentheses. Columns as in \cref{tab:mol}.}
\label{tab:lat}
\begin{tabular}{lcccccc}
\toprule
lattice & $h$ & $T_{\rm PPT}$ & $T_{\rm DPS}$ & width & exact & $T_{\rm cert}$ \\
\midrule
triangular (12), AF & 1 & 1.1612 & 1.1895 & $2.4\%$ & yes & 1.1902 \\
triangular (12), AF & 2 & 1.8221 & 1.8647 & $2.3\%$ & yes & 1.8657 \\
triangular (12), AF & 3 & 2.4164 & 2.4689 & $2.2\%$ & yes & 2.4703 \\
triangular (12), F & 2 & 2.3547 & 2.3733 & $0.8\%$ & yes & 2.3746 \\
triangular (13), AF & 1 & 0.9357 & 0.9603 & $2.6\%$ & yes & 0.9623 \\
triangular (13), AF & 2 & 1.6774 & 1.7197 & $2.5\%$ & yes & 1.7206 \\
triangular (13), AF & 3 & 2.3232 & 2.3760 & $2.3\%$ & yes & 2.3773 \\
triangular (16), AF & 1 & 0.7907 & 0.8180 & $3.5\%$ & yes & 0.8185 \\
triangular (16), AF & 2 & 1.5959 & 1.6388 & $2.7\%$ & yes & 1.6397 \\
triangular (16), AF & 3 & 2.2579 & 2.3107 & $2.3\%$ & yes & 2.3120 \\
kagome (12), AF & 1 & 1.3970 & 1.4212 & $1.7\%$ & yes & 1.4220 \\
kagome (12), AF & 2 & 2.0493 & 2.0865 & $1.8\%$ & yes & 2.0877 \\
kagome (12), AF & 3 & 2.6244 & 2.6726 & $1.8\%$ & yes & 2.6741 \\
kagome (12), F & 2 & 1.9325 & 1.9804 & $2.5\%$ & yes & 1.9905 \\
\bottomrule
\end{tabular}
\end{table}

\begin{table*}[t]
\centering
\small
\caption{Stability of the windows. Every bond carries $J[\sigma^x\sigma^x+\gamma_y\sigma^y\sigma^y]$ or $J[\sigma^x\sigma^x+\gamma_z\sigma^z\sigma^z]$, or $J_{ij}\sigma^x\sigma^x$ with $J_{ij}=J(1+\epsilon_{ij})$ and $\epsilon_{ij}$ drawn uniformly from $[-w,w]$. Columns as in \cref{tab:mol}; exact: every cut certified separable and a DPS witness verified exactly at the center of the window.}
\label{tab:rob}
\begin{tabular}{llcccc}
\toprule
subsystem & perturbation & $T_{\rm PPT}$ & $T_{\rm DPS}$ & width & exact \\
\midrule
icosahedral face, $h=3$ & $\sigma^y\sigma^y$, $\gamma_y=0.2$ & 2.0236 & 2.0602 & $1.8\%$ & yes \\
icosahedral face, $h=3$ & $\sigma^y\sigma^y$, $\gamma_y=0.5$ & 1.4602 & 1.4791 & $1.3\%$ & yes \\
icosahedral face, $h=3$ & $\sigma^z\sigma^z$, $\gamma_z=0.2$ & 1.7405 & 1.7906 & $2.9\%$ & yes \\
icosahedral face, $h=3$ & $\sigma^z\sigma^z$, $\gamma_z=0.5$ & 1.3039 & 1.4251 & $9.3\%$ & yes \\
icosahedral face, $h=3$ & disorder $w=0.05$, seed 1 & 2.3840 & 2.4245 & $1.7\%$ & yes \\
icosahedral face, $h=3$ & disorder $w=0.05$, seed 2 & 2.3758 & 2.4177 & $1.8\%$ & yes \\
icosahedral face, $h=3$ & disorder $w=0.1$, seed 1 & 2.4084 & 2.4400 & $1.3\%$ & yes \\
icosahedral face, $h=3$ & disorder $w=0.1$, seed 2 & 2.3919 & 2.4262 & $1.4\%$ & yes \\
icosahedral face, $h=3$ & disorder $w=0.1$, seed 3 & 2.3149 & 2.3455 & $1.3\%$ & yes \\
tetrahedral triangle, $h=2$ & $\sigma^y\sigma^y$, $\gamma_y=0.5$ & 1.0836 & 1.0875 & $0.4\%$ & no \\
tetrahedral triangle, $h=2$ & $\sigma^z\sigma^z$, $\gamma_z=0.5$ & 1.4912 & 1.5551 & $4.3\%$ & yes \\
\bottomrule
\end{tabular}
\end{table*}

\begin{table*}[t]
\centering
\small
\caption{Four-spin subsystems. $T_{\rm PPT}$ is the temperature at which the last cut becomes PPT. The next column names the cuts that do so last and states whether the two halves of these bisections are bonded or unbonded pairs; the lead is the relative distance to the next cut. The last column is the relative width $(T_{\rm DPS}-T_{\rm PPT})/T_{\rm PPT}$ of the range in which the symmetric-extension test detects entanglement although every cut is PPT, with $T_{\rm DPS}$ the numerical level-three threshold; a dash means that levels two and three, for every choice of the extended spin, detect no entanglement at $1.0001\,T_{\rm PPT}$ and $1.001\,T_{\rm PPT}$.}
\label{tab:four}
\begin{tabular}{lcccccc}
\toprule
subsystem & $J$ & $h$ & $T_{\rm PPT}$ & last cuts & lead & range \\
\midrule
tetrahedron, all four & $1$ & $1$ & 1.8218 & 3 bisections, bonded pairs & $7.6\%$ & -- \\
tetrahedron, all four & $1$ & $2$ & 2.5554 & 3 bisections, bonded pairs & $6.5\%$ & -- \\
tetrahedron, all four & $1$ & $3$ & 3.1839 & 3 bisections, bonded pairs & $5.9\%$ & -- \\
tetrahedron, all four & $-1$ & $1$ & 1.6258 & 3 bisections, bonded pairs & $5.0\%$ & -- \\
tetrahedron, all four & $-1$ & $2$ & 2.3286 & 3 bisections, bonded pairs & $5.8\%$ & -- \\
octahedron, square & $1$ & $1$ & 1.3119 & bisection, unbonded pairs & $13.6\%$ & -- \\
octahedron, square & $1$ & $2$ & 1.8998 & bisection, unbonded pairs & $9.9\%$ & -- \\
octahedron, square & $1$ & $3$ & 2.3401 & bisection, unbonded pairs & $4.3\%$ & -- \\
octahedron, square & $-1$ & $2$ & 2.5003 & bisection, unbonded pairs & $13.6\%$ & -- \\
octahedron, two faces & $1$ & $1$ & 1.4319 & bisection, mixed & $3.2\%$ & $0.3\%$ \\
octahedron, two faces & $1$ & $2$ & 2.1766 & bisection, mixed & $4.0\%$ & $0.093\%$ \\
octahedron, two faces & $1$ & $3$ & 2.8275 & bisection, mixed & $4.1\%$ & $0.037\%$ \\
octahedron, two faces & $-1$ & $2$ & 2.3765 & bisection, mixed & $7.4\%$ & -- \\
icosahedron, two faces & $1$ & $1$ & 1.4520 & bisection, mixed & $7.3\%$ & -- \\
icosahedron, two faces & $1$ & $3$ & 2.8442 & bisection, mixed & $5.4\%$ & -- \\
icosahedron, two faces & $-1$ & $1$ & 1.8379 & bisection, mixed & $2.6\%$ & -- \\
\bottomrule
\end{tabular}
\end{table*}

\subsection{Field dependence of the window}\label{sec:field}

\FieldText

\begin{table}[t]
\centering
\small
\caption{Triangular face of the icosahedral molecule versus transverse field $h$ ($J=1$): PPT threshold of every cut; numerical level-two DPS threshold; highest temperature with an exactly verified DPS witness; lowest temperature with an exactly verified full-separability certificate, with $c^2=16/19$~\cite{Hil06} (B); relative width $(T_{\rm DPS}-T_{\rm PPT})/T_{\rm PPT}$ in percent (N).}
\label{tab:field}
\begin{tabular}{cccccc}
\toprule
$h$ & $T_{\rm PPT}$ & $T_{\rm DPS}$ & witness & certificate & width \\
\midrule
0.5 & 0.59680 & 0.61300 & 0.61290 & 0.61425 & 2.71 \\
1 & 1.01868 & 1.04514 & 1.04514 & 1.04570 & 2.60 \\
1.5 & 1.39560 & 1.42998 & 1.42997 & 1.43074 & 2.46 \\
2 & 1.73876 & 1.77952 & 1.77951 & 1.78046 & 2.34 \\
2.5 & 2.05818 & 2.10441 & 2.10440 & 2.10553 & 2.25 \\
3 & 2.35989 & 2.41095 & 2.41090 & 2.41130 & 2.16 \\
3.5 & 2.64776 & 2.70320 & 2.70320 & 2.70464 & 2.09 \\
4 & 2.92448 & 2.98401 & 2.98401 & 2.98560 & 2.04 \\
5 & 3.45165 & 3.51855 & 3.51854 & 3.52042 & 1.94 \\
6 & 3.95190 & 4.02559 & 4.02520 & 4.03377 & 1.86 \\
\bottomrule
\end{tabular}
\end{table}

\begin{figure}[t]
\centering
\includegraphics[width=\columnwidth]{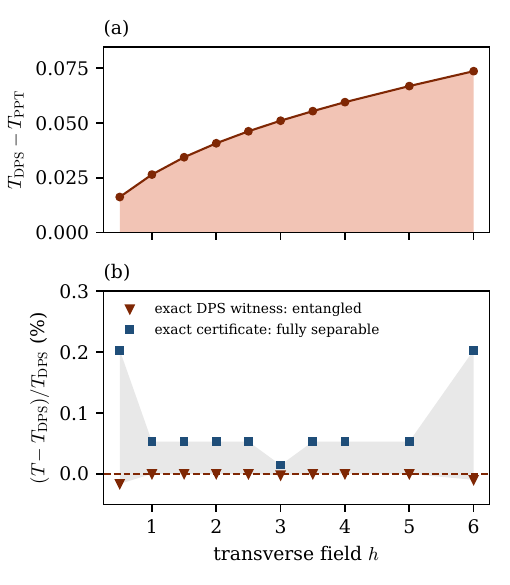}
\caption{Triangular face of the icosahedral molecule versus transverse field $h$. (a)~Width of the window in temperature, $T_{\rm DPS}-T_{\rm PPT}$, between the PPT threshold of every cut and the numerical level-two DPS threshold for full separability (\cref{tab:field}). (b)~Exactly verified statements near $T_{\rm DPS}$, relative to it. Triangles: highest temperature with an exactly verified DPS witness, at which the face is not fully separable. Squares: lowest temperature with an exactly verified full-separability certificate. Gray band: interval between the two at each field. The relative window widths $(T_{\rm DPS}-T_{\rm PPT})/T_{\rm PPT}$ are shown in \cref{fig:summaryP}(a).}
\label{fig:field}
\end{figure}

\subsection{Molecular clusters}

\MolText

\subsection{Lattice clusters}\label{sec:lat}

\LatText

\subsection{Stability under perturbations}\label{sec:rob}

\RobText

\subsection{When does a window open?}\label{sec:mech}

\MechText\ \Cref{app:mechq} gives a quantitative version of this observation.

\begin{figure}[t]
\centering
\includegraphics[width=\columnwidth]{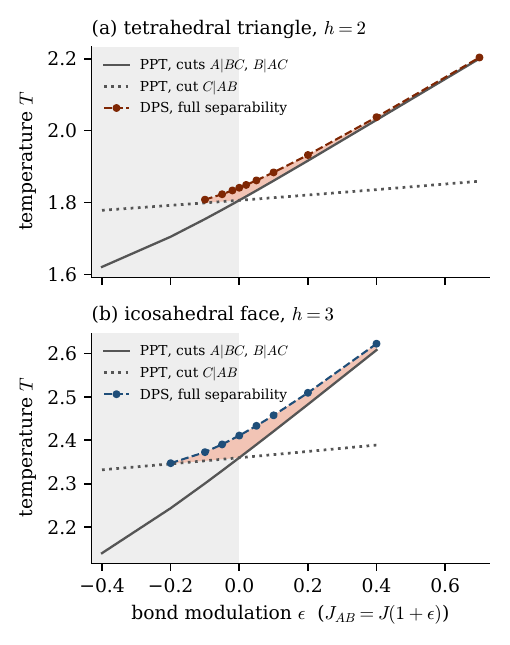}
\caption{Cut-resolved thresholds under symmetry breaking. One bond of a triangle $ABC$ is modulated, $J_{AB}=J(1+\epsilon)$, in (a) a tetrahedral triangle at $h=2$ and (b) an icosahedral face at $h=3$, with $J=1$. Lines: PPT thresholds of the cuts $A|BC$ and $B|AC$, which remain degenerate, and of the cut $C|AB$. Points: numerical level-two DPS threshold for full separability, shown where it exceeds every cut threshold. Shading: separable across every cut but not fully separable. In the gray region, $\epsilon<0$, the shaded window shrinks as the threshold of $C|AB$ moves above that of the degenerate pair; for $\epsilon>0$ the degenerate pair becomes PPT last and the window remains over the whole range studied.}
\label{fig:mech}
\end{figure}

\section{An isolated triangle}\label{sec:ring3}

\ExpText

\section{Four-spin subsystems}\label{app:four}\label{sec:four}

\FourText

\section{Detection by collective spin moments}\label{app:squeeze}\label{sec:squeeze}

\SqText

\section{Quantitative lag rule}\label{app:mechq}

\MechQuant

\bibliographystyle{apsrev4-2}
\bibliography{refs}